\pdfoutput=1 %

\documentclass[reprint,aip,jcp,superscriptaddress,nofootinbib,floatfix]{revtex4-1}

\usepackage[version=3]{mhchem}
\usepackage{graphicx}
\usepackage[english]{babel}
\usepackage{array}
\usepackage[T1]{fontenc}
\usepackage[usenames,dvipsnames]{xcolor}
\usepackage{hyperref}
\usepackage{epstopdf}
\usepackage{booktabs}
\usepackage{braket}

\usepackage{mathptmx}   %
\usepackage{charter}
\usepackage{etoolbox}
\newcommand{\eqsize}{\fontsize{9}{11.5}\selectfont}
\AtBeginEnvironment{equation}{\eqsize}
\AtBeginEnvironment{align}{\eqsize}
\AtBeginEnvironment{gather}{\eqsize}

\usepackage{CJKutf8}
\usepackage{bm}
\usepackage{xr}

\newcommand{\papertitle}{Fast, All-Electron Exact Exchange with Asymptotically Linear Scaling for Large Molecules on Uniform Grids}

\newif\ifrevtex
\makeatletter
\@ifclassloaded{revtex4-1}{\revtextrue}{}
\@ifclassloaded{revtex4-2}{\revtextrue}{}
\makeatother

\newcommand{\startsupplement}{%
  \setcounter{section}{0}%
  \setcounter{figure}{0}%
  \setcounter{table}{0}%
  \setcounter{equation}{0}%
  \renewcommand{\thesection}{S\arabic{section}}%
  \renewcommand{\thefigure}{S\arabic{figure}}%
  \renewcommand{\thetable}{S\arabic{table}}%
  \renewcommand{\theequation}{S\arabic{equation}}%
  \def\theHsection{S\arabic{section}}%
  \def\theHfigure{S\arabic{figure}}%
  \def\theHtable{S\arabic{table}}%
  \def\theHequation{S\arabic{equation}}%
}

\newcommand{\supinfo}{\ifrevtex Appendix\else Supplementary Information\fi}

\begin{document}

\title{\papertitle}%

\author{Harrison Tuckman}
\affiliation{Division of Chemistry and Chemical Engineering, California Institute of Technology, Pasadena, California, USA}

\author{Ziyao Luo (\begin{CJK*}{UTF8}{gbsn}罗子尧\end{CJK*})}
\affiliation{Division of Engineering and Applied Science, California Institute of Technology, Pasadena, California, USA}

\author{Sandeep Sharma}
\email{sandeeps@caltech.edu}%
\affiliation{Division of Chemistry and Chemical Engineering, California Institute of Technology, Pasadena, California, USA}

\begin{abstract}
We introduce SPLICE, a combined GAPW and ISDF approach which achieves near-linear $\mathbf{J}$ and, through screening of the real-space density matrix, asymptotically linear $\mathbf{K}$ builds in SCF methods.
By partitioning the electronic density into smooth and sharp contributions, our method achieves all-electron accuracy while utilizing analytic integrals for sharp components and a coarse, uniform numerical grid for smooth components.
We propose a scheme for automatically determining a smooth/sharp partition based on the grid density, basis set, and molecular geometry.
On 14 subsets of the GMTKN55 v2 benchmark, our approach with a tight threshold is more accurate than both RIJCOSX and RI-JK.
In a timing benchmark on alkane chains and spherical water droplets, our pilot implementation demonstrates better scaling across cc-pVDZ, cc-pVTZ, and cc-pVQZ bases than the other two methods, making it the fastest method tested at large system sizes.
Finally, we demonstrate fully converged SCF energies in the cc-pVTZ basis on three chemically diverse systems of up to nearly 1,500 atoms and 30,000 basis functions on a single compute node in only a few hours.
\end{abstract}

\maketitle

\renewcommand{\thefootnote}{\fnsymbol{footnote}}

\section{Introduction}

The foundations of electronic structure theory are built upon self-consistent field (SCF) methods, such as Hartree-Fock (HF)\cite{roothaan1951new,hall1951molecular,szabo2012modern,helgaker2013molecular} or density functional theory (DFT).\cite{hohenberg1964inhomogeneous,kohn1965self,parr1980density}
For wave function methods in particular, HF serves as the gateway to higher-accuracy correlated approaches, such as second order M{\o}ller-Plesset theory (MP2),\cite{moller1934note} coupled cluster with singles and doubles (CCSD),\cite{vcivzek1966correlation,vcivzek1971correlation,purvis1982full,bartlett2007coupled} or the ``gold standard'', CCSD with perturbative triples (CCSD(T)).\cite{raghavachari1989fifth,thomas1993balance,helgaker1997prediction,bak2001accurate}
With a formal $O(N^4)$ computational scaling, HF theory was historically considered relatively affordable in comparison to the $O(N^5)$ scaling of MP2, the $O(N^6)$ scaling of CCSD, or the $O(N^7)$ of CCSD(T).
However, over the past decade or so, tremendous leaps have been made in the realm of local correlation approaches, with the advent of methods like DLPNO-CCSD(T)\cite{riplinger2013efficient,riplinger2013natural,riplinger2016sparse,saitow2017new,guo2018communication} or LNO-CCSD(T)\cite{rolik2013efficient,nagy2017optimization,nagy2018optimization,nagy2019approaching} reducing the scaling of the most expensive of these approaches down to asymptotically linear scaling, while still recovering nearly all of the correlation energy.\cite{riplinger2016sparse,nagy2018optimization}
This presents a great irony: HF, once a low cost prerequisite to expensive correlated methods, can now itself present a cost that is comparable to, if not exceeding, that of the correlated calculation.\cite{riplinger2016sparse} 

Hybrid DFT faces the same challenge.
While the cost of the classical Coulomb term, $\mathbf{J}$, has largely been reduced to linear or near-linear scaling through grid-based plane-wave\cite{lippert1997hybrid,vandevondele2005quickstep,fusti2002fourier} or fast multipole methods (FMM),\cite{greengard1987fast,white1994continuous,white1996linear,strain1996achieving} the exact exchange term, $\mathbf{K}$, included in hybrid DFT is much harder to reduce, making hybrid DFT significantly more expensive than its pure DFT counterpart.\cite{kokott2024efficient}
This creates a frustrating reality: the very problems stemming from self-interaction error\cite{perdew1981self} that hybrid functionals reduce, such as charge delocalization in ionic and charged systems\cite{mori2008localization,cohen2008insights,ruzsinszky2006spurious,bryenton2023delocalization} or charge-transfer character,\cite{dreuw2003long,dreuw2004failure,steinmann2012interaction} are often most pronounced in the large, extended systems where hybrid functionals are prohibitively expensive.\cite{mori2008localization,bryenton2023delocalization,whittleton2015density,sosa2015size,isborn2013charge}
Therefore, reducing the cost of exact exchange is paramount to extending the application of HF and hybrid DFT to large systems.

Numerous approaches to reduce the cost of $\mathbf{K}$ exist, each with advantages and disadvantages.
The resolution of the identity approach for $\mathbf{K}$ (RI-K)\cite{weigend2002fully,manzer2015fast} parallels its $\mathbf{J}$ counterpart (RI-J),\cite{vahtras1993integral,eichkorn1995auxiliary} but unlike $\mathbf{J}$ only lowers the prefactor for $\mathbf{K}$, not the scaling.
While local variants\cite{polly2004fast,sodt2008hartree} do lower the scaling, they often do so at the cost of larger auxiliary basis sets or reduced accuracy.\cite{merlot2013attractive}
On the other hand, approaches like LinK\cite{ochsenfeld1998linear,kussmann2013pre} or ONX\cite{schwegler1996linear,schwegler1997linear} reduce the scaling by exploiting the sparsity of the density matrix in gapped systems, but their high prefactors make them competitive only for large systems, especially in larger basis sets.\cite{kokott2024efficient}
Seminumerical methods, such as the pseudospectral method,\cite{friesner1985solution,friesner1987solution} COSX,\cite{neese2009efficient,helmich2021improved} and sn-LinK,\cite{laqua2018efficient,laqua2020highly} instead maintain lower prefactors, particularly with large basis sets, but can struggle to quickly reach the linear regime.
Tensor factorizations such as tensor hypercontraction (THC)\cite{hohenstein2012tensor,parrish2012tensor} and interpolative separable density fitting (ISDF)\cite{lu2015compression,hu2017interpolative,lee2019systematically,rettig2023even} can achieve highly efficient $\mathbf{K}$ builds due to their full separability, but often incur large setup and grid-based costs.
Leveraging pseudopotentials\cite{goedecker1996separable} to remove sharp core-electron features can alleviate grid-associated costs,\cite{sharma2022fast,smyser2024use} but ultimately comes with the sacrifice of all-electron accuracy.
\textcolor{black}{Though not the focus of this work, ISDF also extends naturally to periodic systems via a periodic FFT-based Coulomb kernel, whereas, to our knowledge, seminumerical methods relying on analytic integrals, such as COSX, have no periodic implementations.}
All in all, while there has been much work in the pursuit of making $\mathbf{K}$ affordable, more than we can give credit to here, a method combining an early onset of linear scaling, robustness across basis set size, and all-electron accuracy remains an open challenge.

In this work, we introduce the approach Smooth/Sharp Partitioned Linear-scaling Interpolative Coulomb and Exchange (SPLICE), which combines a Gaussian and augmented-plane-wave (GAPW)\cite{blochl1994projector, lippert1997hybrid, lippert1999gaussian, krack2000all} style partitioning of the atomic orbital (AO) basis with ISDF on a uniform grid. Through the GAPW partitioning, sharp electronic features are removed from the electronic density and treated analytically, enabling the smooth portions to be treated on a coarse grid while still retaining all-electron accuracy. We also present a scheme for automatically determining an appropriate cutoff for the smooth and sharp densities based on molecular geometry, basis sets, and grid resolution.
\textcolor{black}{Then, on this grid, $\mathbf{J}$ is evaluated in near-linear time using fast Fourier transforms (FFTs), while $\mathbf{K}$ is constructed in asymptotically linear time through screening of the real-space density matrix, expedited further by local ISDF\cite{lee2019systematically,sharma2022fast,smyser2024use} on both the smooth pair AO densities and the compensating charges.}
On an accuracy benchmark, our approach at tight threshold is more accurate than both RI-JK and RIJCOSX for both absolute and relative energies. Furthermore, in timing benchmarks it achieves roughly linear scaling on alkane chains and significantly improved scaling as compared to the nearly quadratic RIJCOSX in spherical water droplets across basis set sizes from cc-pVDZ to cc-pVQZ. Finally, we demonstrate the approach on chemically diverse systems of nearly 1,500 atoms and 30,000 basis functions, whose full cc-pVTZ SCF calculations complete within a few hours on a single compute node, where the costs of $\mathbf{J}$ and $\mathbf{K}$ are reduced to the point that the once affordable diagonalization step becomes a significant fraction of the runtime.
 
\section{Theory}

We begin with a brief review of the portions of HF and Kohn-Sham (KS) DFT relevant to this work, but encourage the reader to find further details elsewhere.\cite{szabo2012modern,helgaker2013molecular,piela2013ideas} Following this, we discuss grid-based approaches and their role in attaining computational efficiency. We briefly review the GAPW formalism to combat the nuclear cusps that plague grid-based approaches, before finally showing near-linear scaling in $\mathbf{J}$ and asymptotically linear scaling in $\mathbf{K}$ through our combined approach.

\subsection{Hartree-Fock and Density Functional Theory}

HF theory determines the single Slater determinant wave function, $\ket{\psi}$, with the lowest variational energy. 

\begin{equation}
    E_{\text{HF}}=\min _{\ket{\psi}}\frac{\bra{\psi}\hat{H}\ket{\psi}}{\braket{\psi | \psi}}
\end{equation}

\noindent Performing this minimization (subject to orthonormality constraints) in a finite basis with functions $\phi$, which in our case are atom-centered Gaussian-type orbitals, equates to the solution of a generalized eigenvalue problem, known as the Roothaan-Hall equation.\cite{roothaan1951new,hall1951molecular}

\begin{equation}
    \mathbf{FC}=\mathbf{SC}{\bm \varepsilon} \label{eqn: roothann}
\end{equation}

\noindent Here, $\mathbf{F}$ is the Fock matrix from the mean-field Hamiltonian, which depends on the molecular orbital coefficients, $\mathbf{C}$. $\mathbf{S}$ is the overlap matrix of the atomic basis functions, and ${\bm \varepsilon}$ are the energies of the resulting molecular orbitals. In practice, since $\mathbf{F}$ depends on $\mathbf{C}$, this equation is solved iteratively until self-consistency in $\mathbf{F}$ and the energy is achieved.

Though solving Eqn. \ref{eqn: roothann} scales cubically with basis set size, $O(N_{\text{AO}}^3)$, owing to the diagonalization of $\mathbf{F}$, this itself is rarely the computational bottleneck of HF theory.
Rather, it is the construction of $\mathbf{F}$ itself which carries significant cost each iteration.
To illustrate this, we first decompose $\mathbf{F}$ into three separate contributions.

\begin{equation}
    \mathbf{F}=\mathbf{H}_{\text{core}}+\mathbf{J}-\frac{1}{2}\mathbf{K}
\end{equation}

\noindent Here and in the rest of the paper, we adopt the formalism of a restricted reference, though similar derivations exist and are implemented for an unrestricted reference as well. $\mathbf{H}_{\text{core}}$, referred to as the core Hamiltonian, consists of the one-electron portions of the Hamiltonian, namely the kinetic energy and nuclear potentials, which are independent of $\mathbf{C}$ and thus need only be computed once. In contrast, $\mathbf{J}$ and $\mathbf{K}$, referred to as the Coulomb and exchange terms respectively, represent the electron-electron repulsion terms and, both being dependent on $\mathbf{C}$, must be recomputed each iteration. Written in terms of the two-electron integrals in chemists' notation, $(\mu\nu|\lambda\sigma)$, and the density matrix, $\mathbf{P}$, their expressions are as follows.

\begin{align}                (\mu\nu|\lambda\sigma)&=\iint\frac{\phi_\mu(\mathbf{r}_1)\phi_\nu(\mathbf{r}_1)\phi_\lambda(\mathbf{r}_2)\phi_\sigma(\mathbf{r}_2)}{|\mathbf{r}_1-\mathbf{r}_2|}d\mathbf{r}_1d\mathbf{r}_2 \label{eqn: teis}\\
    P_{\lambda\sigma}&=2\sum_i ^{N_\text{occ}}C_{\lambda i}C_{\sigma i}\\
    J_{\mu\nu}&=\sum _{\lambda\sigma} ^{N_\text{AO}}P_{\lambda\sigma}(\mu\nu|\lambda\sigma) \label{eqn: J analytic}\\
    K_{\mu\nu}&=\sum _{\lambda\sigma}^{N_\text{AO}}P_{\lambda\sigma}(\mu\lambda|\nu\sigma) \label{eqn: K analytic}
\end{align}

\noindent Immediately, the cost of constructing $\mathbf{J}$ and $\mathbf{K}$ is apparent. Because the two-electron integrals consist of a four-index tensor, their contractions with the density matrix formally scale as $O(N _{\text{AO}}^4)$, a much greater cost than the aforementioned diagonalization step. While techniques like density fitting exist to reduce the scaling of $\mathbf{J}$, $\mathbf{K}$ is historically more challenging to reduce.

Before discussing techniques for reducing the scaling of $\mathbf{J}$ and $\mathbf{K}$, we note that KS-DFT operates nearly identically to HF theory. Like HF, it minimizes the energy of a density constructed via a single Slater determinant, but rather than using the Fock matrix in Eqn. \ref{eqn: roothann} it introduces the KS matrix, $\mathbf{V}_{\text{KS}}$, which includes two new components, the exchange potential $\mathbf{V}_x$ and the correlation potential $\mathbf{V}_c$.

\begin{equation}
    \mathbf{V}_{\text{KS}}=\mathbf{H}_{\text{core}}+\mathbf{J}-\frac{1}{2}c_x\mathbf{K}+(1-c_x)\mathbf{V}_x+\mathbf{V}_c
\end{equation}

\noindent Here, $c_x$ represents the fraction of exact exchange included by a given DFT functional. Pure functional families like LDAs, GGAs, or meta-GGAs omit exact exchange with $c_x=0$, and thus completely avoid its high cost. Hybrid functionals, on the other hand, include a portion of exact exchange with $c_x\neq0$ in order to improve accuracy through the reduction of self-interaction error, but in turn are often bottlenecked by the construction of $\mathbf{K}$. Because building the Fock or KS matrix typically dictates the cost of HF and hybrid DFT, our goal is to reduce the cost of constructing both $\mathbf{J}$ and $\mathbf{K}$ to near-linear scaling.

\subsection{Grid-Based Approaches}

The difficulty in reducing the scaling of exact exchange stems from separability.
In $\mathbf{J}$, the density matrix contracts with AOs of the same electron coordinate, whereas in $\mathbf{K}$, the density matrix contracts across electron coordinates, as shown in Eqns. \ref{eqn: J analytic} and \ref{eqn: K analytic} respectively.
This limits strategies like traditional RI, which approximates the two-electron integrals as a product of three-index tensors in an auxiliary basis.\cite{vahtras1993integral,eichkorn1995auxiliary,weigend2002fully}
In $\mathbf{J}$, the density matrix contracts with only one of these tensors and thus the scaling is reduced, while in $\mathbf{K}$ the density matrix entangles the two, thereby preventing a reduction in scaling.

As a result of this separability challenge,   
numerical approaches have become a common strategy for reducing the cost of exchange.
Numerical techniques replace one or both of the integrals in Eqn. \ref{eqn: teis} using a discrete summation on a grid. Perhaps the most common of these approaches are the seminumerical approaches, such as COSX,\cite{neese2009efficient,helmich2021improved} which replace one of the electron coordinates with a summation over a grid while leaving the other as an analytical integral. One could also take this a step further and represent both coordinates on a grid, as is done in ISDF. Before exploiting the locality of basis functions or the sparsity of the density matrix, either of these approaches reduces the cost of exact exchange from $O(N^4)$ to $O(N^3)$, as a result of successfully separating the AOs that require contraction with the density matrix. 
We make use of ISDF in this work, and will review it in Section \ref{sec: isdf}.

Before doing so, however,
we note that grid-based approaches are challenged by sharp electronic features, such as nuclear cusps.
While atom-centered grids are effective in overcoming this barrier, uniform grids, such as the ones used in this work for their efficiency via FFT, would be prohibitively expensive if the sharp features were not first removed.
One way to do this is through the use of pseudopotentials, which effectively remove core electrons and thus the sharpest features.\cite{goedecker1996separable}
Here we take a different approach: GAPW in combination with a Gaussian-type orbital (GTO) basis. Like pseudopotentials, this approach allows us to avoid evaluating sharp features on a grid, while still enabling all-electron calculations at comparable cost.

\subsection{Gaussian and Augmented Plane Wave}
To isolate the sharp from the smooth electronic features, we use the GAPW method introduced by Lippert et al.,\cite{lippert1999gaussian} whose partitioning is inspired by the original formulation of PAW by Blöchl.\cite{blochl1994projector} Once isolated, the sharp features can be treated with analytic integrals while the smooth remainder can be handled by a coarse grid.

We begin by considering an AO centered on atom $a_1$ ($\phi _\mu(\mathbf{r})$ where $\mu \in a_1$). We partition it into smooth ($\tilde{\phi}_\mu(\mathbf{r})$) and sharp ($\hat{\phi}_\mu(\mathbf{r})$) contributions based on a cutoff, $\alpha _0$, in the primitive Gaussian exponents.

\begin{equation}
    \phi_\mu(\mathbf{r}) = \tilde{\phi}_\mu(\mathbf{r}) + \hat{\phi}_\mu(\mathbf{r}) = \tilde{\phi}_\mu(\mathbf{r})  + \left(\phi_\mu(\mathbf{r}) - \tilde{\phi}_\mu(\mathbf{r}) \right)
    \label{paw-expand}
\end{equation}

\begin{figure}[h!]
    \centering
    \includegraphics[width=0.5\linewidth]{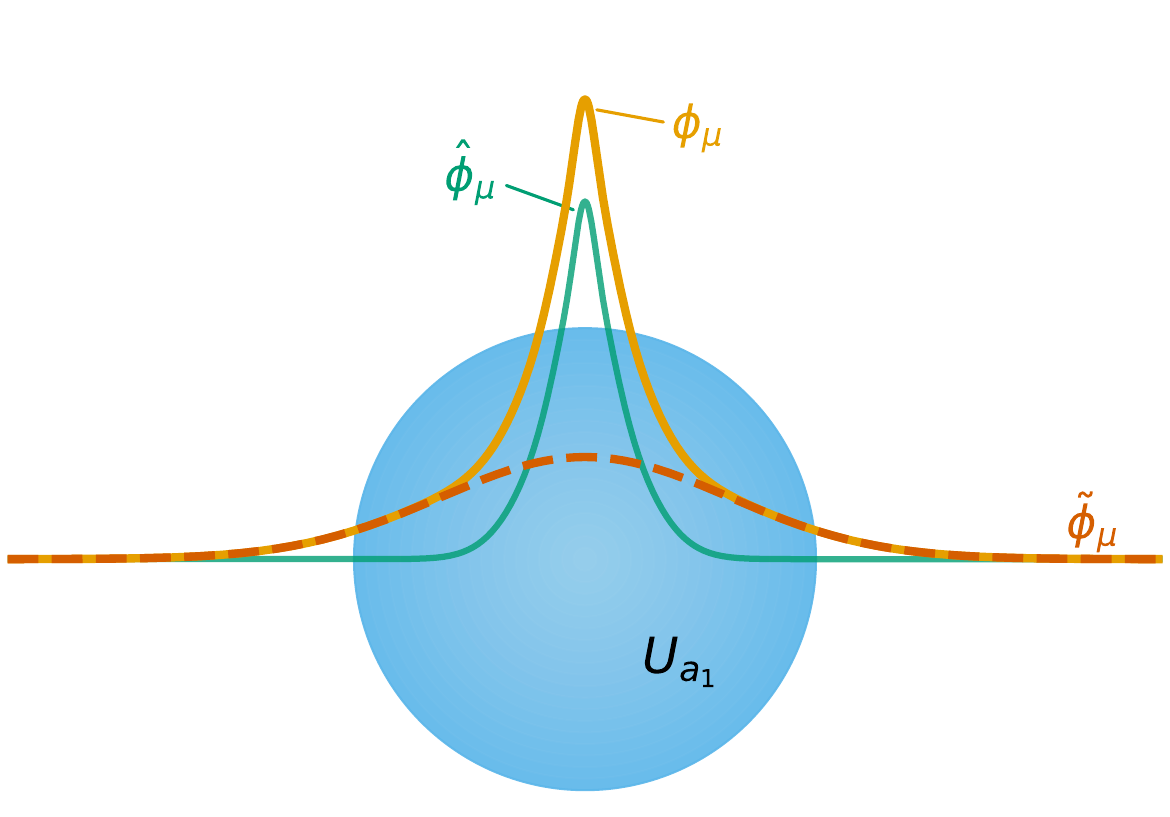}
    \caption{Partitioning of an AO centered on atom $a_1$ ($\phi_\mu$) into smooth ($\tilde{\phi}_\mu$) and sharp ($\hat{\phi}_\mu$) features. The augmentation sphere $U_{a_1}$ is determined based on the cutoff $\alpha_0$.} %
    \label{fig:paw_partitioning}             %
\end{figure}
The choice of $\alpha _0$ establishes a region of space around each atom, referred to as the augmentation sphere $U_{a_1}$, outside of which the sharp functions on that atom are negligible, as illustrated in Fig. \ref{fig:paw_partitioning}. 

\begin{equation}
    \hat{\phi}_\mu(\mathbf{r}) = \phi_\mu(\mathbf{r}) -\tilde{\phi}_\mu(\mathbf{r})  = 0,\quad \mathbf{r}\notin U_{a_1},\, \mu \in a_1 \label{eqn: outside sphere}
\end{equation}
For now, we assume that different augmentation spheres do not overlap.
\begin{equation}
    U_{a_i} \cap U_{a_j} = \emptyset,\quad i\neq j
\end{equation}
In practice, however, we find that allowing the spheres to overlap, while making the subsequent derivation inexact (c.f. Eqns. \ref{paw-part-sum}, \ref{dens-partition}, and \ref{paw-coulomb}), often reduces the error. We discuss this in more detail in Sec. \ref{alpha0} and in the \supinfo.

While the partitioning of AOs so far is straightforward, $\mathbf{J}$ and $\mathbf{K}$ are ultimately dependent on the pair AO densities
\begin{equation}
    \phi_\mu(\mathbf{r})\phi_\nu(\mathbf{r}) = \underbrace{\tilde{\phi}_\mu(\mathbf{r})\tilde{\phi}_\nu(\mathbf{r})}_\text{smooth} +
    \underbrace{\tilde{\phi}_\mu(\mathbf{r}) \hat{\phi}_\nu(\mathbf{r}) + \hat{\phi}_\mu(\mathbf{r})\tilde{\phi}_\nu(\mathbf{r}) + \hat{\phi}_\mu(\mathbf{r})\hat{\phi}_\nu(\mathbf{r})}_\text{sharp}
\end{equation}
Only the first term in the above expression is smooth and can be represented on the grid. The other three terms are too sharp to be resolved on the grid, so they are treated analytically. However, since $\phi_\mu$ and $\phi_\nu$ can have {\it different} centers, building $\mathbf{J}$ and $\mathbf{K}$ analytically would require general four-center two-electron integrals between AOs centered on {\it different} atoms, which leads to the $O(N^4)$ scaling. These integrals are avoided by approximating the portion of AOs {\it within each augmentation sphere}, $U_a$, with functions $\chi _P^{a}(\mathbf{r})$ {\it centered around each sphere} and coefficients $c_{P\mu}^{a}$.

\begin{align}
    \phi_\mu(\mathbf{r}) &\approx \sum_a \phi^a_\mu(\mathbf{r}) \equiv \sum_a\sum_P c^a_{P\mu} \chi^a_P(\mathbf{r}), \quad \mathbf{r} \in \bigcup_a U_a
    \label{paw-all-fit}\\ 
    \tilde{\phi}_\mu(\mathbf{r}) &\approx \sum_a\tilde{\phi}^a_\mu(\mathbf{r}) \equiv \sum_a\sum_P \tilde{c}^a_{P\mu} \chi^a_P(\mathbf{r}), \quad \mathbf{r} \in \bigcup_a U_a
    \label{paw-smooth-fit}
\end{align}

While $\chi^a_P(\mathbf{r})$, sometimes known as the ``partial waves'' in PAW literature, could be any general set of atom-centered functions, they are often chosen to be the primitive Gaussians centered on atom $a$ (or in our case, a slightly augmented set of Gaussians) for the GAPW variant. This guarantees the fit is exact within an AO's own augmentation sphere ($a=a_1$), as they are just the contraction coefficients. Within other atoms' spheres ($a \neq a_1$), the fit is an approximation.
Substituting this into Eqn. \ref{paw-expand} yields the final AO expression.

\begin{equation}
    \phi _\mu(\mathbf{r})= \tilde{\phi} _\mu(\mathbf{r})+\sum_a \left(\phi ^a _\mu(\mathbf{r})-\tilde{\phi} ^a _\mu(\mathbf{r})\right) = \tilde{\phi}_\mu(\mathbf{r})+\sum_a \hat{\phi} _\mu ^a(\mathbf{r})
    \label{paw-part-sum}
\end{equation}

Since we assumed augmentation spheres do not overlap, the above equation will be exact: while the fits on neighboring atoms may not be exact, they cancel perfectly between $\phi _\mu(\mathbf{r})$ and $\tilde{\phi}_\mu(\mathbf{r})$ because $\hat{\phi} _\mu(\mathbf{r})$ is zero inside other augmentation spheres ($U_{a\neq a_1}$).
Substituting the AO expression into the pair density gives
\begin{align}
    \begin{split}
    n_{\mu\nu}(\mathbf{r}) &= \tilde{\phi}_\mu(\mathbf{r})\tilde{\phi}_\nu(\mathbf{r})
    \\&+ \sum_a \left(\hat{\phi}^a_\mu(\mathbf{r})\tilde{\phi}_\nu(\mathbf{r})
    + \tilde{\phi}_\mu(\mathbf{r})\hat{\phi}^a_\nu(\mathbf{r})\right)
    \\&+ \sum_a\sum_b \hat{\phi}^a_\mu(\mathbf{r})\hat{\phi}^b_\nu(\mathbf{r})
    \label{eqn: pair density expansion}
    \end{split}
\end{align}

\begin{figure}[h!]
    \centering
    \begin{minipage}{\linewidth}
        \raggedright\textbf{(a)}\\
        \includegraphics[width=\linewidth]{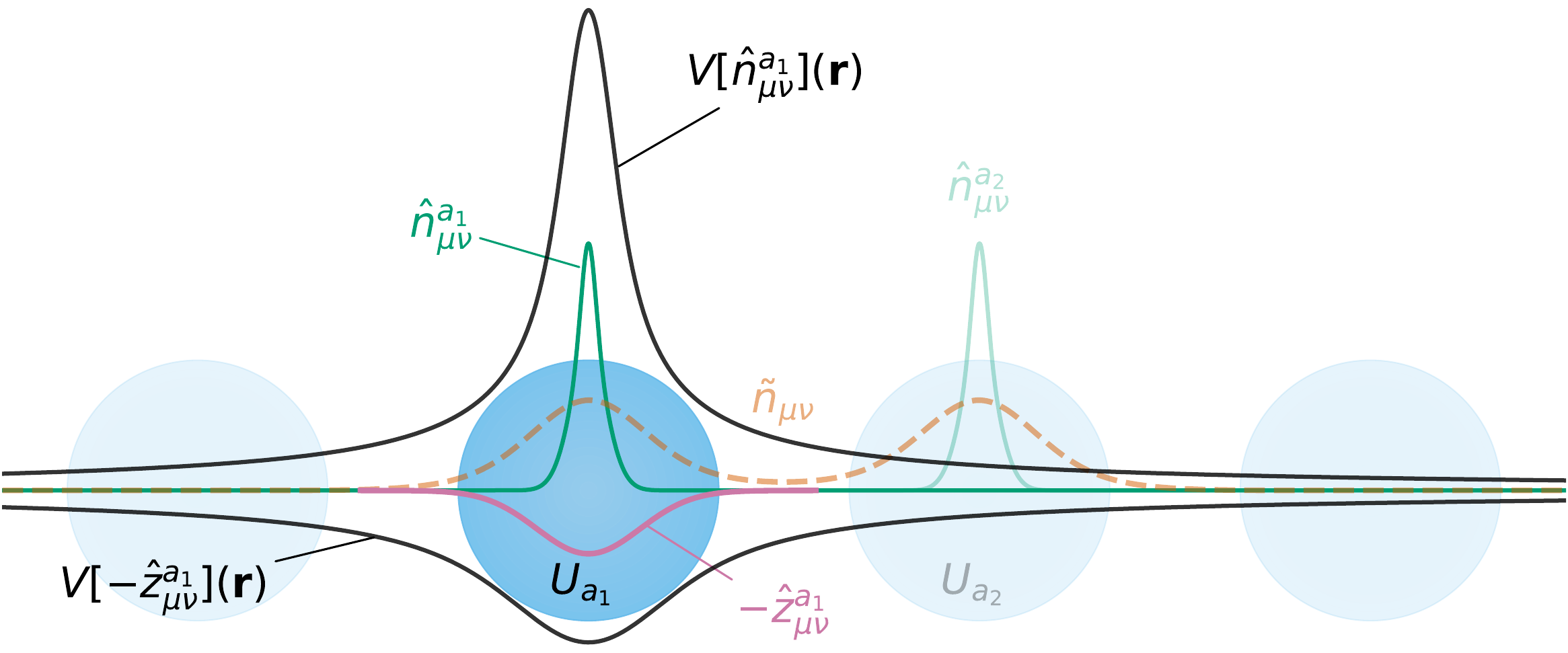}\\[4pt]
        \textbf{(b)}\\
        \includegraphics[width=\linewidth]{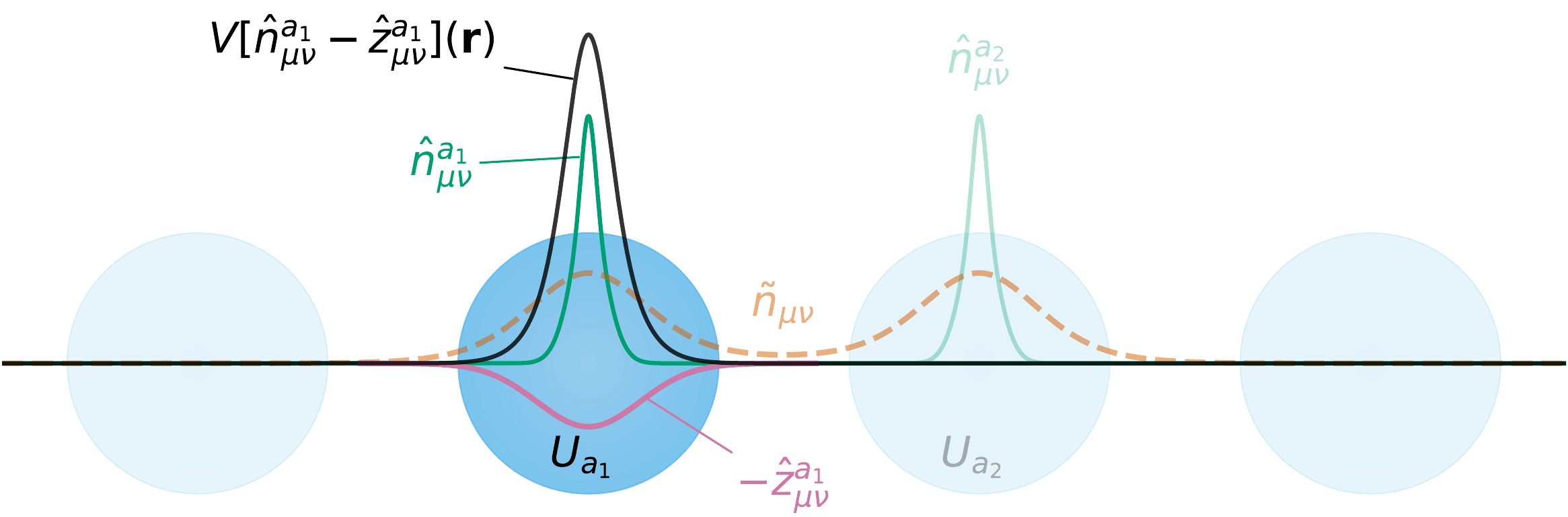}\\[4pt]
        \textbf{(c)}\\
        \includegraphics[width=\linewidth]{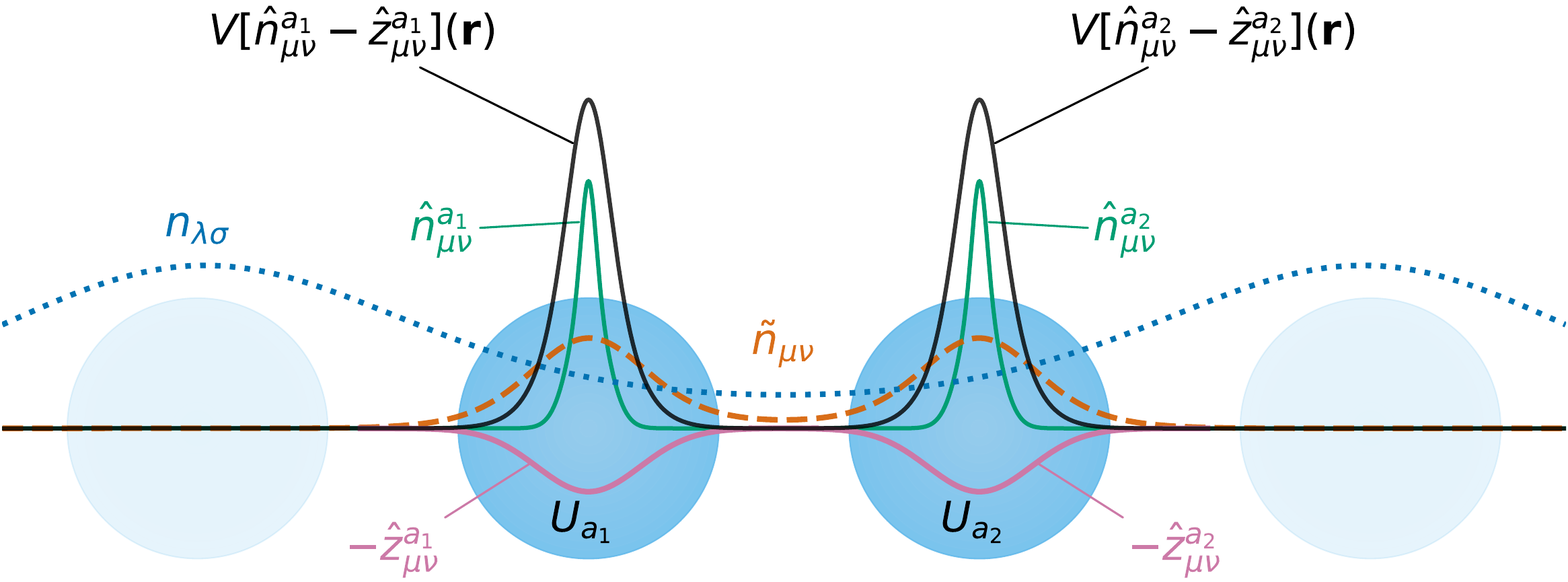}
    \end{minipage}
    \caption{Partition of the pair AO densities and the construction of compensating charge. $\tilde{n}_{\mu\nu}$ is the smooth portion of $n_{\mu\nu}$. (a) Sharp density $\hat{n}^{a_1}_{\mu\nu}$, compensating charge $-\hat{z}^{a_1}_{\mu\nu}$ and their potentials. (b) Net potential $V[\hat{n}^{a_1}_{\mu\nu}-\hat{z}^{a_1}_{\mu\nu}]$ localized within augmentation sphere $U_{a_1}$. (c) Net potentials of the sharp part of $n_{\mu\nu}$ is a sum over terms localized around each atom, so that its interaction with another pair AO density $n_{\lambda \sigma}$ also becomes a sum over terms around atoms.} %
    \label{fig:paw_compensation}
\end{figure}

Because $\hat{\phi}^a_\mu(\mathbf{r})$ and $\hat{\phi}^b_\nu(\mathbf{r})$ are sharp and therefore localized within their respective (non-overlapping) augmentation spheres, the double sum vanishes for $a \neq b$ when the spheres do not overlap, collapsing to a single sum over atoms.
For the same reason, we can write the sharp-smooth product as $\hat{\phi}_\mu^a(\mathbf{r})\tilde{\phi}_\nu(\mathbf{r}) \approx \hat{\phi}_\mu^a(\mathbf{r})\tilde{\phi}_\nu^a(\mathbf{r})$ because of Eqns. \ref{eqn: outside sphere} and
\ref{paw-smooth-fit}.
\begin{align}
    \begin{split}
    n_{\mu\nu}(\mathbf{r})&\approx \tilde{\phi}_\mu(\mathbf{r})\tilde{\phi}_\nu(\mathbf{r})
    \\&+ \sum_a \left(\hat{\phi}^a_\mu(\mathbf{r})\tilde{\phi}^a_\nu(\mathbf{r})
    + \tilde{\phi}^a_\mu(\mathbf{r})\hat{\phi}^a_\nu(\mathbf{r})
    + \hat{\phi}^a_\mu(\mathbf{r})\hat{\phi}^a_\nu(\mathbf{r})\right)
    \label{dens-partition}
    \end{split}
\end{align}
With non-overlapping spheres, this is the first (and only) unavoidable approximation, but it yields a clean partitioning between a delocalized, smooth density and a localized, one-center, sharp density confined to each augmentation sphere (Fig.
\ref{fig:paw_compensation}). If we define
\begin{align}
    \tilde{n}_{\mu\nu}(\mathbf{r}) &= \tilde{\phi}_\mu(\mathbf{r}) \tilde{\phi}_\nu(\mathbf{r})
    \label{smooth-dens}\\
    n^a_{\mu\nu}(\mathbf{r}) &= \phi^a_\mu (\mathbf{r}) \phi^a_\nu(\mathbf{r}) = \sum_{PQ} c^a_{P\mu}c^a_{Q\nu}\chi^a_P(\mathbf{r})\chi^a_Q(\mathbf{r})
    \label{atom-all-dens}\\
    \tilde{n}^a_{\mu\nu}(\mathbf{r}) &= \tilde{\phi}^a_\mu (\mathbf{r}) \tilde{\phi}^a_\nu(\mathbf{r}) = \sum_{PQ} \tilde{c}^a_{P\mu} \tilde{c}^a_{Q\nu}\chi^a_P(\mathbf{r})\chi^a_Q(\mathbf{r})
    \label{atom-smooth-dens}
\end{align}
we can rewrite Eqn. \ref{dens-partition} as
\begin{equation}
\begin{split}
    n_{\mu\nu}(\mathbf{r}) 
    &\approx \tilde{n}_{\mu\nu} (\mathbf{r}) + \sum_a \left(n^a_{\mu\nu}(\mathbf{r}) - \tilde{n}^a_{\mu\nu}(\mathbf{r})\right) = \tilde{n}_{\mu\nu} (\mathbf{r}) + \sum_a \hat{n}^a_{\mu\nu}(\mathbf{r})
\end{split}
\label{paw-dens-expand}
\end{equation}

Finally, one needs to construct the Coulomb integral between two pair densities $(n_{\mu\nu} | n_{\lambda\sigma})$ and ideally partition it similarly to Eqn. \ref{paw-expand} and \ref{paw-dens-expand}. Even though the sharp density is a sum of localized terms, its Coulomb potential is long-range and extends well beyond $U_a$ (Fig. \ref{fig:paw_compensation}(a)). Therefore, one needs to construct ``compensating charges'', $\hat{z}^a_{\mu\nu}(\mathbf{r})$, to localize the potential due to the sharp density within the augmentation sphere to ensure it only interacts with density in the same region (Fig. \ref{fig:paw_compensation} (b) and (c)).
Concretely, we need
\begin{equation}
    V[\hat{n}^a_{\mu\nu} - \hat{z}^a_{\mu\nu}](\mathbf{r}) = 0, \quad \mathbf{r} \notin U_a
    \label{comp-chg-def}
\end{equation}
The compensating charges that satisfy the above Eqn. \ref{comp-chg-def} should be constructed such that they have the same multipole moments as $\hat{n}^a_{\mu\nu}$ and are localized within their augmentation spheres. With this, we can rewrite
\begin{equation}
\begin{split}
    n_{\mu\nu}(\mathbf{r}) &= \tilde{n}_{\mu\nu} (\mathbf{r}) + \sum_a \hat{n}^a_{\mu\nu}(\mathbf{r})\\
    &=  \underbrace{\tilde{n}_{\mu\nu}(\mathbf{r}) + \sum_a \hat{z}^a_{\mu\nu}(\mathbf{r})}_{\text{Grid}} + \underbrace{\sum_a \left(\hat{n}^a_{\mu\nu}(\mathbf{r}) - \hat{z}^a_{\mu\nu}(\mathbf{r})\right)}_{\text{Analytical}}
\end{split}
\end{equation}
The long range portion is then instead reintroduced via the inclusion of the compensating charges in the smooth density. Using the fact that the compensated potential (Eqn. \ref{comp-chg-def}) is localized within (non-overlapping) augmentation spheres, we can again collapse the double sum and write the Coulomb integral as follows. 
\begin{align}
    (n_{\mu\nu} | n_{\lambda\sigma}) &\approx (\tilde{\rho}_{\mu\nu} | \tilde{\rho}_{\lambda\sigma}) + \sum_a \left((n^a_{\mu\nu} | n^a_{\lambda\sigma}) - (\tilde{\rho}^a_{\mu\nu} | \tilde{\rho}^a_{\lambda\sigma})\right)
    \label{paw-coulomb}\\
\tilde{\rho}_{\mu\nu}(\mathbf{r}) &= \tilde{n}_{\mu\nu}(\mathbf{r}) + \sum_a \hat{z}^a_{\mu\nu}(\mathbf{r})\\
\tilde{\rho}^a_{\mu\nu}(\mathbf{r}) &= \tilde{n}^a_{\mu\nu}(\mathbf{r}) + \hat{z}^a_{\mu\nu}(\mathbf{r})
\end{align}

At last, we have achieved our goal: 
the first term in Eqn. \ref{paw-coulomb} is evaluated on a coarse grid, while the remaining atom-centered terms involve tensor contractions between fitting coefficients and analytical two-electron integrals between primitives on each atom.

\subsubsection{Choosing $\alpha_0$} \label{alpha0}
As shown above, the degree of GAPW approximation depends on a single set of parameters $\{\alpha^{a_i}_0\}_{i=1}^N$.
In order to understand how different values of $\alpha_0$ affect the error, we consider the two limiting cases with a fixed grid density (or, equivalently, plane-wave cutoff).
When $\alpha_0 \rightarrow \infty$, the augmentation spheres shrink to points, so all errors from the GAPW approximation vanish.
Therefore, error in this limit, $E_a^{\alpha _0 \rightarrow \infty}$, comes from representing arbitrarily sharp orbitals and compensating charges on the coarse grid.
When $\alpha_0 \rightarrow 0$, the opposite occurs: we have errors from overlapping augmentation spheres and the atom-centered fits (Eqns.
\ref{paw-all-fit} and \ref{paw-smooth-fit}), denoted by $E_a^{\alpha _0 \rightarrow 0}$.
These competing sources of error drive $\alpha _0$ in two opposite directions, and thus the optimal $\alpha _0$ resides in a proverbial ``Goldilocks zone''.

Current implementations fix the $\alpha_0$ partition in advance, either with a single $\alpha _0$ for each element\cite{kuhne2020cp2k} or with a set of fixed numerical functions as partial waves.\cite{kresse1999ultrasoft,mortensen2024gpaw}
Here, we instead determine $\alpha _0$ at the start of each calculation, based on the input geometry, basis set, and grid density, by minimizing an estimate of the total error, details of which may be found in the \supinfo.

\begin{align}
  \alpha_{0, \text{elem}} &= \arg\min_{\alpha_0}\ \max_{a\in\text{elem}}\ E_a(\alpha_0),\label{eqn: alpha0}\\
  E_a(\alpha_0) &= E_a^{\alpha_0 \rightarrow \infty}(\alpha_0) + E_a^{\alpha_0 \rightarrow 0} (\alpha_0)
\end{align}

For simplicity, all atoms of the same element share a single $\alpha_0$, since their basis sets are identical.

\subsection{Near-Linear $\mathbf{J}$}

Before moving on to $\mathbf{K}$, we will briefly discuss the numerical techniques we use to achieve near-linear scaling in constructing the Coulomb matrix $\mathbf{J}$. Replacing the two-electron integrals in Eqn. \ref{eqn: J analytic} with the GAPW approximation in Eqn. \ref{paw-coulomb} yields the following.
\begin{equation}
\begin{split}
    J_{\mu\nu} 
    &= \sum_{\lambda \sigma} P_{\lambda \sigma}(\tilde{\rho}_{\mu\nu} | \tilde{\rho}_{\lambda \sigma})\\
    &\quad+ \sum_{a} \sum_{\lambda \sigma \in U_a} P_{\lambda \sigma}^a \left((n^a_{\mu\nu} | n^a_{\lambda \sigma}) - (\tilde{\rho}^a_{\mu\nu} | \tilde{\rho}^a_{\lambda \sigma})\right)
\end{split}
\end{equation}
Evaluating the first term involves the following three steps:
(1) construct the total density on the grid $\tilde{\rho}(\mathbf{r}) = \sum_{\lambda\sigma} P_{\lambda\sigma} \tilde{\rho}_{\lambda\sigma}(\mathbf{r})$,
(2) apply FFT (with a truncated real-space Coulomb kernel to avoid periodic images) to obtain the potential $V\left[\tilde{\rho}\right](\mathbf{r})$, and
(3) take the dot product between the potential and $\tilde{\rho}_{\mu\nu} (\mathbf{r})$ for each $\mu\nu$ pair to obtain the full matrix.
Steps (1) and (3) both cost $O(N_{\text{AO}}^2 N_{\text{grid}})$, whereas step (2) costs $O(N_{\text{grid}} \log N_{\text{grid}})$.
However, the cubic scaling is easily avoided by exploiting the locality of GTOs.
For step (1), the density is constructed by iterating through every grid point.
For each grid point, $\mathbf{r}_g$, there are only $O(1)$ AOs that have non-negligible support, as a result of the exponential decay of Gaussians.
By limiting the sum to this small set of AOs, the contraction at each grid point becomes $O(1)$ and
the full density construction scales as $O(N_{\text{grid}})$.
Similar locality arguments apply to step (3), thus lowering the scaling to that of term (2), $O(N_{\text{grid}} \log N_{\text{grid}})$. Since the number of grid points grows linearly with system size, $\mathbf{J}$ is therefore constructed in near-linear time.
We note that in practice, the evaluation of this term is further sped up by using the multigrid approach.\cite{li2026implementation}

Each of the remaining atom-centered terms involves tensor contractions between tensors that have $O(1)$  size. $P^a_{\lambda\sigma}$ is an $O(1)$ slice of the full density matrix because $\lambda, \sigma$ only include the AOs that have non-zero contribution in $U_a$, which does not grow with system size due to the locality of AOs. Similarly, the fitting coefficients are also $O(1)$ tensors. The two-electron integrals are also $O(1)$ tensors because the number of basis functions for a given atom does not grow with system size.

\subsection{Asymptotically Linear Exchange Build}

With $\mathbf{J}$ now computed in near-linear time, our focus shifts to $\mathbf{K}$. As in $\mathbf{J}$, replacing the two-electron integrals in Eqn. \ref{eqn: K analytic} with the GAPW approximation in Eqn. \ref{paw-coulomb} yields the following.

\begin{equation}
\begin{split}
    K_{\mu\nu} 
    &= \sum_{\lambda \sigma} P_{\lambda \sigma}(\tilde{\rho}_{\mu\lambda} | \tilde{\rho}_{\nu \sigma})\\
    &\quad+ \sum_{a} \sum_{\lambda \sigma \in U_a} P_{\lambda \sigma}^a \left((n^a_{\mu\lambda} | n^a_{\nu \sigma}) - (\tilde{\rho}^a_{\mu\lambda} | \tilde{\rho}^a_{\nu \sigma})\right) \label{eqn: paw K}
\end{split}
\end{equation}

The second term above, like its counterpart in $\mathbf{J}$, is linear scaling in the number of atoms, $O(N_\text{atom})$, leaving only the first term as the focus for achieving asymptotically linear scaling. This section will work its way step by step towards this goal through a series of techniques, beginning with ISDF, followed by the locality of AOs, and finally the sparsity of the density matrix.

\subsubsection{Interpolative Separable Density Fitting} \label{sec: isdf}

 In traditional ISDF, the pair AO densities are replaced by a linear combination of ISDF functions, $\xi _x$, which interpolate the densities at a set of interpolation points, $\mathbf{r}_x$.

\begin{equation}
    \phi _\mu(\mathbf{r})\phi_\nu(\mathbf{r})\approx\sum _x\phi_\mu(\mathbf{r}_x)\phi_\nu(\mathbf{r}_x)\xi_x(\mathbf{r}) \label{eqn: isdf}
\end{equation}

In our case, the same set of ISDF functions interpolates both the smooth pair AO densities and the compensating charges.

\begin{align}
    \tilde{\phi} _\mu(\mathbf{r})\tilde{\phi}_\nu(\mathbf{r})&\approx\sum _x\tilde{\phi}_\mu(\mathbf{r}_x)\tilde{\phi}_\nu(\mathbf{r}_x)\xi_x(\mathbf{r}) \label{eqn: smooth isdf}\\
    \hat{z}_{\mu\nu}^a(\mathbf{r})&\approx \sum _x \hat{z}_{\mu\nu}^a(\mathbf{r}_x)\xi_x(\mathbf{r})
\end{align}

In practice, rather than interpolate each compensating charge individually, we interpolate the small atom-centered sets of Gaussians, $g^a_L(\mathbf{r})$, from which they are constructed. Since each compensating charge is a linear combination of these functions, this is sufficient to interpolate every compensating charge. Substituting these expressions for both electron coordinates in the first term of Eqn. \ref{eqn: paw K} results in the following expression.

\begin{align}
    V_{xy}&=\iint\frac{\xi_x(\mathbf{r}_1)\xi_y(\mathbf{r}_2)}{|\mathbf{r}_1-\mathbf{r}_2|}d\mathbf{r}_1d\mathbf{r}_2 \label{eqn: isdf coulomb}\\
    \begin{split}
        K_{\mu\nu}&\leftarrow\sum _{xy} \tilde{\phi}_\mu(\mathbf{r}_x)
        \left[V_{xy}\left(\sum_{\lambda\sigma}\tilde{\phi}_{\lambda}(\mathbf{r}_x)P_{\lambda\sigma}\tilde{\phi}_{\sigma}(\mathbf{r}_y)\right)\right]\tilde{\phi}_\nu(\mathbf{r}_y)\\
        &+ \sum_a\sum _{x}\tilde{\phi}_\mu(\mathbf{r}_x)\left[\sum _{\sigma \in U_a}\left(\sum _\lambda \tilde{\phi}_\lambda(\mathbf{r}_x)P_{\lambda \sigma}\right)\left(\sum _yV_{xy}\hat{z}^a_{\nu\sigma}(\mathbf{r}_y)\right)\right]\\
        &+ \sum_a\sum _{x}\tilde{\phi}_\nu(\mathbf{r}_x)\left[\sum _{\lambda \in U_a}\left(\sum _\sigma \tilde{\phi}_\sigma(\mathbf{r}_x)P_{\lambda \sigma}\right)\left(\sum _yV_{xy}\hat{z}^a_{\mu\lambda}(\mathbf{r}_y)\right)\right]\\
        &+\sum _{ab}\sum_{\lambda\in U_a}\sum_{\sigma\in U_b}P_{\lambda \sigma}
        \left[\sum _{x}\hat{z}_{\mu\lambda}^a(\mathbf{r}_x)\left(\sum_y V_{xy}\hat{z}_{\nu\sigma}^b(\mathbf{r}_y)\right)\right]
        \label{eqn: K isdf}
    \end{split}
\end{align}

While these equations look complicated, there are a few important points to notice. In the first line, the separability of Eqn. \ref{eqn: isdf} is on full display: the density matrix is first transformed onto the interpolation points, after which each contraction involves at most two-index tensors. Because the number of interpolation points scales linearly with system size, this term scales as $O(N^3)$. While the remaining lines may appear to scale more steeply due to the compensating charge $\hat{z}_{\mu\nu}^a$, each compensating charge limits its respective orbital indices to only an $O(1)$ subset of the AOs that overlap its augmentation sphere, as in $\mathbf{J}$, and thus these terms similarly scale no worse than $O(N^3)$. 

Though taken for granted so far, the accuracy and the efficiency of this approach hinge on the determination of the interpolating functions and points. Imagine for a moment that a set of interpolation points was already selected. The interpolating functions are then determined via a least-squares fit to the original functions, $f(\mathbf{r})$, where $f(\mathbf{r})$ in this case includes both the smooth pair AO densities and the atom-centered Gaussians $g_L^a(\mathbf{r})$.

\begin{equation}
    \min _{\xi_x}\sum _{f}\sum_\mathbf{r} |f(\mathbf{r})-\sum_x f(\mathbf{r}_x)\xi_x(\mathbf{r})|^2 \label{eqn: isdf min}
\end{equation}

This minimization is equivalent to solving a linear set of equations with the kernel $Z(\mathbf{r},\mathbf{r}')$.

\begin{align}
    Z(\mathbf{r},\mathbf{r}')&=\sum_{\mu\leq \nu}\tilde{\phi}_\mu (\mathbf{r})\tilde{\phi}_\nu(\mathbf{r})\tilde{\phi}_\mu(\mathbf{r}')\tilde{\phi}_\nu(\mathbf{r}')
    +\sum_a\sum _L g_L^a(\mathbf{r})g_L^a(\mathbf{r}')\\
    &=\frac{1}{2}\left[\left(\sum_{\mu}\tilde{\phi} _\mu (\mathbf{r}) \tilde{\phi}_\mu (\mathbf{r}')\right)^2 + \sum_\mu \tilde{\phi}_\mu(\mathbf{r})^2\tilde{\phi}_\mu(\mathbf{r}')^2\right]\\
    &+\sum_a\sum _L g_L^a(\mathbf{r})g_L^a(\mathbf{r}')\notag \\
    Z(\mathbf{r}_x,\mathbf{r})&=\sum_yZ(\mathbf{r}_x,\mathbf{r}_y)\xi_y(\mathbf{r}) \label{eqn: isdf lin eq}
\end{align}

This leaves only the determination of the interpolation points themselves, which we determine via a pivoted Cholesky decomposition\cite{harbrecht2012low,matthews2020improved} of $Z$. At each iteration of the Cholesky, the evaluated diagonal is equivalent to the residual error in Eqn. \ref{eqn: isdf min}, and thus the error in the fit can be strictly controlled to a tolerance by selecting pivots until the maximum diagonal element is below the threshold. While the pivots selected by pivoted Cholesky are not necessarily optimal, as the algorithm is a greedy one, the entire procedure is efficient and provides strict control over the error. Nevertheless, this strict error tolerance does not necessarily translate to a maximum error in $\mathbf{K}$, as the Coulomb operator is not accounted for in the ISDF procedure, though in our experience the errors are often of similar magnitude to the tolerance.  

\begin{figure}[h]
    \centering
    \includegraphics[width=\linewidth]{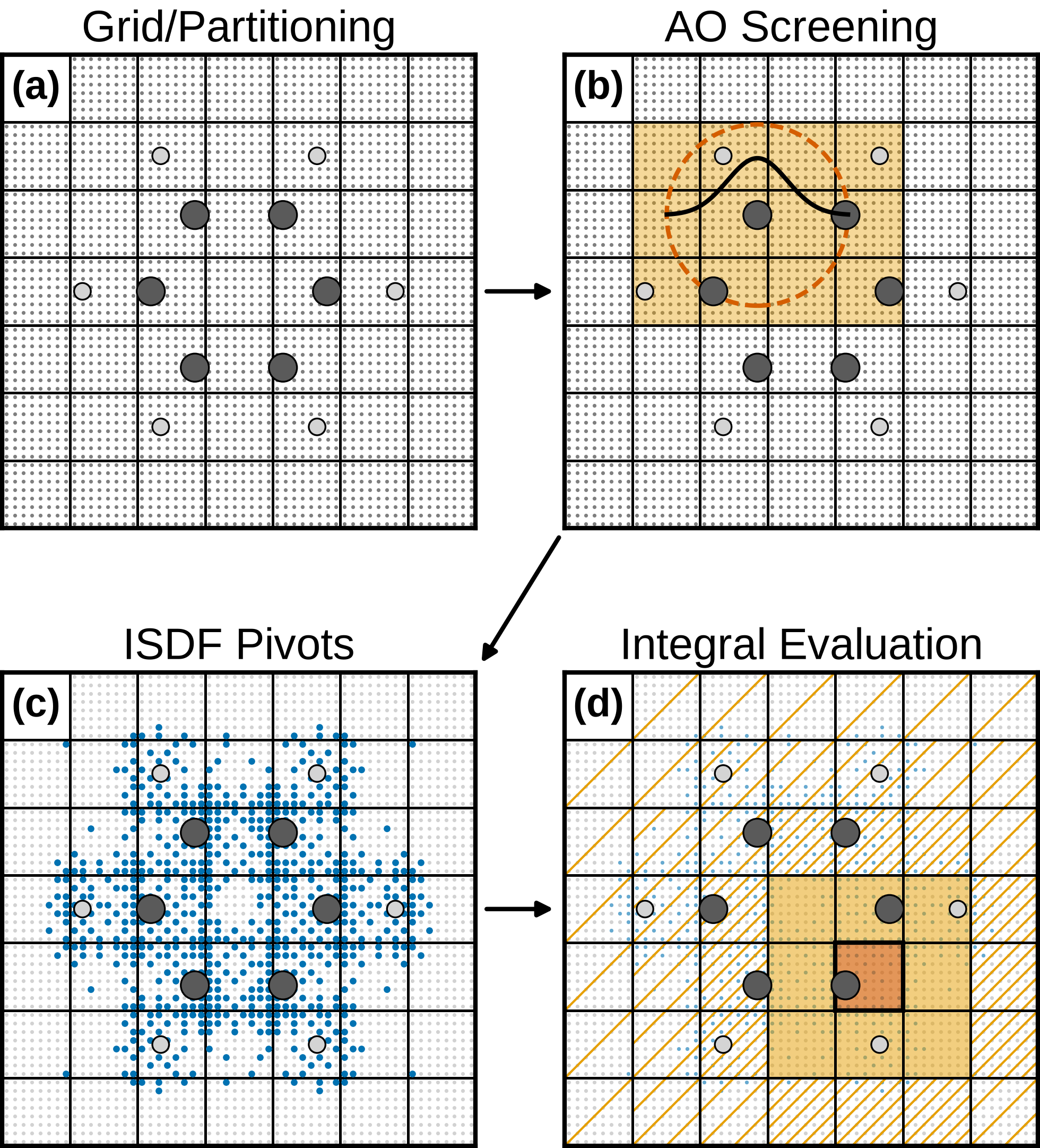}
    \caption{Schematic illustrating the one-time setup procedure per calculation (cell size and grid density chosen for visual clarity). (a) The uniform grid is partitioned into uniform cells. (b) Effective radii (red) for AOs and compensating charges determine overlap with cells (yellow), representing non-negligible contributions. (c) ISDF pivot points (blue) are determined per cell, with ISDF functions localized to their cells. (d) ISDF integrals are evaluated (for a source cell in red) using FFT for near-field integrals (solid yellow) and on-the-fly FMM for far-field integrals (striped yellow) at different expansion orders (denser stripes represent higher orders).}
    \label{fig:setup}
\end{figure}

\subsubsection{AO Locality in $\mathbf{K}$}

As in $\mathbf{J}$, we make use of the locality of the AOs to further reduce scaling in $\mathbf{K}$. The entire procedure, which we describe here, is illustrated in Fig. \ref{fig:setup}. We begin by splitting the uniform grid into smaller cubic cells (Fig. \ref{fig:setup}a), in our case 14 grid points per axis or 2,744 grid points per cell total, where each cell contains only $O(1)$ non-negligible AOs (and compensating charges). To determine this set of AOs quickly in each cell, we follow the techniques of Neese et al.\cite{neese2009efficient} and assign each AO an effective radius (Fig. \ref{fig:setup}b), beyond which its value falls below some threshold (in our case, $10^{-6}$). The compensating charges, with their augmentation spheres, already have a similar set of radii. With these radii, we can quickly determine which cells the AOs (and compensating charges) overlap across the entire system.

With the AOs partitioned into their respective cells, the ISDF techniques in the previous section are now performed separately in each cell, an approach known as local ISDF (Fig. \ref{fig:setup}c).
This carries two main benefits: first, the cost of ISDF per cell is $O(1)$ because the number of AOs per cell is effectively constant.
Second, the ISDF functions themselves become confined and thus localized to their cells by construction,
which enables additional savings in the evaluation and storage of the integrals in Eqn.
\ref{eqn: isdf coulomb}. 
Because the ISDF functions are localized, we evaluate these integrals using two different approaches: an FFT-based near-field evaluation and an FMM-based far-field evaluation (Fig. \ref{fig:setup}d).
For ISDF functions within the same or adjacent cells (including diagonals), we compute and store their integrals by utilizing the numerically exact near-field approach, in order to appropriately handle the sharpness of the Coulomb singularity.
For functions belonging to more distant cells, we use an approximate FMM form which is computed on the fly as needed during $\mathbf{K}$ construction.
In this way, the memory requirement for the local ISDF procedure becomes only $O(N)$ for the entire system, as only information for each cell and its immediate neighbors is retained. We note that unlike its typical use in Coulomb problems, FMM only reduces the prefactor and not the scaling in our application, as the contraction across the density matrix breaks the usual separable source-target structure.
More details regarding the integral construction may be found in the \supinfo.

Once the ISDF setup is complete, the exchange build need only consider the interaction between all pairs of the smaller cells, each pair requiring $O(1)$ work, and thus $O(N^2)$ scaling for the entire system. Therefore, while locality reduces the scaling from $O(N^3)$ to $O(N^2)$, the final step to asymptotic $O(N)$ scaling can only be achieved by screening the density matrix contribution itself.

\subsubsection{Density Screening}

The final leap to asymptotic $O(N)$ scaling is achieved by recognizing that the density matrix evaluated on a grid decays exponentially with the distance between two points in systems with a nonzero HOMO-LUMO gap (and algebraically otherwise).\cite{kohn1996density,ismail1999locality,goedecker1999linear} By screening the evaluation of cell pairs with respect to the density matrix elements between them, every cell in a gapped system has only $O(1)$ non-negligible partners rather than all other cells, thus leading to the asymptotic $O(N)$ scaling.

In practice, we screen the density matrix in two steps: first through a cheap upper bound, and second through a tighter grid density evaluation. Both are derived from the innermost portion of the first line in Eqn. \ref{eqn: K isdf}, which represents the transformation of the density matrix onto the ISDF interpolation points. We note, however, that instead of only evaluating the smooth AO contribution, we evaluate the entire AO's contribution in order to fold in the effects of the compensating charge pieces as well. Furthermore, both screens are conducted on the ISDF interpolation points, $\mathbf{r}_x$, and not the original uniform grid. For a pair of cells $m$ and $n$, the first screen is derived through application of the triangle inequality to the grid transformation, followed by replacing the AO values on the interpolation points with each AO's maximum value within a given cell, thereby resulting in a cheap vector-matrix-vector multiplication.

\begin{align}
    \max _{\mathbf{r}_x\in m,\mathbf{r}_y\in n}|P(\mathbf{r}_x,\mathbf{r}_y)|&=\max _{\mathbf{r}_x\in m,\mathbf{r}_y \in n}\left|\sum_{\lambda\sigma}\phi_{\lambda}(\mathbf{r}_x)P_{\lambda \sigma}\phi _\sigma (\mathbf{r}_y)\right| \label{eqn: density screen}\\
    &\leq \max _{\mathbf{r}_x \in m,\mathbf{r}_y \in n}\sum _{\lambda \sigma}\left| \phi _\lambda(\mathbf{r}_x)\right|\left| P_{\lambda \sigma}\right|\left| \phi _\sigma(\mathbf{r}_y)\right|\\
    &\leq \sum _{\lambda \sigma} \max _{\mathbf{r}_x \in m} \left| \phi_\lambda(\mathbf{r}_x)\right| \left| P _{\lambda \sigma}\right| \max _{\mathbf{r}_y \in n} \left| \phi_\sigma(\mathbf{r}_y)\right| \label{eqn: prescreen}
\end{align}

Using sparse matrix multiplication in this screen enables efficient global determination of all surviving cell pairs, while simultaneously avoiding the seemingly $O(N^2)$ scaling of the matrix-vector product by leveraging the sparsity of $P_{\lambda \sigma}$ itself.

The first screen, while efficient, discards the cancellation between oppositely signed contributions, and thus is overly conservative. Therefore, in the second screen we probe the maximum value of the real-space density matrix (Eqn. \ref{eqn: density screen}) directly. For each cell pair surviving the first screen, we utilize a rook search\cite{poole2000rook} to quickly locate the maximum element of the density matrix on the interpolation points across the two cells.
\textcolor{black}{Starting from a few seed points in $\mathbf{r}_x$, each step evaluates Eqn. \ref{eqn: density screen} over all $\mathbf{r}_y$, and subsequently selects the $\mathbf{r}_y$ with the largest magnitude real-space density matrix element. These $\mathbf{r}_y$ are then used similarly to search over all $\mathbf{r}_x$ to find the values which again yield the largest magnitude real-space density matrix element. These steps alternate until the search returns to a row or column it has already encountered, or in other words, an element which is both the maximum of its row and column in the matrix $P_{xy}$.}

Since the rook search only evaluates a few of the interpolation points at a time, this iterative search is significantly cheaper than construction of the entire real-space density matrix. Furthermore, when given a few good starting seeds (we use four per cell), the rook search nearly always finds the exact maximum in our tests. While finding the exact maximum is not guaranteed, it is unlikely to significantly underestimate because the cells are small and the density matrix on the grid itself decays relatively smoothly. To determine the starting seeds, we take a pivoted Cholesky decomposition of the AO values within each cell to yield a set of high-valued, yet linearly independent, interpolation points.

With that, the details necessary to reduce $\mathbf{J}$ to near-linear scaling and $\mathbf{K}$ to asymptotic linear scaling have been outlined. In addition, we utilize several optimizations to reduce the prefactor of some terms, the details of which may be found in the \supinfo.

\section{Computational Methods}

SPLICE calculations were performed in a custom PySCF extension, analytic HF and RI-JK calculations in PySCF,\cite{sun2018pyscf,sun2020recent} and RIJCOSX calculations in ORCA\cite{neese2025software} with TightSCF.
To maintain an equivalent comparison between SPLICE, RI-JK, and RIJCOSX, the ORCA keyword DirectResetFreq was set to 1, disabling incremental Fock builds.
The loose, normal, tight, and extra tight SPLICE thresholds correspond to (kinetic energy cutoff, ISDF tolerance) pairings of (40 Ha, $10^{-4}$), (50 Ha, $10^{-5}$), (75 Ha, $10^{-6}$), and (150 Ha, $10^{-7}$).
The box for the uniform grid is determined automatically as the smallest box size which contains the most diffuse primitive Gaussians such that all values outside are below a threshold, in our case $10^{-13}$.
All other SPLICE thresholds, like the screening cutoff and FMM thresholds, are chosen such that they produce errors roughly an order of magnitude lower than the ISDF tolerance.
Convergence was considered achieved when the energy changed by less than $10^{-6}$ Ha for the loose and normal thresholds, $10^{-7}$ Ha for the tight threshold, and $10^{-8}$ Ha for the extra tight threshold.
The cc-pV$X$Z basis sets\cite{dunning1989gaussian,woon1993gaussian,woon1994gaussian,balabanov2005systematically} were used for every element except K, which used def2-SVP and def2-TZVP.\cite{weigend2005balanced} Memory settings used match the resources available on the node, and all other inputs and codes utilize their default settings.

Timing results were obtained on 64 cores of a single computational node containing two AMD EPYC ``Rome'' 7742 CPUs with either 256 or 512 GB of RAM, depending on the system size.
Per-iteration $\mathbf{J}$ and $\mathbf{K}$ times were averaged over each run's Fock builds, and each reported time is the mean of at least two independent runs.
Because RI-JK is exceedingly expensive for the larger systems, those runs were limited to 5-10 iterations. In the log-log fits, only system sizes of 40 carbons/waters or larger were fit, with the exception of RI-JK which fit all its points.

Geometries for the accuracy benchmark were obtained from 14 subsets of the GMTKN55 v2 benchmark set:\cite{goerigk2017look} SIE4x4, W4-11, BH76, RSE43, BHROT27, RC21, BHPERI, ISO34, S66, WATER27, Amino20x4, MCONF, PCONF21, and ISOL24.
Geometries for the alkane timing series were generated in an all-trans configuration using C-C and C-H bond lengths of 1.53 and 1.09 \AA, C-C-C and H-C-H angles of 112$^\circ$ and 107$^\circ$, and tetrahedral methyl groups.

All remaining geometries were obtained from short classical molecular dynamics (MD) simulations in LAMMPS\cite{thompson2022lammps} (water series) or OpenMM\cite{eastman2024openmm} (all others), using TIP4P/2005\cite{abascal2005general} water for the water series and TIP3P\cite{jorgensen1983comparison} elsewhere, ff14SB\cite{maier2015ff14sb} for the protein, Joung-Cheatham ions,\cite{joung2008determination} TraPPE CO$_2$,\cite{potoff2001vapor} and GAFF2\cite{wang2004development,case2023ambertools} or OpenFF Sage\cite{boothroyd2023development} with AM1-BCC charges\cite{jakalian2000fast,jakalian2002fast} for the remaining molecules.
For the water series, a periodic box of 8,000 waters was equilibrated at 298 K and 1 atm to a density near 1 g/mL, and spheres were cut by taking the $n$ waters closest to a central water molecule by oxygen-oxygen distance.
The KHCO$_3$ system was generated similarly, with five K$^+$, five HCO$_3^-$, and two CO$_2$ placed in a larger water droplet before removing all waters farther than 8 \AA{} from any solute heavy atom.
The Zn triad is the zinc analogue of the carotene-porphyrin-fullerene triad of Liddell et al.,\cite{liddell1997photoinduced} with the porphyrin $\beta$-alkyl groups replaced by hydrogen and the porphyrin core taken from the crystal structure of zinc tetra(\textit{p}-tolyl)porphyrin.\cite{nandi2014pitfalls,gravzulis2012crystallography} After a vacuum minimization, the triad was held rigid in a periodic box of 2-MeTHF before removing all solvent beyond 5\AA.
Finally, the HP35 system began with the crystal structure of Chiu et al. (PDB 1YRF)\cite{chiu2005high} before adding water and two Cl$^-$ counterions and again removing all solvent beyond 5 \AA.
Each cut cluster was relaxed in vacuum before use.
While more careful generation of the geometries on these three large systems could be done, we believe that these techniques produce geometries realistic enough to provide fair timing analyses.

\section{Results}

\begin{table*}[ht!]
\centering
\caption{Mean absolute HF error $\pm$ one standard deviation against analytic HF on 14 subsets of the GMTKN55 v2 benchmark set in cc-pVDZ and cc-pVTZ bases; per atom errors in $\mu$Ha/atom and reaction errors in $\mu$Ha; J/K: mean absolute SPLICE error per atom in the Coulomb (J) / exchange (K) energy, each evaluated on the converged analytic HF density, in $\mu$Ha/atom.}
\label{tab:gmtkn55_summary}
\small
\setlength{\tabcolsep}{4pt}
\begin{tabular}{llcccccc}
\toprule
 &  &  &  & \multicolumn{4}{c}{SPLICE} \\
\cmidrule(lr){5-8}
Basis & Error & RIJCOSX & RI-JK & loose & normal & tight & extra tight \\
\midrule
cc-pVDZ & per atom & $28.59 \pm 16.20$ & $34.83 \pm 39.05$ & $826.12 \pm 816.48$ & $102.65 \pm 142.77$ & $9.12 \pm 17.64$ & $3.19 \pm 3.61$ \\
 & J/K & -- & -- & $86.09 / 693.31$ & $76.98 / 30.50$ & $10.71 / 4.31$ & $4.25 / 1.38$ \\
 & reaction & $62.29 \pm 83.21$ & $70.74 \pm 150.53$ & $4034.15 \pm 5912.43$ & $319.53 \pm 454.67$ & $36.64 \pm 76.49$ & $10.09 \pm 14.71$ \\
\midrule
cc-pVTZ & per atom & $28.66 \pm 15.06$ & $11.80 \pm 12.99$ & $205.85 \pm 381.98$ & $21.80 \pm 34.17$ & $2.82 \pm 5.06$ & $0.32 \pm 0.68$ \\
 & J/K & -- & -- & $35.88 / 185.36$ & $8.37 / 16.18$ & $1.77 / 1.57$ & $0.25 / 0.23$ \\
 & reaction & $73.50 \pm 139.72$ & $24.27 \pm 46.84$ & $1975.31 \pm 3696.86$ & $169.49 \pm 192.96$ & $12.54 \pm 18.73$ & $3.54 \pm 5.42$ \\
\bottomrule
\end{tabular}
\label{tab: accuracy}
\end{table*}

\begin{figure}[h!]
 \centering
 \includegraphics[]{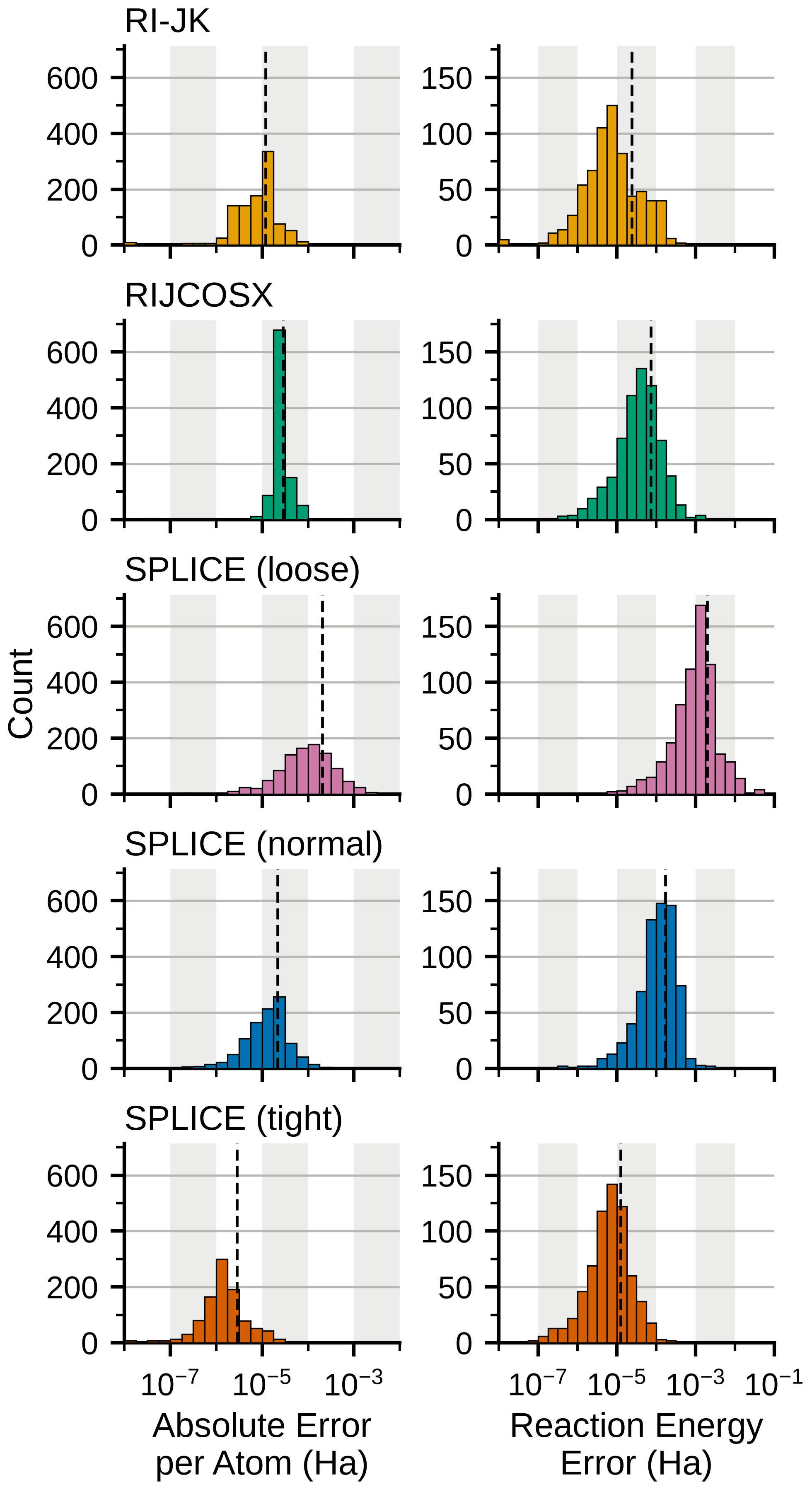}
 \caption{Absolute HF errors in the cc-pVTZ basis relative to analytic HF on 14 subsets of the GMTKN55 v2 benchmark set. The left column contains absolute errors per atom, while the right contains absolute reaction energy errors. Vertical dashed lines represent average errors.}
 \label{fig: accuracy}
\end{figure}

Before moving to the computational performance of the code itself, we first must verify its accuracy with respect to analytic HF, alongside other codes, in order to make a fair comparison. To this end, we compare the accuracy of our SPLICE approach against traditional RI-JK and RIJCOSX in numerous subsets from the GMTKN55 v2 benchmark set,\cite{goerigk2017look} the results of which are summarized in Fig. \ref{fig: accuracy} and Table \ref{tab: accuracy}.

\subsection{Accuracy Benchmark}

Looking first at the absolute energy errors, RIJCOSX and RI-JK both have very good accuracy in either basis set, well below mHa errors. RIJCOSX appears to have relatively consistent error across the two bases, whereas RI-JK improves significantly between the cc-pVDZ and cc-pVTZ bases, which can be explained by the more complete span of its default auxiliary basis in the larger basis. This leads RIJCOSX to be slightly more accurate in cc-pVDZ, while RI-JK is more accurate in cc-pVTZ. In terms of spread, RI-JK has a standard deviation similar to its average error, while RIJCOSX has a slightly tighter spread relative to its average error.

Focusing now on the SPLICE approach, within a basis, moving to tighter and tighter accuracy tiers roughly increases accuracy by an order of magnitude per tier, highlighting the systematic improvability of the grid and ISDF-based errors in the $\mathbf{J}$ and $\mathbf{K}$ construction. However, the improvement from tight to extra tight in the cc-pVDZ basis is smaller, likely indicating a cc-pVDZ GAPW error on the order of $\mu$Ha. As in RI-JK, the GAPW error is reduced by going to more complete basis sets
\textcolor{black}{as a result of the partial waves in Eqns. \ref{paw-all-fit} and \ref{paw-smooth-fit} themselves becoming more complete,}
which is exemplified by the improvement in cc-pVTZ.
The SPLICE approach has a larger spread than either the RIJCOSX or RI-JK approaches, with a standard deviation up to double that of its average error. In terms of magnitude of error, the SPLICE absolute error is $\sim3-4\times$ larger than RIJCOSX and RI-JK in cc-pVDZ, but between the two in cc-pVTZ at the normal threshold, while at the tight threshold it is more accurate than either in either basis set. The loose threshold, which is dominated by $\mathbf{K}$ error, approaches mHa error per atom in cc-pVDZ, and thus would not be recommended for general use, while the extra tight provides extremely accurate $\sim\mu$Ha accuracy.

Transitioning now to the reaction energy errors, all methods have higher error than their absolute errors per atom in both bases. The tighter spread of RIJCOSX diminishes when looking at reaction errors, with both RIJCOSX and RI-JK having standard deviations approximately double that of their average errors. Interestingly, rather than carrying over its higher absolute error spread, the SPLICE approach has a spread relative to its mean error that is comparable to both RIJCOSX and RI-JK. However, the ratio of the reaction error to the absolute per atom error is significantly larger in SPLICE, at some points nearly an entire order of magnitude larger, compared with roughly a doubling of RIJCOSX and RI-JK.
This renders the normal accuracy tier significantly less accurate than both RIJCOSX and RI-JK, though the tight tier still remains more accurate than either other approach.
Therefore, our recommendation is that the normal tier can be used for quicker, sub-mHa average errors per atom or reaction energies,
but for truly faithful results to the underlying SCF method, tight thresholds are recommended.
One hypothesis for why relative errors may be worse is the $\alpha _0$ selection: if a geometry changes in a way that causes $\alpha _0$ to change for an element, it changes across the entire system which has the potential to disrupt the cancellation of errors.
In the future, it may therefore be beneficial to evaluate a strategy which adapts Eqn. \ref{eqn: alpha0} to consider multiple geometries at once to better align the cancellation of error.

\begin{table}[ht!]
\centering
\caption{Mean absolute HF error $\pm$ one standard deviation against analytic HF on the W4-11 subset of GMTKN55 v2; per atom errors in $\mu$Ha/atom and reaction errors in $\mu$Ha; S$\to$T: density converged at tier S, energy evaluated at tier T.}
\label{tab:twotier}
\footnotesize
\setlength{\tabcolsep}{3pt}
\begin{tabular}{lcc}
\toprule
 & per atom & reaction \\
\midrule
\multicolumn{3}{l}{\textit{cc-pVDZ}} \\
loose & $1541.47 \pm 1584.01$ & $10019.46 \pm 10060.49$ \\
normal & $223.34 \pm 269.07$ & $725.79 \pm 759.68$ \\
tight & $26.40 \pm 36.71$ & $96.86 \pm 150.69$ \\
extra tight & $5.23 \pm 6.50$ & $19.23 \pm 22.16$ \\
\addlinespace[3pt]
loose$\to$normal & $249.71 \pm 587.78$ & $1037.43 \pm 1555.86$ \\
loose$\to$tight & $184.49 \pm 603.90$ & $635.65 \pm 1748.18$ \\
loose$\to$extra tight & $180.92 \pm 606.12$ & $591.61 \pm 1741.93$ \\
normal$\to$tight & $25.93 \pm 36.95$ & $96.87 \pm 151.24$ \\
normal$\to$extra tight & $5.25 \pm 6.11$ & $18.16 \pm 21.49$ \\
tight$\to$extra tight & $5.22 \pm 6.50$ & $19.19 \pm 22.16$ \\
\midrule
\multicolumn{3}{l}{\textit{cc-pVTZ}} \\
loose & $559.19 \pm 796.67$ & $3446.76 \pm 3638.82$ \\
normal & $46.09 \pm 60.19$ & $197.12 \pm 153.72$ \\
tight & $6.49 \pm 7.97$ & $29.55 \pm 30.20$ \\
extra tight & $0.94 \pm 1.34$ & $8.97 \pm 7.60$ \\
\addlinespace[3pt]
loose$\to$normal & $75.35 \pm 71.79$ & $211.23 \pm 172.83$ \\
loose$\to$tight & $86.85 \pm 61.95$ & $119.44 \pm 127.63$ \\
loose$\to$extra tight & $89.76 \pm 61.45$ & $122.12 \pm 119.27$ \\
normal$\to$tight & $6.14 \pm 8.10$ & $29.77 \pm 30.71$ \\
normal$\to$extra tight & $1.32 \pm 1.56$ & $9.96 \pm 7.81$ \\
tight$\to$extra tight & $0.94 \pm 1.34$ & $8.91 \pm 7.54$ \\
\bottomrule
\end{tabular}
\end{table}

\textcolor{black}{As one final test, we attempt to disentangle the quality of the converged density from that of the energy by evaluating the converged HF density from one accuracy tier with a single energy evaluation at a tighter tier, on the W4-11 subset. The results, shown in Table \ref{tab:twotier}, indicate that for all tiers normal or tighter, the converged density is already quite robust: a single tighter-tier $\mathbf{J}$ and $\mathbf{K}$ evaluation yields nearly identical results to running the entire SCF at the tighter tier, even when skipping a tier (normal$\to$extra tight). This is expected, since the SCF energy is stationary with respect to the density, so a density error enters the energy only at second order. For loose, the results improve, but do not quite match their tighter tiers, which suggests that the loose tier is not robust enough to provide a highly faithful density matrix. All in all, this suggests that one or even two extra tiers of accuracy for anything run at the normal threshold or higher can be obtained at only the cost of setting up the tighter tier and a single additional $\mathbf{J}$ and $\mathbf{K}$ build.}

While we only compare HF results here in the main text, as that is the largest stress test of the exchange approximations, the trends discussed here are similar in the hybrid DFT functional PBE0\cite{adamo1999toward} as well. We omit RIJCOSX results for the DFT results due to a difference in XC grids between programs. RI-JK and SPLICE both improve in accuracy relative to their HF results as a result of the lower fraction of exact exchange. Those results may be found in the \supinfo.

\begin{figure}[h]
 \centering
 \includegraphics[]{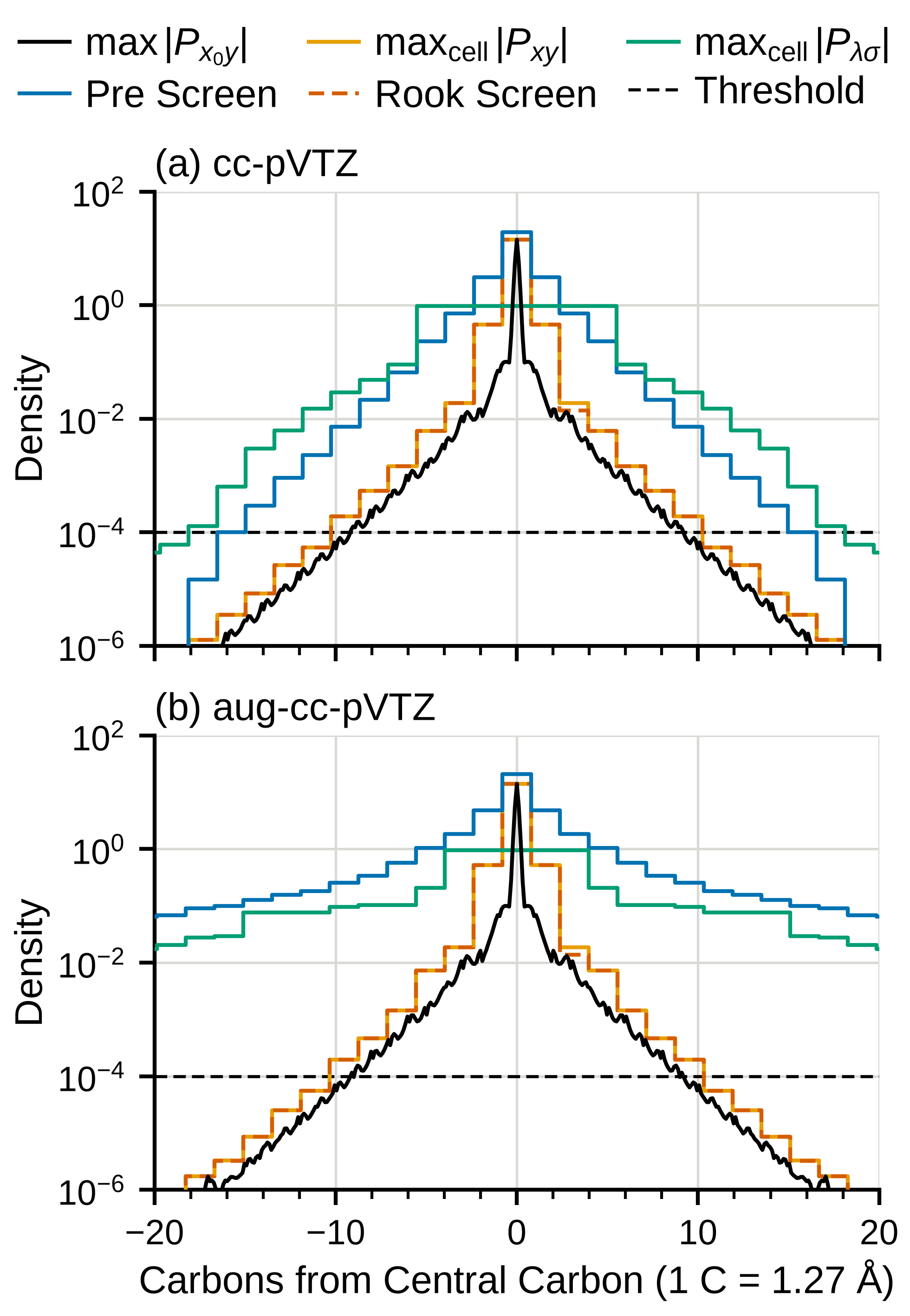}
 \caption{The decay of exact density matrix quantities and their screening approximations using the converged (a) cc-pVTZ and (b) aug-cc-pVTZ density of a C$_{51}$H$_{104}$ alkane. Indices $x$ and $y$ represent interpolation indices from the real-space density matrix, with $x_0$ being a grid point in the center of the central carbon. The subscript `cell' represents cell pair quantities where one cell is fixed to contain $x_0$. Indices $\lambda$ and $\sigma$ represent AO indices for the original AO density matrix. Pre Screen refers to the screening of Eqn. \ref{eqn: prescreen} while Rook Screen refers to the iterative search for the maximum in Eqn. \ref{eqn: density screen}. Threshold marks the value under which cell pairs are screened in the SPLICE approach using the tight threshold.}
 \label{fig: dm decay}
\end{figure}

\begin{figure*}[ht]
 \centering
 \includegraphics[]{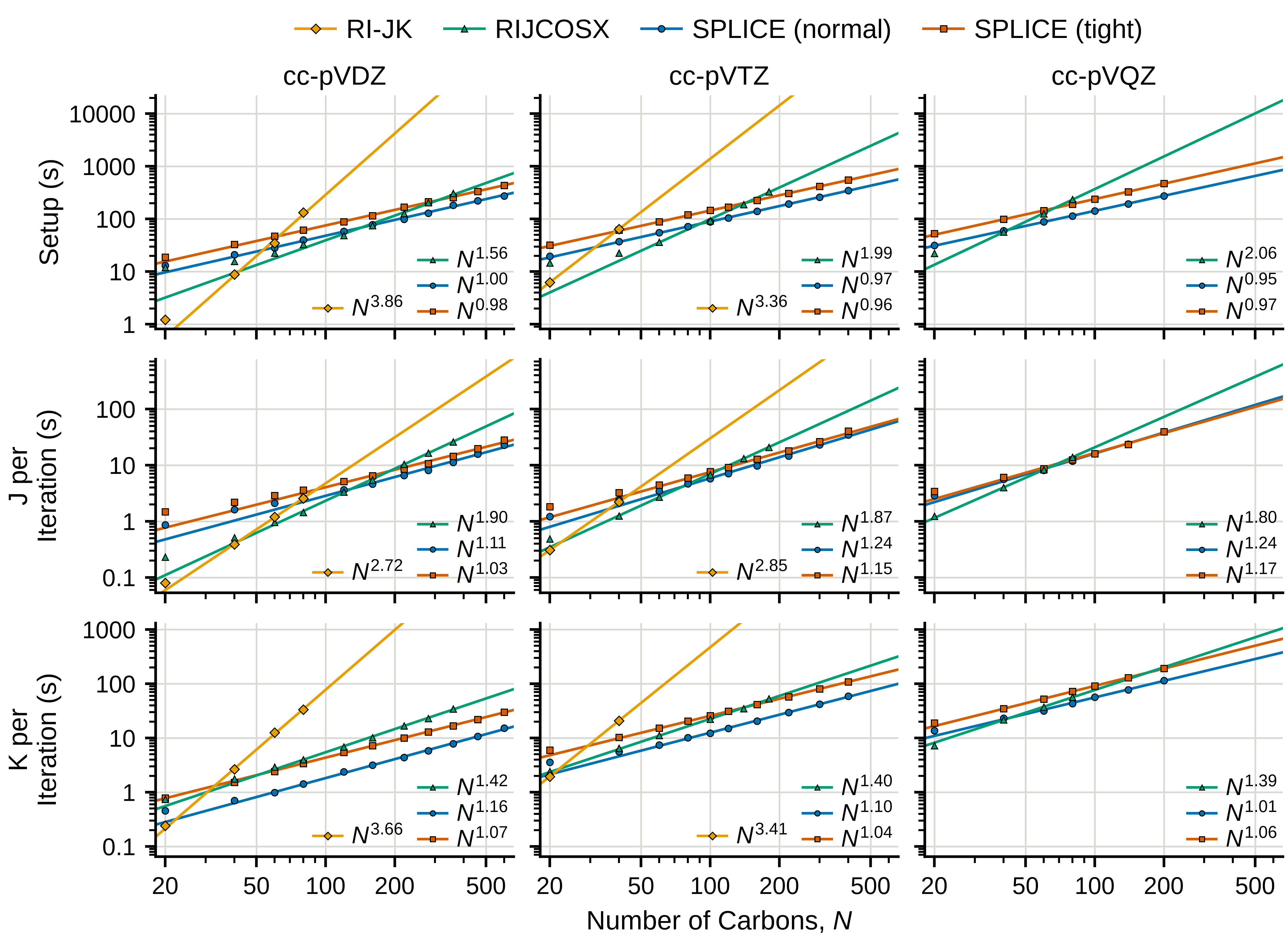}
 \caption{Timing benchmarks showing one-time setup (top), $\mathbf{J}$ per iteration (middle), and $\mathbf{K}$ per iteration (bottom) cost on a 1D alkane chain with $N$ carbons in the cc-pVDZ (left), cc-pVTZ (center), and cc-pVQZ (right) bases. Fitted exponents for each method, quantity, and basis set are shown in the bottom right corner of their respective panels. More details, including fitting ranges, are discussed in the main text.
 }
 \label{fig: alkane timing}
\end{figure*}

\begin{figure*}[ht]
 \centering
 \includegraphics[]{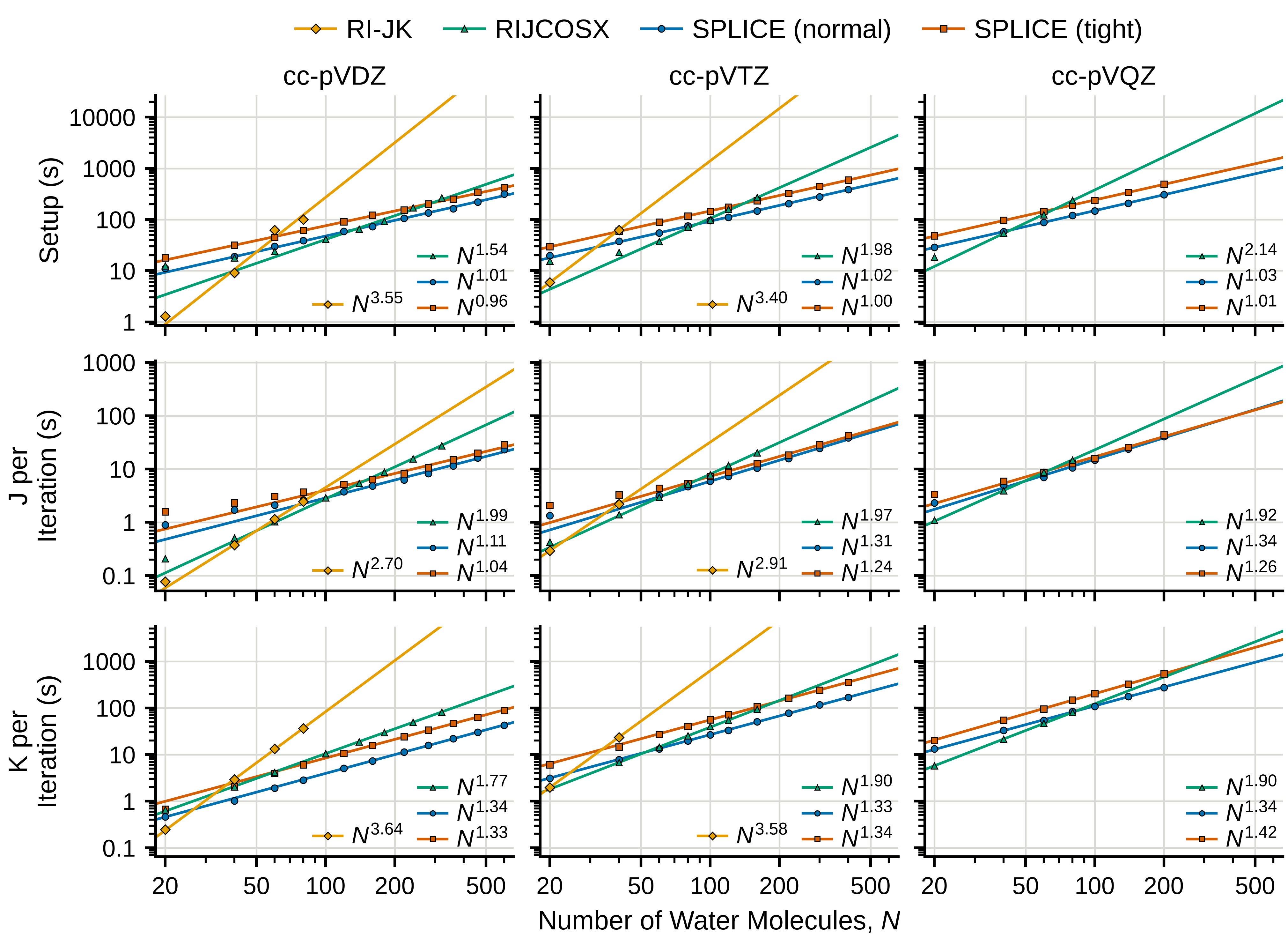}
 \caption{Timing benchmarks showing one-time setup (top), $\mathbf{J}$ per iteration (middle), and $\mathbf{K}$ per iteration (bottom) cost on a 3D, spherical water droplet with $N$ water molecules in the cc-pVDZ (left), cc-pVTZ (center), and cc-pVQZ (right) bases. Fitted exponents for each method, quantity, and basis set are shown in the bottom right corner of their respective panels. More details, including fitting ranges, are discussed in the main text.}
 \label{fig: water timing}
\end{figure*}

\begin{figure}[htbp]
 \centering
 \ifrevtex
 \includegraphics[height=0.75\textheight]{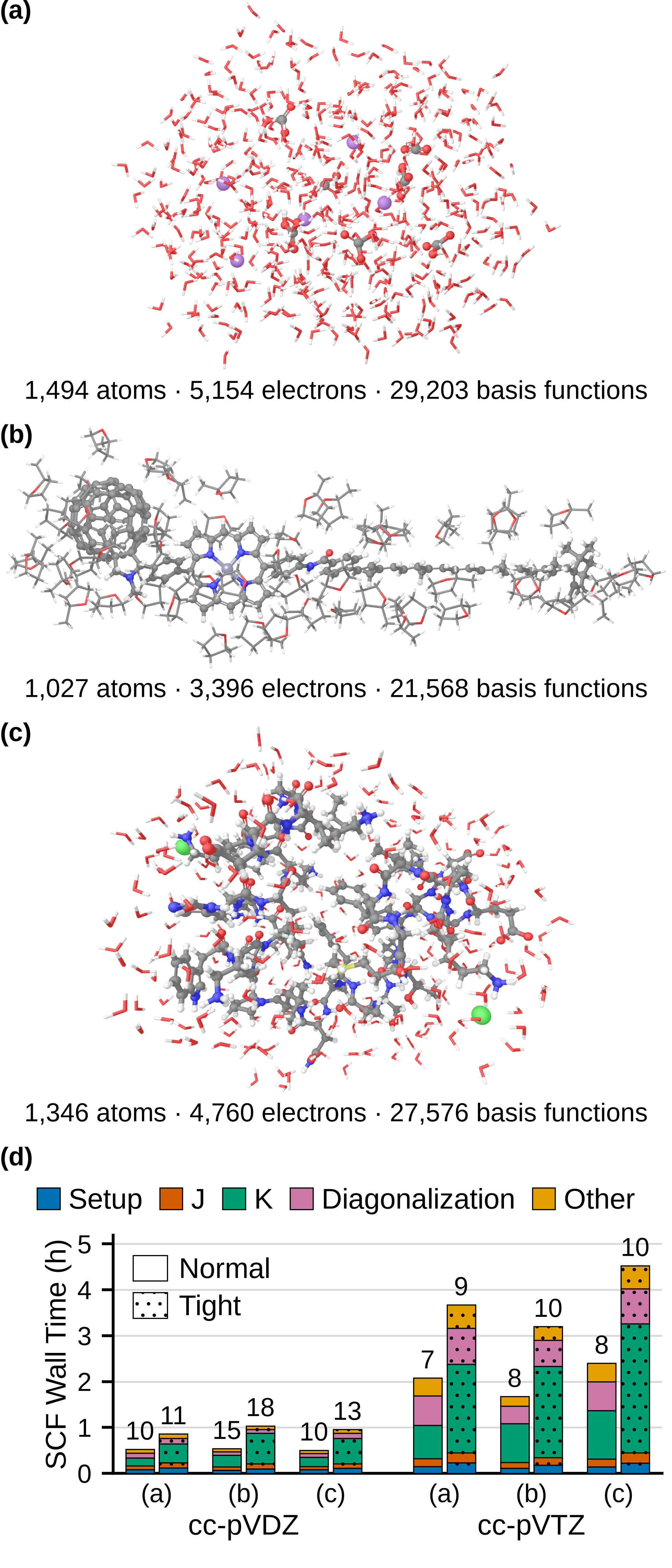}
 \else
 \includegraphics[]{flagship_systems.png}
 \fi
 \caption{Images of each system showing the number of atoms, electrons, and basis functions in the cc-pVTZ basis (def2-TZVP for K) for (a) a 0.5 M KHCO$_3$ electrolytic water droplet with dissolved CO$_2$, (b) a donor-acceptor carotenoid-Zn porphyrin-fullerene triad solvated in 2-MeTHF, and (c) a villin headpiece subdomain protein (HP35) with a water solvation shell. (d) Total SCF wall times for the SPLICE approach on each of these systems in the cc-pVDZ and cc-pVTZ bases using the normal and tight thresholds. Numbers above each bar represent the number of iterations until convergence. The cc-pVDZ runs start from atomic density initial guesses, while cc-pVTZ runs start from the converged cc-pVDZ densities.}
 \label{fig: flagship}
\end{figure}

\subsection{Timing Benchmarks}

With the accuracy of the approach established, we now demonstrate the computational scaling. First, we illustrate the exponential decay of the density matrix in a simple alkane test system in order to evaluate the quality of the implemented density screening, which is pivotal to the asymptotically linear scaling in $\mathbf{K}$. Afterwards, we show the computational scaling on two model systems of increasing size: a 1D alkane chain, which serves as the most straightforward exemplification of linear scaling, and a 3D water droplet, which more faithfully represents scaling in true 3D systems. 

\subsubsection{Decay of the Density Matrix}

Fig. \ref{fig: dm decay} demonstrates the exponential decay of the density matrix in an all-trans alkane chain in the (a) cc-pVTZ and (b) aug-cc-pVTZ bases (with overlap singular values below $10^{-6}$ removed). The black line represents the maximum value of the real-space density matrix between a point centered on the central carbon and the plane of points normal to the chain axis, as a function of distance along the chain. On a logarithmic scale, the sharp V-like shape reflects the exponential decay in this well-gapped system. While not directly comparable in magnitude, the green line represents the maximum value of the atomic orbital density matrix on AOs between two cells, where one cell contains the central carbon's point. Though it still decays in the cc-pVTZ basis, the curvature is a bit more `U'-like as opposed to a sharp `V', thereby suggesting slower decay. This is exacerbated in the aug-cc-pVTZ basis, even with near-linear dependencies removed, where it hardly decays at all. This difference stems from the presence of diffuse basis functions, whose large spatial spread slows the decay of the AO density matrix as compared to when evaluating on a grid. We believe this difference contributes substantially to the scaling advantage of SPLICE over RIJCOSX, as discussed presently.

This figure also exemplifies that both screens are working as intended. The cheap prescreen of Eqn. \ref{eqn: prescreen} is a conservative upper bound that never discards pairs that should be retained. However, because it is not very tight, especially with very diffuse functions, it would retain more carbons in each direction than necessary. The rook search for Eqn. \ref{eqn: density screen}, on the other hand, tracks the true cell-pair maximum nearly perfectly, with only a few slight underestimations for some cell pairs.
Moreover, since an underestimated pair can only be wrongly discarded when its true maximum lies near the threshold, and the threshold is set such that the screening error is roughly an order of magnitude below that of the ISDF tolerance, such borderline pairs do not significantly affect the accuracy.
The rook search therefore ensures a nearly perfect density screening, even in diffuse basis sets, at only a fraction of the cost required for computing the true maximum.

\subsubsection{Alkane and Water Benchmarks}

With the efficacy of the screening established, we now move on to comparing and contrasting the performance of the SPLICE approach with RI-JK and RIJCOSX.
We choose to compare only the normal and tight thresholds of SPLICE to the other methods, as the accuracy analysis revealed these two tiers to be most comparable to the other approaches.
Three categories of timing are displayed in Figs. \ref{fig: alkane timing} and \ref{fig: water timing}, along with their respective scalings: the setup cost, which is only done once per calculation, the $\mathbf{J}$ cost per SCF iteration, and the $\mathbf{K}$ cost per SCF iteration.
System sizes were increased by 20 carbons/waters at a time until a cap of 600, 400, or 200 was reached for cc-pVDZ, cc-pVTZ, and cc-pVQZ respectively.
However, RI-JK runs were only done on the smallest cc-pVDZ and cc-pVTZ sizes due to its rapidly growing computational and memory costs.
RIJCOSX also was unable to run all the way to the system cap, owing to ORCA's parallelization via MPI, which led to memory costs that scaled with the number of processes used.
Nevertheless, the fits indicate the expected performance at larger sizes, assuming sufficient memory resources.
We note that the parallel efficiency of our pilot implementation is far from optimal: the setup and $\mathbf{J}$ currently gain little from additional threads, and while $\mathbf{K}$ parallelizes considerably better, it remains about a factor of two less efficient than RIJCOSX.
A full comparison between codes on each of these three categories may be found in the \supinfo.

In general, the trends are relatively similar across setup, $\mathbf{J}$ cost, $\mathbf{K}$ cost, basis set, and molecular system. RI-JK, which has the worst scaling of the methods tested, is highly efficient for the smallest system sizes, but quickly becomes computationally unruly due to its steep scaling, thereby making large-scale applications prohibitively expensive.

The comparison between SPLICE and RIJCOSX is much more competitive. For setup, SPLICE scales linearly in both the alkane and water. While the COSX portion of the RIJCOSX presumably also scales linearly, the RIJ portion scales quadratically, which especially at large system sizes or bases begins to dominate. Therefore, while the cost of the SPLICE setup is higher at smaller system sizes, the scaling ultimately enables both the normal and tight thresholds to be faster on the larger systems.

The RI-J $\mathbf{J}$ build in ORCA is similar to that of PySCF, but it utilizes some screening to lower the cost from $N^3$ to $N^2$. Nevertheless, the $\mathbf{J}$ cost in the SPLICE is near-linear and is therefore more attractive at larger system sizes. Furthermore, the $\mathbf{J}$ cost changes little between the normal and tight threshold; in retrospect, this combined with Table \ref{tab: accuracy} suggests that an approach which uses $\mathbf{J}$ at a threshold a tier tighter than $\mathbf{K}$ would significantly improve accuracy while leading to a negligible increase in cost, which when coupled with the result from Table \ref{tab:twotier} could put even the normal tier on par with or better than the other approaches.

The comparison of the $\mathbf{K}$ build in SPLICE and RIJCOSX is the most nuanced. The first thing to note is the difference in scaling: SPLICE achieves much closer to true linear scaling than RIJCOSX in the alkane and especially the water systems, where RIJCOSX is nearly exactly quadratic in water at the largest basis sizes. This difference likely stems from the representation of the density matrix being screened between the two approaches. As already discussed, SPLICE fully transforms its density matrix onto its interpolation points, which is highly resilient to the inclusion of more diffuse basis functions, as exemplified by the consistent exponent across basis set size. RIJCOSX, on the other hand, only performs a half transformation of the density matrix, and thus still carries an orbital index. We suspect the diffuse orbitals are to blame here, causing the screening to be less efficient and thus the scaling to be higher. The other trend to notice is the change in the prefactor with basis set size. In RIJCOSX, the number of orbitals increases with basis size but the grid itself is atom-specific and stays largely the same. In contrast, the number of ISDF interpolation points roughly scales with the number of basis functions, and thus the prefactor in larger bases increases more dramatically. Thus, RIJCOSX appears to be preferable to SPLICE in physically smaller systems with larger basis sets, as the larger prefactor hurts the $\mathbf{K}$ build of SPLICE here. However, in larger systems where the scaling has time to catch up or in small basis sets where the ISDF grid is very efficient, SPLICE is the more affordable choice.

In summary, RI-JK is the fastest approach only for small molecules where its low prefactor shines and its poor scaling has not yet materialized. RIJCOSX is most effective in the medium range, especially in large basis sets where its prefactor is less negatively impacted than in the SPLICE approach. Finally, the SPLICE approach is most effective in either smaller basis sets or larger systems, where its significant scaling advantage truly has an opportunity to pay off and overcome its higher prefactor.

\subsection{Chemistry Showcase}

While these alkane and water benchmarks are useful for establishing computational scaling, they are ultimately simplistic systems that do not properly showcase the chemical possibilities afforded by a more computationally expedient approach.
Finally, we demonstrate the timing of the SPLICE approach on three more chemically interesting systems shown in Fig. \ref{fig: flagship}: (a) a 0.5 M KHCO$_3$ electrolytic water droplet with dissolved CO$_2$, (b) a donor-acceptor carotenoid-Zn porphyrin-fullerene triad solvated in 2-MeTHF, and (c) a villin headpiece subdomain protein (HP35) with a water solvation shell.
Each of these systems contains motifs that challenge pure DFT, which are mitigated by inclusion of exact exchange, such as spurious delocalization of charge, particularly on ionic species, or significant errors in charge transfer character, particularly for low-lying excited states.
Here we use HF, but note that the timings would be nearly identical for hybrid DFT, as the only computational difference is the exchange-correlation contribution, which as a grid-based quantity should scale linearly and is much cheaper than $\mathbf{K}$, the bottleneck of hybrid DFT.

When running these systems, we begin in cc-pVDZ from a cold start from an atomic density initial guess.
Upon converging the results, we use this density as an initial guess for the cc-pVTZ basis.
Normal and tight thresholds were run separately, though we note that using the normal threshold as an initial guess for the tight threshold is likely to significantly reduce iterations. 
The timing results are shown as the final panel in Fig. \ref{fig: flagship}d.

The trends from the timing benchmark continue to hold here even in more complicated systems: the setup and $\mathbf{J}$ build change little in timing between the normal and tight thresholds while the $\mathbf{K}$ build about doubles, due in part to the extra iterations needed for convergence. The $\mathbf{K}$ cost is $\sim 4$x higher in cc-pVTZ versus cc-pVDZ, similar to our previous results. While $\mathbf{K}$ construction is still the primary cost on most systems, the diagonalization and other SCF steps (such as DIIS, construction of the density matrix, etc.) are no longer a trivial portion of the calculation in cc-pVTZ, with diagonalization and the other SCF steps actually overtaking the $\mathbf{J}$ and $\mathbf{K}$ costs on system (a) at the normal threshold. Because analytic HF is infeasible at these system sizes, to give a sense of the error we take the difference of the normal and tight thresholds to illustrate energy convergence. The normal and tight threshold results differed by $11$, $-19$, and $-47$ $\mu$Ha per atom in cc-pVDZ and $1.8$, $2.6$, and $-0.4$ $\mu$Ha per atom in cc-pVTZ for systems (a), (b), and (c) respectively, which is well within the accuracies of the earlier benchmark.

\section{Conclusions}

In conclusion, we have presented SPLICE, a combined GAPW and ISDF approach which leads to near-linear and asymptotically linear $\mathbf{J}$ and $\mathbf{K}$ builds respectively. This approach combines a GAPW-style smooth/sharp partition with a dynamically selected, system-specific $\alpha _0$, local ISDF interpolation of both the smooth pair AO densities and compensating charges, and a two-stage screening of the density matrix in real space. Its accuracy is systematically improvable, and at tight thresholds exceeds that of both RI-JK and RIJCOSX. Our approach exhibits superior scaling compared to RI-JK and even RIJCOSX, which we believe is due in large part to the evaluation of the density matrix on a grid rather than in the AO basis, and is therefore the more affordable choice on large systems. SCF wall times on three large, chemically diverse systems illustrate that the approach is efficient enough that $\mathbf{K}$ itself is no longer the undisputed bottleneck of HF and hybrid DFT, as the traditionally affordable diagonalization and other SCF steps take a significant fraction of the wall time.

In the future, this code still stands to receive further optimization. Compared to more established codes, parallel efficiency remains a weakness that we suspect can be overcome with more careful software engineering. Our results also suggest several methodological improvements: evaluating $\mathbf{J}$ at tighter thresholds than $\mathbf{K}$ for improved accuracy at negligible additional cost, selecting $\alpha _0$ consistently across related geometries to improve cancellation of errors in reactions, and, now that $\mathbf{J}$ and $\mathbf{K}$ scale near-linearly, replacing the cubic diagonalization with lower-scaling alternatives. Furthermore, given GAPW and ISDF's origins in periodic systems, we suspect that this framework should naturally translate to an efficient $\mathbf{J}$ and $\mathbf{K}$ build in periodic systems, where the necessity for k-point sampling makes HF and hybrid DFT even more prohibitively expensive. Finally, the implementation of nuclear gradients, which will require some care in handling the geometry dependence of $\alpha _0$, will afford the ability to optimize geometries and obtain other molecular properties on systems beyond the scope of current approaches.

\section{Author contributions}
Conceptualization: SS (lead), HT and ZL (supporting); Data curation: HT;
Formal analysis: HT; Funding acquisition: SS; Investigation: HT;
Methodology: HT and ZL (equal), SS (supporting); Resources: HT (lead),
SS (supporting); Software: HT and ZL (equal), SS (supporting);
Supervision: SS; Validation: HT (lead), ZL (supporting);
Visualization: HT (lead), ZL (supporting); Writing -- original draft:
HT (lead), ZL (supporting); Writing -- review \& editing: HT, ZL and SS (equal).

\section{Conflicts of interest}
There are no conflicts to declare.

\section{Data availability}
\ifrevtex Additional data may be found in the appendix. All data supporting the findings of this study are available upon request. \else All data supporting the findings of this study are provided in the
Supplementary Information. \fi The code used in this
work, SPLICE, is openly available on GitHub at \url{https://github.com/sanshar/splice}.

\section{Acknowledgements}
HT and SS were supported by the U.S. Department of Energy, Office of
Science, Office
of Basic Energy Sciences, Fuels from Sunlight Hub under Award Number
DE-SC0021266. ZL was supported by the DOE grant DOE-SC0025572.
This work used Bridges-2 at Pittsburgh Supercomputing Center through allocation CHE260207 from the Advanced Cyberinfrastructure Coordination Ecosystem: Services \& Support (ACCESS) program, which is supported by National Science Foundation grants \#2138259, \#2138286, \#2138307, \#2137603, and \#2138296.

\bibliography{rsc}

@article{blochl1994projector,
  title={Projector augmented-wave method},
  author={Bl{\"o}chl, Peter E},
  journal={Physical Review B},
  volume={50},
  number={24},
  pages={17953},
  year={1994},
  publisher={APS}
}

@article{lippert1997hybrid,
  title={A hybrid Gaussian and plane wave density functional scheme},
  author={Lippert, Gerald and Hutter, J{\"u}rg and Parrinello, Michele},
  journal={Molecular Physics},
  volume={92},
  number={3},
  pages={477--488},
  year={1997},
  publisher={Taylor \& Francis}
}

@article{lippert1999gaussian,
  title={The Gaussian and augmented-plane-wave density functional method for ab initio molecular dynamics simulations},
  author={Lippert, Gerald and Hutter, J{\"u}rg and Parrinello, Michele},
  journal={Theoretical Chemistry Accounts},
  volume={103},
  number={2},
  pages={124--140},
  year={1999},
  publisher={Springer}
}

@article{krack2000all,
  title={All-electron ab-initio molecular dynamics},
  author={Krack, Matthias and Parrinello, Michele},
  journal={Physical Chemistry Chemical Physics},
  volume={2},
  number={10},
  pages={2105--2112},
  year={2000},
  publisher={The Royal Society of Chemistry}
}

@article{kresse1999ultrasoft,
  title={From ultrasoft pseudopotentials to the projector augmented-wave method},
  author={Kresse, Georg and Joubert, Daniel},
  journal={Physical Review B},
  volume={59},
  number={3},
  pages={1758},
  year={1999},
  publisher={APS}
}

@article{mortensen2024gpaw,
  title={GPAW: An open Python package for electronic structure calculations},
  author={Mortensen, Jens J{\o}rgen and Larsen, Ask Hjorth and Kuisma, Mikael and Ivanov, Aleksei V and Taghizadeh, Alireza and Peterson, Andrew and Haldar, Anubhab and Dohn, Asmus Ougaard and Sch{\"a}fer, Christian and J{\'o}nsson, Elvar {\"O}rn and others},
  journal={The Journal of Chemical Physics},
  volume={160},
  number={9},
  pages={092503},
  year={2024},
  publisher={AIP Publishing}
}

@article{kuhne2020cp2k,
  title={CP2K: An electronic structure and molecular dynamics software package-Quickstep: Efficient and accurate electronic structure calculations},
  author={K{\"u}hne, Thomas D and Iannuzzi, Marcella and Del Ben, Mauro and Rybkin, Vladimir V and Seewald, Patrick and Stein, Frederick and Laino, Teodoro and Khaliullin, Rustam Z and Sch{\"u}tt, Ole and Schiffmann, Florian and others},
  journal={The Journal of Chemical Physics},
  volume={152},
  number={19},
  pages={194103},
  year={2020},
  publisher={AIP Publishing}
}

@article{li2026implementation,
  title={Implementation of the multigrid Gaussian-plane-wave algorithm with GPU acceleration in PySCF},
  author={Li, Rui and Zhang, Xing and Sun, Qiming and Wang, Yuanheng and Yang, Junjie and Chan, Garnet Kin-Lic},
  journal={Journal of Chemical Theory and Computation},
  volume={22},
  number={19},
  pages={10101--10112},
  year={2026},
  publisher={ACS Publications}
}

@book{helgaker2013molecular,
  title={Molecular electronic-structure theory},
  author={Helgaker, Trygve and Jorgensen, Poul and Olsen, Jeppe},
  year={2013},
  publisher={John Wiley \& Sons}
}

@book{piela2013ideas,
  title={Ideas of quantum chemistry},
  author={Piela, Lucjan},
  year={2013},
  publisher={Elsevier}
}

@book{szabo2012modern,
  title={Modern quantum chemistry: introduction to advanced electronic structure theory},
  author={Szabo, Attila and Ostlund, Neil S},
  year={2012},
  publisher={Courier Corporation}
}

@article{sun2020recent,
  title={Recent developments in the PySCF program package},
  author={Sun, Qiming and Zhang, Xing and Banerjee, Samragni and Bao, Peng and Barbry, Marc and Blunt, Nick S and Bogdanov, Nikolay A and Booth, George H and Chen, Jia and Cui, Zhi-Hao and others},
  journal={The Journal of chemical physics},
  volume={153},
  number={2},
  pages={024109},
  year={2020},
  publisher={AIP Publishing LLC}
}

@article{sun2018pyscf,
  title={PySCF: the Python-based simulations of chemistry framework},
  author={Sun, Qiming and Berkelbach, Timothy C and Blunt, Nick S and Booth, George H and Guo, Sheng and Li, Zhendong and Liu, Junzi and McClain, James D and Sayfutyarova, Elvira R and Sharma, Sandeep and others},
  journal={Wiley Interdisciplinary Reviews: Computational Molecular Science},
  volume={8},
  number={1},
  pages={e1340},
  year={2018},
  publisher={Wiley Online Library}
}

@article{riplinger2013efficient,
  title={An efficient and near linear scaling pair natural orbital based local coupled cluster method},
  author={Riplinger, Christoph and Neese, Frank},
  journal={The Journal of chemical physics},
  volume={138},
  number={3},
  pages={034106},
  year={2013},
  publisher={American Institute of Physics}
}

@article{riplinger2013natural,
  title={Natural triple excitations in local coupled cluster calculations with pair natural orbitals},
  author={Riplinger, Christoph and Sandhoefer, Barbara and Hansen, Andreas and Neese, Frank},
  journal={The Journal of chemical physics},
  volume={139},
  number={13},
  pages={134101},
  year={2013},
  publisher={American Institute of Physics}
}

@article{riplinger2016sparse,
  title={Sparse maps—A systematic infrastructure for reduced-scaling electronic structure methods. II. Linear scaling domain based pair natural orbital coupled cluster theory},
  author={Riplinger, Christoph and Pinski, Peter and Becker, Ute and Valeev, Edward F and Neese, Frank},
  journal={The Journal of chemical physics},
  volume={144},
  number={2},
  pages={024109},
  year={2016},
  publisher={AIP Publishing LLC}
}

@article{saitow2017new,
  title={A new near-linear scaling, efficient and accurate, open-shell domain-based local pair natural orbital coupled cluster singles and doubles theory},
  author={Saitow, Masaaki and Becker, Ute and Riplinger, Christoph and Valeev, Edward F and Neese, Frank},
  journal={The Journal of chemical physics},
  volume={146},
  number={16},
  pages={164105},
  year={2017},
  publisher={AIP Publishing LLC}
}

@article{guo2018communication,
  title={Communication: An improved linear scaling perturbative triples correction for the domain based local pair-natural orbital based singles and doubles coupled cluster method [DLPNO-CCSD (T)]},
  author={Guo, Yang and Riplinger, Christoph and Becker, Ute and Liakos, Dimitrios G and Minenkov, Yury and Cavallo, Luigi and Neese, Frank},
  journal={The Journal of chemical physics},
  volume={148},
  number={1},
  pages={011101},
  year={2018},
  publisher={AIP Publishing LLC}
}

@article{hohenberg1964inhomogeneous,
  title={Inhomogeneous electron gas},
  author={Hohenberg, Pierre and Kohn, Walter},
  journal={Physical review},
  volume={136},
  number={3B},
  pages={B864},
  year={1964},
  publisher={APS}
}

@article{kohn1965self,
  title={Self-consistent equations including exchange and correlation effects},
  author={Kohn, Walter and Sham, Lu Jeu},
  journal={Physical review},
  volume={140},
  number={4A},
  pages={A1133},
  year={1965},
  publisher={APS}
}

@inproceedings{parr1980density,
  title={Density functional theory of atoms and molecules},
  author={Parr, Robert G},
  booktitle={Horizons of Quantum Chemistry: Proceedings of the Third International Congress of Quantum Chemistry Held at Kyoto, Japan, October 29-November 3, 1979},
  pages={5--15},
  year={1980},
  organization={Springer}
}

@article{dreuw2003long,
  title={Long-range charge-transfer excited states in time-dependent density functional theory require non-local exchange},
  author={Dreuw, Andreas and Weisman, Jennifer L and Head-Gordon, Martin},
  journal={The Journal of chemical physics},
  volume={119},
  number={6},
  pages={2943--2946},
  year={2003},
  publisher={American Institute of Physics}
}

@article{dreuw2004failure,
  title={Failure of time-dependent density functional theory for long-range charge-transfer excited states: the zincbacteriochlorin- bacteriochlorin and bacteriochlorophyll- spheroidene complexes},
  author={Dreuw, Andreas and Head-Gordon, Martin},
  journal={Journal of the American Chemical Society},
  volume={126},
  number={12},
  pages={4007--4016},
  year={2004},
  publisher={ACS Publications}
}

@article{steinmann2012interaction,
  title={Why are the interaction energies of charge-transfer complexes challenging for DFT?},
  author={Steinmann, Stephan N and Piemontesi, Cyril and Delachat, Aurore and Corminboeuf, Clemence},
  journal={Journal of chemical theory and computation},
  volume={8},
  number={5},
  pages={1629--1640},
  year={2012},
  publisher={ACS Publications}
}

@article{moller1934note,
  title={Note on an approximation treatment for many-electron systems},
  author={M{\o}ller, Chr and Plesset, Milton S},
  journal={Physical review},
  volume={46},
  number={7},
  pages={618},
  year={1934},
  publisher={APS}
}

@article{raghavachari1989fifth,
  title={A fifth-order perturbation comparison of electron correlation theories},
  author={Raghavachari, Krishnan and Trucks, Gary W and Pople, John A and Head-Gordon, Martin},
  journal={Chemical Physics Letters},
  volume={157},
  number={6},
  pages={479--483},
  year={1989},
  publisher={Elsevier}
}

@article{thomas1993balance,
  title={The balance between theoretical method and basis set quality: A systematic study of equilibrium geometries, dipole moments, harmonic vibrational frequencies, and infrared intensities},
  author={Thomas, J Russell and DeLeeuw, Bradley J and Vacek, George and Crawford, T Daniel and Yamaguchi, Yukio and Schaefer III, Henry F},
  journal={The Journal of chemical physics},
  volume={99},
  number={1},
  pages={403--416},
  year={1993},
  publisher={American Institute of Physics}
}

@article{helgaker1997prediction,
  title={The prediction of molecular equilibrium structures by the standard electronic wave functions},
  author={Helgaker, Trygve and Gauss, J{\"u}rgen and J{\o}rgensen, Poul and Olsen, Jeppe},
  journal={The Journal of chemical physics},
  volume={106},
  number={15},
  pages={6430--6440},
  year={1997},
  publisher={American Institute of Physics}
}

@article{bak2001accurate,
  title={The accurate determination of molecular equilibrium structures},
  author={Bak, Keld L and Gauss, J{\"u}rgen and J{\o}rgensen, Poul and Olsen, Jeppe and Helgaker, Trygve and Stanton, John F},
  journal={The Journal of Chemical Physics},
  volume={114},
  number={15},
  pages={6548--6556},
  year={2001},
  publisher={American Institute of Physics}
}

@article{vcivzek1966correlation,
  title={On the correlation problem in atomic and molecular systems. Calculation of wavefunction components in Ursell-type expansion using quantum-field theoretical methods},
  author={{\v{C}}{\'i}{\v{z}}ek, Ji{\v{r}}{\'i}},
  journal={The Journal of Chemical Physics},
  volume={45},
  number={11},
  pages={4256--4266},
  year={1966},
  publisher={American Institute of Physics}
}

@article{vcivzek1971correlation,
  title={Correlation problems in atomic and molecular systems III. Rederivation of the coupled-pair many-electron theory using the traditional quantum chemical methods},
  author={{\v{C}}{\'i}{\v{z}}ek, J and Paldus, J},
  journal={International Journal of Quantum Chemistry},
  volume={5},
  number={4},
  pages={359--379},
  year={1971},
  publisher={Wiley Online Library}
}

@article{purvis1982full,
  title={A full coupled-cluster singles and doubles model: The inclusion of disconnected triples},
  author={Purvis III, George D and Bartlett, Rodney J},
  journal={The Journal of chemical physics},
  volume={76},
  number={4},
  pages={1910--1918},
  year={1982},
  publisher={American Institute of Physics}
}

@article{bartlett2007coupled,
  title={Coupled-cluster theory in quantum chemistry},
  author={Bartlett, Rodney J and Musia{\l}, Monika},
  journal={Reviews of Modern Physics},
  volume={79},
  number={1},
  pages={291},
  year={2007},
  publisher={APS}
}

@article{neese2025software,
  title={Software Update: The ORCA Program System—Version 6.0},
  author={Neese, Frank},
  journal={Wiley Interdisciplinary Reviews: Computational Molecular Science},
  volume={15},
  number={2},
  pages={e70019},
  year={2025},
  publisher={Wiley Online Library}
}

@article{rolik2013efficient,
  title={An efficient linear-scaling CCSD (T) method based on local natural orbitals},
  author={Rolik, Zolt{\'a}n and Szegedy, L{\'o}r{\'a}nt and Ladj{\'a}nszki, Istv{\'a}n and Lad{\'o}czki, Bence and K{\'a}llay, Mih{\'a}ly},
  journal={The Journal of chemical physics},
  volume={139},
  number={9},
  year={2013},
  publisher={AIP Publishing},
  pages={094105}
}

@article{nagy2017optimization,
  title={Optimization of the linear-scaling local natural orbital CCSD (T) method: Redundancy-free triples correction using Laplace transform},
  author={Nagy, P{\'e}ter R and K{\'a}llay, Mih{\'a}ly},
  journal={The Journal of Chemical Physics},
  volume={146},
  number={21},
  year={2017},
  publisher={AIP Publishing},
  pages={214106}
}

@article{nagy2018optimization,
  title={Optimization of the linear-scaling local natural orbital CCSD (T) method: Improved algorithm and benchmark applications},
  author={Nagy, P{\'e}ter R and Samu, Gyula and K{\'a}llay, Mih{\'a}ly},
  journal={Journal of Chemical Theory and Computation},
  volume={14},
  number={8},
  pages={4193--4215},
  year={2018},
  publisher={ACS Publications}
}

@article{nagy2019approaching,
  title={Approaching the basis set limit of CCSD (T) energies for large molecules with local natural orbital coupled-cluster methods},
  author={Nagy, P{\'e}ter R and K{\'a}llay, Mih{\'a}ly},
  journal={Journal of Chemical Theory and Computation},
  volume={15},
  number={10},
  pages={5275--5298},
  year={2019},
  publisher={ACS Publications}
}

@article{roothaan1951new,
  title={New developments in molecular orbital theory},
  author={Roothaan, Clemens Carel Johannes},
  journal={Reviews of modern physics},
  volume={23},
  number={2},
  pages={69},
  year={1951},
  publisher={APS}
}

@article{hall1951molecular,
  title={The molecular orbital theory of chemical valency. VIII. A method of calculating ionization potentials},
  author={Hall, George G},
  journal={Proceedings of the Royal Society of London. Series A, Mathematical and Physical Sciences},
  pages={541--552},
  volume={205},
  year={1951},
  publisher={JSTOR}
}

@article{vandevondele2005quickstep,
  title={Quickstep: Fast and accurate density functional calculations using a mixed Gaussian and plane waves approach},
  author={VandeVondele, Joost and Krack, Matthias and Mohamed, Fawzi and Parrinello, Michele and Chassaing, Thomas and Hutter, J{\"u}rg},
  journal={Computer physics communications},
  volume={167},
  number={2},
  pages={103--128},
  year={2005},
  publisher={Elsevier}
}

@article{fusti2002fourier,
  title={The Fourier transform Coulomb method: Efficient and accurate calculation of the Coulomb operator in a Gaussian basis},
  author={F{\"u}sti-Moln{\'a}r, L{\'a}szl{\'o} and Pulay, Peter},
  journal={The Journal of Chemical Physics},
  volume={117},
  number={17},
  pages={7827--7835},
  year={2002},
  publisher={American Institute of Physics}
}

@article{greengard1987fast,
  title={A fast algorithm for particle simulations},
  author={Greengard, Leslie and Rokhlin, Vladimir},
  journal={Journal of computational physics},
  volume={73},
  number={2},
  pages={325--348},
  year={1987},
  publisher={Elsevier}
}

@article{white1994continuous,
  title={The continuous fast multipole method},
  author={White, Christopher A and Johnson, Benny G and Gill, Peter MW and Head-Gordon, Martin},
  journal={Chemical physics letters},
  volume={230},
  number={1-2},
  pages={8--16},
  year={1994},
  publisher={Elsevier}
}

@article{white1996linear,
  title={Linear scaling density functional calculations via the continuous fast multipole method},
  author={White, Christopher A and Johnson, Benny G and Gill, Peter MW and Head-Gordon, Martin},
  journal={Chemical Physics Letters},
  volume={253},
  number={3-4},
  pages={268--278},
  year={1996},
  publisher={Elsevier}
}

@article{strain1996achieving,
  title={Achieving linear scaling for the electronic quantum Coulomb problem},
  author={Strain, Matthew C and Scuseria, Gustavo E and Frisch, Michael J},
  journal={Science},
  volume={271},
  number={5245},
  pages={51--53},
  year={1996},
  publisher={American Association for the Advancement of Science}
}

@article{kokott2024efficient,
  title={Efficient all-electron hybrid density functionals for atomistic simulations beyond 10 000 atoms},
  author={Kokott, Sebastian and Merz, Florian and Yao, Yi and Carbogno, Christian and Rossi, Mariana and Havu, Ville and Rampp, Markus and Scheffler, Matthias and Blum, Volker},
  journal={The Journal of Chemical Physics},
  volume={161},
  number={2},
  year={2024},
  publisher={AIP Publishing},
  pages={024112}
}

@article{perdew1981self,
  title={Self-interaction correction to density-functional approximations for many-electron systems},
  author={Perdew, John P and Zunger, Alex},
  journal={Physical review B},
  volume={23},
  number={10},
  pages={5048},
  year={1981},
  publisher={APS}
}

@article{mori2008localization,
  title={Localization and delocalization errors in density functional theory and implications for band-gap prediction},
  author={Mori-S{\'a}nchez, Paula and Cohen, Aron J and Yang, Weitao},
  journal={Physical review letters},
  volume={100},
  number={14},
  pages={146401},
  year={2008},
  publisher={APS}
}

@article{cohen2008insights,
  title={Insights into current limitations of density functional theory},
  author={Cohen, Aron J and Mori-S{\'a}nchez, Paula and Yang, Weitao},
  journal={Science},
  volume={321},
  number={5890},
  pages={792--794},
  year={2008},
  publisher={American Association for the Advancement of Science}
}

@article{ruzsinszky2006spurious,
  title={Spurious fractional charge on dissociated atoms: Pervasive and resilient self-interaction error of common density functionals},
  author={Ruzsinszky, Adrienn and Perdew, John P and Csonka, G{\'a}bor I and Vydrov, Oleg A and Scuseria, Gustavo E},
  journal={The Journal of chemical physics},
  volume={125},
  number={19},
  year={2006},
  publisher={AIP Publishing},
  pages={194112}
}

@article{bryenton2023delocalization,
  title={Delocalization error: The greatest outstanding challenge in density-functional theory},
  author={Bryenton, Kyle R and Adeleke, Adebayo A and Dale, Stephen G and Johnson, Erin R},
  journal={Wiley Interdisciplinary Reviews: Computational Molecular Science},
  volume={13},
  number={2},
  pages={e1631},
  year={2023},
  publisher={Wiley Online Library}
}

@article{whittleton2015density,
  title={Density-functional errors in ionization potential with increasing system size},
  author={Whittleton, Sarah R and Sosa Vazquez, Xochitl A and Isborn, Christine M and Johnson, Erin R},
  journal={The Journal of chemical physics},
  volume={142},
  number={18},
  year={2015},
  publisher={AIP Publishing},
  pages={184106}
}

@article{sosa2015size,
  title={Size-dependent error of the density functional theory ionization potential in vacuum and solution},
  author={Sosa Vazquez, Xochitl A and Isborn, Christine M},
  journal={The Journal of chemical physics},
  volume={143},
  number={24},
  year={2015},
  publisher={AIP Publishing},
  pages={244105}
}

@article{isborn2013charge,
  title={The charge transfer problem in density functional theory calculations of aqueously solvated molecules},
  author={Isborn, Christine M and Mar, Brendan D and Curchod, Basile FE and Tavernelli, Ivano and Mart{\'\i}nez, Todd J},
  journal={The Journal of Physical Chemistry B},
  volume={117},
  number={40},
  pages={12189--12201},
  year={2013},
  publisher={ACS Publications}
}

@article{vahtras1993integral,
  title={Integral approximations for LCAO-SCF calculations},
  author={Vahtras, O and Alml{\"o}f, J and Feyereisen, MW},
  journal={Chemical Physics Letters},
  volume={213},
  number={5-6},
  pages={514--518},
  year={1993},
  publisher={Elsevier}
}

@article{eichkorn1995auxiliary,
  title={Auxiliary basis sets to approximate Coulomb potentials},
  author={Eichkorn, Karin and Treutler, Oliver and {\"O}hm, Holger and H{\"a}ser, Marco and Ahlrichs, Reinhart},
  journal={Chemical physics letters},
  volume={240},
  number={4},
  pages={283--290},
  year={1995},
  publisher={Elsevier}
}

@article{weigend2002fully,
  title={A fully direct RI-HF algorithm: Implementation, optimised auxiliary basis sets, demonstration of accuracy and efficiency},
  author={Weigend, Florian},
  journal={Physical Chemistry Chemical Physics},
  volume={4},
  number={18},
  pages={4285--4291},
  year={2002},
  publisher={The Royal Society of Chemistry}
}

@article{manzer2015fast,
  title={Fast, accurate evaluation of exact exchange: The occ-RI-K algorithm},
  author={Manzer, Samuel and Horn, Paul R and Mardirossian, Narbe and Head-Gordon, Martin},
  journal={The Journal of chemical physics},
  volume={143},
  number={2},
  year={2015},
  publisher={AIP Publishing},
  pages={024113}
}

@article{polly2004fast,
  title={Fast Hartree--Fock theory using local density fitting approximations},
  author={Polly, Robert and Werner, Hans-Joachim and Manby, Frederick R and Knowles, Peter J},
  journal={Molecular Physics},
  volume={102},
  number={21-22},
  pages={2311--2321},
  year={2004},
  publisher={Taylor \& Francis}
}

@article{sodt2008hartree,
  title={Hartree-Fock exchange computed using the atomic resolution of the identity approximation},
  author={Sodt, Alex and Head-Gordon, Martin},
  journal={The Journal of chemical physics},
  volume={128},
  number={10},
  year={2008},
  publisher={AIP Publishing},
  pages={104106}
}

@article{merlot2013attractive,
  title={Attractive electron--electron interactions within robust local fitting approximations},
  author={Merlot, Patrick and Kj{\ae}rgaard, Thomas and Helgaker, Trygve and Lindh, Roland and Aquilante, Francesco and Reine, Simen and Pedersen, Thomas Bondo},
  journal={Journal of Computational Chemistry},
  volume={34},
  number={17},
  pages={1486--1496},
  year={2013},
  publisher={Wiley Online Library}
}

@article{ochsenfeld1998linear,
  title={Linear and sublinear scaling formation of Hartree--Fock-type exchange matrices},
  author={Ochsenfeld, Christian and White, Christopher A and Head-Gordon, Martin},
  journal={The Journal of chemical physics},
  volume={109},
  number={5},
  pages={1663--1669},
  year={1998},
  publisher={American Institute of Physics}
}

@article{kussmann2013pre,
  title={Pre-selective screening for matrix elements in linear-scaling exact exchange calculations},
  author={Kussmann, J{\"o}rg and Ochsenfeld, Christian},
  journal={The Journal of chemical physics},
  volume={138},
  number={13},
  year={2013},
  publisher={AIP Publishing},
  pages={134114}
}

@article{schwegler1996linear,
  title={Linear scaling computation of the Hartree--Fock exchange matrix},
  author={Schwegler, Eric and Challacombe, Matt},
  journal={The Journal of chemical physics},
  volume={105},
  number={7},
  pages={2726--2734},
  year={1996},
  publisher={American Institute of Physics}
}

@article{schwegler1997linear,
    author = {Schwegler, Eric and Challacombe, Matt and Head-Gordon, Martin},
    title = {Linear scaling computation of the Fock matrix. II. Rigorous bounds on exchange integrals and incremental Fock build},
    journal = {The Journal of Chemical Physics},
    volume = {106},
    number = {23},
    pages = {9708-9717},
    year = {1997},
    month = {06},
    issn = {0021-9606},
    doi = {10.1063/1.473833},
    url = {https://doi.org/10.1063/1.473833},
}

@article{friesner1985solution,
  title={Solution of self-consistent field electronic structure equations by a pseudospectral method},
  author={Friesner, Richard A},
  journal={Chemical physics letters},
  volume={116},
  number={1},
  pages={39--43},
  year={1985},
  publisher={Elsevier}
}

@article{friesner1987solution,
  title={Solution of the Hartree--Fock equations for polyatomic molecules by a pseudospectral method},
  author={Friesner, Richard A},
  journal={The Journal of chemical physics},
  volume={86},
  number={6},
  pages={3522--3531},
  year={1987},
  publisher={American Institute of Physics}
}

@article{neese2009efficient,
  title={Efficient, approximate and parallel Hartree--Fock and hybrid DFT calculations. A ‘chain-of-spheres’ algorithm for the Hartree--Fock exchange},
  author={Neese, Frank and Wennmohs, Frank and Hansen, Andreas and Becker, Ute},
  journal={Chemical Physics},
  volume={356},
  number={1-3},
  pages={98--109},
  year={2009},
  publisher={Elsevier}
}

@article{helmich2021improved,
  title={An improved chain of spheres for exchange algorithm},
  author={Helmich-Paris, Benjamin and de Souza, Bernardo and Neese, Frank and Izs{\'a}k, R{\'o}bert},
  journal={The Journal of Chemical Physics},
  volume={155},
  number={10},
  year={2021},
  publisher={AIP Publishing},
  pages={104109}
}

@article{laqua2018efficient,
  title={Efficient and linear-scaling seminumerical method for local hybrid density functionals},
  author={Laqua, Henryk and Kussmann, Jörg and Ochsenfeld, Christian},
  journal={Journal of Chemical Theory and Computation},
  volume={14},
  number={7},
  pages={3451--3458},
  year={2018},
  publisher={ACS Publications}
}

@article{laqua2020highly,
  title={Highly efficient, linear-scaling seminumerical exact-exchange method for graphic processing units},
  author={Laqua, Henryk and Thompson, Travis H and Kussmann, Jörg and Ochsenfeld, Christian},
  journal={Journal of chemical theory and computation},
  volume={16},
  number={3},
  pages={1456--1468},
  year={2020},
  publisher={ACS Publications}
}

@article{hohenstein2012tensor,
  title={Tensor hypercontraction density fitting. I. Quartic scaling second-and third-order M{\o}ller-Plesset perturbation theory},
  author={Hohenstein, Edward G and Parrish, Robert M and Mart{\'\i}nez, Todd J},
  journal={The Journal of chemical physics},
  volume={137},
  number={4},
  year={2012},
  publisher={AIP Publishing},
  pages={044103}
}

@article{parrish2012tensor,
  title={Tensor hypercontraction. II. Least-squares renormalization},
  author={Parrish, Robert M and Hohenstein, Edward G and Mart{\'\i}nez, Todd J and Sherrill, C David},
  journal={The Journal of chemical physics},
  volume={137},
  number={22},
  year={2012},
  publisher={AIP Publishing},
  pages={224106}
}

@article{lu2015compression,
  title={Compression of the electron repulsion integral tensor in tensor hypercontraction format with cubic scaling cost},
  author={Lu, Jianfeng and Ying, Lexing},
  journal={Journal of Computational Physics},
  volume={302},
  pages={329--335},
  year={2015},
  publisher={Elsevier}
}

@article{hu2017interpolative,
  title={Interpolative separable density fitting decomposition for accelerating hybrid density functional calculations with applications to defects in silicon},
  author={Hu, Wei and Lin, Lin and Yang, Chao},
  journal={Journal of Chemical Theory and Computation},
  volume={13},
  number={11},
  pages={5420--5431},
  year={2017},
  publisher={ACS Publications}
}

@article{lee2019systematically,
  title={Systematically improvable tensor hypercontraction: Interpolative separable density-fitting for molecules applied to exact exchange, second-and third-order M{\o}ller--Plesset perturbation theory},
  author={Lee, Joonho and Lin, Lin and Head-Gordon, Martin},
  journal={Journal of chemical theory and computation},
  volume={16},
  number={1},
  pages={243--263},
  year={2020},
  publisher={ACS Publications}
}

@article{rettig2023even,
  title={Even faster exact exchange for solids via tensor hypercontraction},
  author={Rettig, Adam and Lee, Joonho and Head-Gordon, Martin},
  journal={Journal of Chemical Theory and Computation},
  volume={19},
  number={17},
  pages={5773--5784},
  year={2023},
  publisher={ACS Publications}
}

@article{sharma2022fast,
  title={Fast exchange with Gaussian basis set using robust pseudospectral method},
  author={Sharma, Sandeep and White, Alec F and Beylkin, Gregory},
  journal={Journal of Chemical Theory and Computation},
  volume={18},
  number={12},
  pages={7306--7320},
  year={2022},
  publisher={ACS Publications}
}

@article{smyser2024use,
  title={Use of multigrids to reduce the cost of performing interpolative separable density fitting},
  author={Smyser, Kori E and White, Alec and Sharma, Sandeep},
  journal={The Journal of Physical Chemistry A},
  volume={128},
  number={35},
  pages={7451--7461},
  year={2024},
  publisher={ACS Publications}
}

@article{goedecker1996separable,
  title = {Separable dual-space Gaussian pseudopotentials},
  author = {Goedecker, S. and Teter, M. and Hutter, J.},
  journal = {Phys. Rev. B},
  volume = {54},
  issue = {3},
  pages = {1703--1710},
  numpages = {0},
  year = {1996},
  month = {Jul},
  publisher = {American Physical Society},
  doi = {10.1103/PhysRevB.54.1703},
  url = {https://link.aps.org/doi/10.1103/PhysRevB.54.1703}
}

@article{harbrecht2012low,
  title={On the low-rank approximation by the pivoted Cholesky decomposition},
  author={Harbrecht, Helmut and Peters, Michael and Schneider, Reinhold},
  journal={Applied numerical mathematics},
  volume={62},
  number={4},
  pages={428--440},
  year={2012},
  publisher={Elsevier}
}

@article{matthews2020improved,
  title={Improved grid optimization and fitting in least squares tensor hypercontraction},
  author={Matthews, Devin A},
  journal={Journal of chemical theory and computation},
  volume={16},
  number={3},
  pages={1382--1385},
  year={2020},
  publisher={ACS Publications}
}

@article{kohn1996density,
  title={Density functional and density matrix method scaling linearly with the number of atoms},
  author={Kohn, Walter},
  journal={Physical Review Letters},
  volume={76},
  number={17},
  pages={3168},
  year={1996},
  publisher={APS}
}

@article{ismail1999locality,
  title={Locality of the density matrix in metals, semiconductors, and insulators},
  author={Ismail-Beigi, Sohrab and Arias, Tomas A},
  journal={Physical review letters},
  volume={82},
  number={10},
  pages={2127},
  year={1999},
  publisher={APS}
}

@article{goedecker1999linear,
  title={Linear scaling electronic structure methods},
  author={Goedecker, Stefan},
  journal={Reviews of Modern Physics},
  volume={71},
  number={4},
  pages={1085},
  year={1999},
  publisher={APS}
}

@article{poole2000rook,
  title={The rook's pivoting strategy},
  author={Poole, George and Neal, Larry},
  journal={Journal of Computational and Applied Mathematics},
  volume={123},
  number={1-2},
  pages={353--369},
  year={2000},
  publisher={Elsevier}
}

@article{dunning1989gaussian,
  title={Gaussian basis sets for use in correlated molecular calculations. I. The atoms boron through neon and hydrogen},
  author={Dunning Jr, Thom H},
  journal={The Journal of chemical physics},
  volume={90},
  number={2},
  pages={1007--1023},
  year={1989},
  publisher={American Institute of Physics}
}

@article{woon1994gaussian,
  title={Gaussian basis sets for use in correlated molecular calculations. IV. Calculation of static electrical response properties},
  author={Woon, David E and Dunning Jr, Thom H},
  journal={The Journal of chemical physics},
  volume={100},
  number={4},
  pages={2975--2988},
  year={1994},
  publisher={American Institute of Physics}
}

@article{woon1993gaussian,
  title={Gaussian basis sets for use in correlated molecular calculations. III. The atoms aluminum through argon},
  author={Woon, David E and Dunning Jr, Thom H},
  journal={The Journal of chemical physics},
  volume={98},
  number={2},
  pages={1358--1371},
  year={1993},
  publisher={American Institute of Physics}
}

@article{balabanov2005systematically,
  title={Systematically convergent basis sets for transition metals. I. All-electron correlation consistent basis sets for the 3d elements Sc--Zn},
  author={Balabanov, Nikolai B and Peterson, Kirk A},
  journal={The Journal of chemical physics},
  volume={123},
  number={6},
  year={2005},
  publisher={AIP Publishing},
  pages={064107}
}

@article{weigend2005balanced,
  title={Balanced basis sets of split valence, triple zeta valence and quadruple zeta valence quality for H to Rn: Design and assessment of accuracy},
  author={Weigend, Florian and Ahlrichs, Reinhart},
  journal={Physical chemistry chemical physics},
  volume={7},
  number={18},
  pages={3297--3305},
  year={2005},
  publisher={The Royal Society of Chemistry}
}

@article{goerigk2017look,
  title={A look at the density functional theory zoo with the advanced GMTKN55 database for general main group thermochemistry, kinetics and noncovalent interactions},
  author={Goerigk, Lars and Hansen, Andreas and Bauer, Christoph and Ehrlich, Stephan and Najibi, Asim and Grimme, Stefan},
  journal={Physical Chemistry Chemical Physics},
  volume={19},
  number={48},
  pages={32184--32215},
  year={2017},
  publisher={The Royal Society of Chemistry}
}

@article{thompson2022lammps,
    title = {LAMMPS - a flexible simulation tool for particle-based materials modeling at the atomic, meso, and continuum scales},
    journal = {Computer Physics Communications},
    volume = {271},
    pages = {108171},
    year = {2022},
    issn = {0010-4655},
    doi = {10.1016/j.cpc.2021.108171},
    url = {https://www.sciencedirect.com/science/article/pii/S0010465521002836},
    author = {Aidan P. Thompson and H. Metin Aktulga and Richard Berger and Dan S. Bolintineanu and W. Michael Brown and Paul S. Crozier and Pieter J. {in 't Veld} and Axel Kohlmeyer and Stan G. Moore and Trung Dac Nguyen and Ray Shan and Mark J. Stevens and Julien Tranchida and Christian Trott and Steven J. Plimpton}
}

@article{eastman2024openmm,
    author = {Eastman, Peter and Galvelis, Raimondas and Pel{\'a}ez, Ra{\'u}l P. and Abreu, Charlles R. A. and Farr, Stephen E. and Gallicchio, Emilio and Gorenko, Anton and Henry, Michael M. and Hu, Frank and Huang, Jing and Kr{\"a}mer, Andreas and Michel, Julien and Mitchell, Joshua A. and Pande, Vijay S. and Rodrigues, Jo{\~a}o P. G. L. M. and Rodriguez-Guerra, Jaime and Simmonett, Andrew C. and Singh, Sukrit and Swails, Jason and Turner, Philip and Wang, Yuanqing and Zhang, Ivy and Chodera, John D. and De Fabritiis, Gianni and Markland, Thomas E.},
    title = {OpenMM 8: Molecular
Dynamics Simulation with Machine
Learning Potentials},
    journal = {The Journal of Physical Chemistry B},
    volume = {128},
    number = {1},
    pages = {109-116},
    year = {2024},
    month = {01},
    issn = {1520-6106},
    doi = {10.1021/acs.jpcb.3c06662},
    url = {https://doi.org/10.1021/acs.jpcb.3c06662},
}

@article{abascal2005general,
  title={A general purpose model for the condensed phases of water: TIP4P/2005},
  author={Abascal, Jose LF and Vega, Carlos},
  journal={The Journal of chemical physics},
  volume={123},
  number={23},
  year={2005},
  publisher={AIP Publishing},
  pages={234505}
}

@article{jorgensen1983comparison,
  title={Comparison of simple potential functions for simulating liquid water},
  author={Jorgensen, William L and Chandrasekhar, Jayaraman and Madura, Jeffry D and Impey, Roger W and Klein, Michael L},
  journal={The Journal of chemical physics},
  volume={79},
  number={2},
  pages={926--935},
  year={1983},
  publisher={American Institute of Physics}
}

@article{maier2015ff14sb,
  title={ff14SB: improving the accuracy of protein side chain and backbone parameters from ff99SB},
  author={Maier, James A and Martinez, Carmenza and Kasavajhala, Koushik and Wickstrom, Lauren and Hauser, Kevin E and Simmerling, Carlos},
  journal={Journal of chemical theory and computation},
  volume={11},
  number={8},
  pages={3696},
  year={2015}
}

@article{joung2008determination,
  title={Determination of alkali and halide monovalent ion parameters for use in explicitly solvated biomolecular simulations},
  author={Joung, In Suk and Cheatham, Thomas E},
  journal={The journal of physical chemistry. B},
  volume={112},
  number={30},
  pages={9020},
  year={2008}
}

@article{potoff2001vapor,
  title={Vapor--liquid equilibria of mixtures containing alkanes, carbon dioxide, and nitrogen},
  author={Potoff, Jeffrey J and Siepmann, J Ilja},
  journal={AIChE journal},
  volume={47},
  number={7},
  pages={1676--1682},
  year={2001},
  publisher={Wiley Online Library}
}

@article{wang2004development,
  title={Development and testing of a general amber force field},
  author={Wang, Junmei and Wolf, Romain M and Caldwell, James W and Kollman, Peter A and Case, David A},
  journal={Journal of computational chemistry},
  volume={25},
  number={9},
  pages={1157--1174},
  year={2004},
  publisher={Wiley Online Library}
}

@article{case2023ambertools,
  title={AmberTools},
  author = {Case, David A. and Aktulga, Hasan Metin and Belfon, Kellon and Cerutti, David S. and Cisneros, G. Andr{\'e}s and Cruzeiro, Vin{\'i}cius Wilian D. and Forouzesh, Negin and Giese, Timothy J. and G{\"o}tz, Andreas W. and Gohlke, Holger and Izadi, Saeed and Kasavajhala, Koushik and Kaymak, Mehmet C. and King, Edward and Kurtzman, Tom and Lee, Tai-Sung and Li, Pengfei and Liu, Jian and Luchko, Tyler and Luo, Ray and Manathunga, Madushanka and Machado, Matias R. and Nguyen, Hai Minh and O'Hearn, Kurt A. and Onufriev, Alexey V. and Pan, Feng and Pantano, Sergio and Qi, Ruxi and Rahnamoun, Ali and Risheh, Ali and Schott-Verdugo, Stephan and Shajan, Akhil and Swails, Jason and Wang, Junmei and Wei, Haixin and Wu, Xiongwu and Wu, Yongxian and Zhang, Shi and Zhao, Shiji and Zhu, Qiang and Cheatham, Thomas E. and Roe, Daniel R. and Roitberg, Adrian and Simmerling, Carlos and York, Darrin M. and Nagan, Maria C. and Merz, Kenneth M.},
  journal={Journal of chemical information and modeling},
  volume={63},
  number={20},
  pages={6183},
  year={2023}
}

@article{boothroyd2023development,
  title={Development and benchmarking of open force field 2.0. 0: the sage small molecule force field},
  author = {Boothroyd, Simon and Behara, Pavan Kumar and Madin, Owen C. and Hahn, David F. and Jang, Hyesu and Gapsys, Vytautas and Wagner, Jeffrey R. and Horton, Joshua T. and Dotson, David L. and Thompson, Matthew W. and Maat, Jessica and Gokey, Trevor and Wang, Lee-Ping and Cole, Daniel J. and Gilson, Michael K. and Chodera, John D. and Bayly, Christopher I. and Shirts, Michael R. and Mobley, David L.},
  journal={Journal of Chemical Theory and Computation},
  volume={19},
  number={11},
  pages={3251},
  year={2023}
}

@article{jakalian2000fast,
  title={Fast, efficient generation of high-quality atomic charges. AM1-BCC model: I. Method},
  author={Jakalian, Araz and Bush, Bruce L and Jack, David B and Bayly, Christopher I},
  journal={Journal of computational chemistry},
  volume={21},
  number={2},
  pages={132--146},
  year={2000},
  publisher={Wiley Online Library}
}

@article{jakalian2002fast,
  title={Fast, efficient generation of high-quality atomic charges. AM1-BCC model: II. Parameterization and validation},
  author={Jakalian, Araz and Jack, David B and Bayly, Christopher I},
  journal={Journal of computational chemistry},
  volume={23},
  number={16},
  pages={1623--1641},
  year={2002},
  publisher={Wiley Online Library}
}

@article{liddell1997photoinduced,
  title={Photoinduced charge separation and charge recombination to a triplet state in a carotene- porphyrin- fullerene triad},
  author={Liddell, Paul A and Kuciauskas, Darius and Sumida, John P and Nash, Boaz and Nguyen, Dorothy and Moore, Ana L and Moore, Thomas A and Gust, Devens},
  journal={Journal of the American Chemical Society},
  volume={119},
  number={6},
  pages={1400--1405},
  year={1997},
  publisher={ACS Publications}
}

@article{nandi2014pitfalls,
  title={Pitfalls in bromination reactions of zinc porphyrins: two-sided ring opening of the porphyrin macrocycle},
  author={Nandi, Goutam and Titi, Hatem M and Goldberg, Israel},
  journal={Inorganic Chemistry},
  volume={53},
  number={15},
  pages={7894--7900},
  year={2014},
  publisher={ACS Publications}
}

@article{gravzulis2012crystallography,
  title={Crystallography Open Database (COD): an open-access collection of crystal structures and platform for world-wide collaboration},
  author={Gra{\v{z}}ulis, Saulius and Da{\v{s}}kevi{\v{c}}, Adriana and Merkys, Andrius and Chateigner, Daniel and Lutterotti, Luca and Quiros, Miguel and Serebryanaya, Nadezhda R and Moeck, Peter and Downs, Robert T and Le Bail, Armel},
  journal={Nucleic acids research},
  volume={40},
  number={D1},
  pages={D420--D427},
  year={2012},
  publisher={Oxford University Press}
}

@article{chiu2005high,
  title={High-resolution x-ray crystal structures of the villin headpiece subdomain, an ultrafast folding protein},
  author={Chiu, Thang K and Kubelka, Jan and Herbst-Irmer, Regine and Eaton, William A and Hofrichter, James and Davies, David R},
  journal={Proceedings of the National Academy of Sciences},
  volume={102},
  number={21},
  pages={7517--7522},
  year={2005},
  publisher={National Academy of Sciences}
}

@article{adamo1999toward,
  title={Toward reliable density functional methods without adjustable parameters: The PBE0 model},
  author={Adamo, Carlo and Barone, Vincenzo},
  journal={The Journal of chemical physics},
  volume={110},
  number={13},
  pages={6158--6170},
  year={1999},
  publisher={American Institute of Physics}
}

\clearpage
\onecolumngrid
\startsupplement
\section*{Appendix}
\section{Choosing $\alpha _0$}
\subsection{$E_a^{\alpha_0 \rightarrow \infty}$}
Broadly speaking, this term includes errors due to insufficient grid resolution (aliasing error). In our scheme, it contains two terms.
\begin{equation}
   E_a^{\alpha_0 \rightarrow \infty} = E_a^{\text{alias-elec}} + E_a^{\text{alias-comp}}
\end{equation}
$E^{\text{PW-elec}}_a$ aims to measure the error in Coulomb energy of smooth electron density ($\tilde{n}$) resulting from discarding high-frequency Fourier components due to enforcing the plane-wave cutoff $E_c$. $E^{\text{PW-comp}}_a$ aims to measure a similar error in representing compensating charge (exponent $\alpha_0$) at the given plane-wave cutoff $E_c$.

\paragraph{$E^{\text{alis-elec}}_a$}
The Coulomb energy of a given electron density $\rho$ is evaluated in reciprocal space as
\begin{equation}
   E_H[\rho]=\frac12\int\!\frac{d^3G}{(2\pi)^3}\,\frac{4\pi}{G^2}\,|\rho(\mathbf G)|^2
\end{equation}
In order to measure the error, we first use the smooth part of the atomic density guess ($\rho = \tilde{n}_a$) and evaluate the tail of the integral starting from the plane-wave cutoff $G_\text{max} = \sqrt{2E_c}$.
\begin{align}
   E^{\text{alias-elec}}_a &= \frac12\int_{G_{\text{max}}}^{\infty}\!\frac{d^3G}{(2\pi)^3}\,\frac{4\pi}{G^2}\,|\tilde{n}_a(\mathbf G)|^2\\
   &=\frac1\pi\int_{G_{\text{max}}}^{\infty}|\tilde{n}_a(G)|^2\,dG
\end{align}
where we assume $\tilde{n}_a$ is isotropic and therefore
\begin{equation}
 \tilde{n}_a(G) =4\pi\!\int_0^\infty\!\tilde{n}_a(r)\,\frac{\sin Gr}{Gr}\,r^2dr
\end{equation}
Note that we also boost each AO's contribution to at least 0.01$e$, because even if AOs with higher angular momentum may not contribute significantly to $\tilde{n}_a$, they still contribute to the error in the Fock matrix.

\paragraph{$E^{\text{PW-comp}}_a$} \label{alias-comp}
We now need to evaluate the aliasing error from representing the compensating charge on the grid. Unlike the case for the electron density, the compensating charge has a definite exponent (namely, $\alpha_0$). Therefore, the aliasing error of representing a Gaussian with exponent $\alpha_0$ and total charge $q_a$ using plane-wave cutoff $E_c$ is directly given by
\begin{equation}
   E^{\rm alias}_a=q_a^2\,\sqrt{\alpha_0}\,F(E_c/\alpha_0)
\end{equation}
$q_a$ is the ``sharp'' charge from the atomic guess evaluated in the Mulliken fashion as $\sum_{\mu\nu}P_{\mu\nu}\,(S-\tilde S)_{\mu\nu}$. $F$ is the aliasing error function and its value is numerically tabulated ($F=8\times10^{-4}$ at $E_c/\alpha_0=6$, $8\times10^{-5}$ at 8,
$8\times10^{-6}$ at 10).

\subsection{$E_a^{\alpha_0 \rightarrow 0}$}
Similarly, this error also includes two contributions
\begin{equation}
   E_a^{\alpha_0 \rightarrow 0} = E_a^{\text{ovlp}} + E_a^{\text{fit}}
\end{equation}
$E_a^{\text{ovlp}}$ is the error from overlapping augmentation sphere $U_a$ and its neighbours. $E_a^{\text{fit}}$ is the error from fitting the diffuse tail of AOs in the augmentation sphere $U_a$ (Eqn. \ref{paw-all-fit} and \ref{paw-smooth-fit}).

\paragraph{$E_a^{\text{ovlp}}$}
In theory, the augmentation spheres should not overlap with each other. In practice, however, strictly enforcing this requirement will result in high aliasing error $E^{\alpha_0 \rightarrow \infty}_a$ and therefore the spheres are allowed to overlap somewhat. We then choose to heuristically measure the overlap error by relating it to the Coulomb repulsion between charges on atom $a$ and all its neighbours $b$.
\begin{equation}
\begin{split}
   E^{\text{ovlp}}_a = \sum_{b} &\left[(g_{\alpha_0, q_a, r_a}|g_{\infty, q_b, r_b}) - (g_{\alpha_0, q_a, r_a}|g_{\alpha_b, q_b, r_b}) \right] +\\
   &\left[(g_{\infty, q_a, r_a}|g_{\alpha_b, q_b, r_b}) - (g_{\alpha_0, q_a, r_a}|g_{\alpha_b, q_b, r_b}) \right]
\end{split}
\end{equation}
$g_{\alpha, q, r}$ is a gaussian charge with exponent $\alpha$, total charge $q$, and center $r$. One can see that the overlap error vanishes as $\alpha \rightarrow \infty$. The above expression can be evaluated analytically as
\begin{align}
   E^{\text{ovlp}}_a &= \sum_b \frac{q_a q_b}{r_{ab}}\left[\operatorname{erf}\left(\sqrt{\alpha_0} r_{ab}\right) + \operatorname{erf}\left(\sqrt{\alpha_b} r_{ab}\right) - 2 \operatorname{erf}\left(\sqrt{\mu} r_{ab}\right)\right]
\end{align}
$q_a, q_b$ are the sharp charges on atom $a, b$ respectively as in Sec. \ref{alias-comp}. $r_{ab}$ is the distance between atom $a$ and a given neighbour $b$. $\alpha_b$ is short-hand notation for $\alpha_0$ for atom $b$. $\mu= \alpha_0 \alpha_b/(\alpha_0+\alpha_b)$.

For the case when the neighbor atom $b$ is the same element as $a$, we simply have $\alpha_b = \alpha_0$. Otherwise, we choose $\alpha_b = 32.4/r_{ab}^2$ to avoid coupling the $\alpha _0$ equations between atom types. Hence, the summation breaks into two parts
\begin{equation}
   E^{\text{ovlp}}_a = E^{\text{ovlp-same}}_a + E^{\text{ovlp-diff}}_a
\end{equation}
$E^{\text{ovlp-same}}_a$ includes neighbours of $a$ that is the same element and $E^{\text{ovlp-diff}}_a$ collects the rest.

\paragraph{$E^{fit}_a$}
As the augmentation spheres enlarge, the fitting error increases because primitives centered on atom $a$ cannot represent well AOs centered on neighbouring atoms. In other words, the discrepancy due to fitting $|\delta\psi_\mu\rangle \equiv |\psi_\mu\rangle - |\psi_\mu^a\rangle$ increases. We can therefore evaluate the fitting error for each atom $a$ as
\begin{align}
   E^{\text{fit}}_a &= |\sum_{\mu \notin a}\sum_{\nu \in a} P_{\mu\nu} \langle \delta \psi_\mu|\psi_\nu \rangle |\\
   &\leq\sum_{\mu \notin a}\sum_{\nu \in a} \sqrt{P_{\mu\mu} P_{\nu\nu}} |\langle \delta \psi_\mu|\psi_\nu \rangle|
   \label{fit-err-approx}
\end{align}
$P$ is the density matrix from the atomic guess. The overlap integral $\langle \delta \psi_\mu|\psi_\nu \rangle$ is calculated using a dense atomic grid. We used the fact $|P_{\mu\nu}| \leq \sqrt{P_{\mu\mu}P_{\nu\nu}}$ and used Eqn. \ref{fit-err-approx} as the final approximation of $E^{\text{fit}}_a$.

\subsection{Refitting}
Because our measure of error is heuristic, it is unclear how each of the error terms relate to the final SCF energy. Therefore, we inserted a fitting coefficient in front of each term, such that the final objective function becomes
\begin{align}
   E_a^{\alpha_0 \rightarrow \infty} &= c_1E_a^{\text{alias-elec}} + c_2E_a^{\text{alias-comp}}\\
   E_a^{\alpha_0 \rightarrow 0} &= c_3E_a^{\text{ovlp-same}} + c_4E_a^{\text{ovlp-diff}} + c_5E_a^{\text{fit}}
\end{align}
We then ran 1526 SCF calculations using cc-pVDZ and cc-pVTZ bases on the W4-11 set and performed a least-squares fit to
\begin{equation}
   \text{SCF Error} = \sum_a E_a^{\alpha_0 \rightarrow \infty} + E_a^{\alpha_0 \rightarrow 0}
\end{equation}
Since all error measures (apart from $E^{\text{fit}}_a$) have units of energy, we expect the fitting coefficient to be close to unity, which turns out to be the case.

\clearpage

\section{ISDF Integral Classification and Evaluation}

Once the ISDF procedure is complete, all that remains before the exchange
build is the evaluation of the ISDF Coulomb integrals between cell pairs.

\begin{equation}
    V^{(i,j)}_{xy}=\iint\frac{\xi^i_x(r)\xi^j_y(r')}{|r-r'|}drdr'
\end{equation}

Rather than evaluate every cell pair, $(i,j)$, with numerically exact integrals,
cell pairs are categorized as either near-field or far-field.
Pairs of identical or adjacent cells (including diagonal neighbors) are
always treated as near-field, since the singularity of the Coulomb kernel
requires exact evaluation.
All remaining pairs are approximated using a kernel-independent FMM proxy,
available at orders $k=8$, 6,
and 4, with lower orders typically sufficient for more distant pairs.
For each of these pairs, we select the cheapest proxy order which satisfies
Eqn. \ref{eqn: fmm}, falling back to near-field evaluation if none does
(though this has not happened with the usual tolerances in our experience).

\begin{gather}
    \left\| V^{(i,j)}_{\infty}-V^{(i,j)}_{k} \right\| < \theta_{\text{FMM}},
    \qquad k\in\{4,6,8\} \label{eqn: fmm}\\
    V^{(i,j)}_{k,xy}=\iint \xi^i_x(r)\left[\sum_{n,n'}
    \mathcal{L}^{i}_{n}(r)\,K_k(n,n')\,\mathcal{L}^{j}_{n'}(r')\right]
    \xi^j_y(r')\,dr\,dr',
    \qquad K_k(n,n')=\frac{1}{|t^{i}_n-t^{j}_{n'}|}
\end{gather}

Here, $\|\cdot\|$ denotes the Frobenius norm, $V^{(i,j)}_{\infty}$ the exact
integrals, and $\mathcal{L}(r)$ the FMM interpolating Lagrange polynomials
defined at the Chebyshev nodes, $t_n$, of order $k$.
Ultimately, however, the goal is to avoid calculating $V^{(i,j)}_\infty$, as
this is an expensive calculation. To do this, we recognize that the inner
portion of the proxy depends only on the geometry and not the ISDF functions
at all. Thus, we can define the residual, $R_k(r,r')$,

\begin{equation}
    R_k(r,r')=\frac{1}{|r-r'|}-\sum_{n,n'}\mathcal{L}^i_{n}(r)\,K_k(n,n')\,
    \mathcal{L}^j_{n'}(r')
\end{equation}

which allows us to write, with grid weight $\omega$,

\begin{align}
    E_{xy}^{(i,j)}&\equiv V_{\infty,xy}^{(i,j)}-V_{k,xy}^{(i,j)}\\
    &=\iint \xi^i_x(r)R_k(r,r')\xi_y^j(r')drdr'\\
    &\approx\omega^2\sum_{r_d \in i} \sum_{r_{d'}\in j}
    \xi^i_x(r_d)R_k(r_d,r_{d'})\xi_y^j(r_{d'})
\end{align}

We then use the triangle inequality to bound this error.

\begin{align}
    |E_{xy}^{(i,j)}|
    &\leq\omega^2\sum_{r_d \in i} \sum_{r_{d'}\in j}
    |\xi^i_x(r_d)||R_k(r_d,r_{d'})||\xi_y^j(r_{d'})|\\
    &\leq\omega^2\sum_{r_d \in i} \sum_{r_{d'}\in j} |\xi^i_x(r_d)|
    \left[\sup_{r_d\in i,r_{d'}\in j}|R_k(r_d,r_{d'})|\right]
    |\xi_y^j(r_{d'})|\\
    &\equiv M_k^{(i,j)}\left(\sum_{r_d \in i}\omega|\xi^i_x(r_d)|\right)
    \left(\sum_{r_{d'}\in j}\omega|\xi_y^j(r_{d'})|\right)\\
    &\equiv M_k^{(i,j)}s^i_x s^j_y
\end{align}

where we have pulled the supremum of the residual out of the sum in order to
collapse the ISDF functions to $s^i_x$ and $s^j_y$. Note at this point that
the supremum depends only on geometry and, since our cells are translationally
invariant, only on the displacement between cells, $\Delta_{ij}$. Better yet,
by factoring out the cell side length, $dn$, where $d$ is the grid spacing and
$n$ the number of grid points per cell axis, the remaining value is completely
independent of the grid spacing. Therefore, for a given $n$, the supremum for a
cell of unit side length, $\varepsilon_k^{\Delta_{ij}}$, can be precomputed at
various displacements, requiring only a simple lookup table at runtime.

\begin{equation}
    M_k^{(i,j)}=\frac{\varepsilon_k^{\Delta_{ij}}}{dn}
\end{equation}

Finally, we can use this result to bound the original norm of interest.

\begin{align}
    \left\| V^{(i,j)}_{\infty}-V^{(i,j)}_{k} \right\|&=
    \sqrt{\sum_{xy}|E^{(i,j)}_{xy}|^2}\\
    &\leq\sqrt{\frac{\left(\varepsilon_k^{\Delta_{ij}}\right)^2
    \sum_x{s_x^i}^2\sum_y{s_y^j}^2}{d^2n^2}}\\
    &=\frac{\varepsilon_k^{\Delta_{ij}}s^is^j}{dn}
\end{align}

where $s^i=\sqrt{\sum_x {s_x^i}^2}$ is a cell-based quantity that can be
computed once after the ISDF functions are determined. In practice, this tends
to be a rather loose upper bound, as it essentially assumes all the ISDF
functions are closely bunched near the nearest edges and corners of the two
cells, and discards cancellation between contributions of opposite sign.
Therefore, $\theta_{\text{FMM}}$ is chosen empirically such that the resulting
energy errors are roughly an order of magnitude below those from the ISDF
tolerance.

\subsection{Far-Field Integrals}

$V^{(i,j)}$ for a cell pair is not stored if it is assigned to any of the
far-field categories, as storing all $O(N^2)$ such pairs would require too
much memory. Instead, each ISDF function is projected onto the Chebyshev
nodes, and those values are stored once per cell, requiring only $O(N)$
memory.

\begin{equation}
    W^i_{nx}\equiv\omega\sum_{r_d \in i} \xi^i_x(r_d)\mathcal{L}^i_{n}(r_d)
\end{equation}

Then, during each exchange build, the FMM kernel is constructed on the fly
to evaluate the integrals between far-field cell pairs.

\begin{equation}
    V^{(i,j)}_{k,xy}=\sum_{n,n'}W^i_{nx}K_k(n,n')W^j_{n'y}
\end{equation}

\subsection{Near-Field Integrals}

Near-field cell pairs consist of each cell paired with itself and with its
adjacent cells, along with any more distant pairs for which no proxy order
satisfies Eqn. \ref{eqn: fmm}. For these pairs, no approximation to the
Coulomb kernel is made, and the integrals are evaluated directly on the grid,
\begin{equation}
    V^{(i,j)}_{xy}=\omega^2\sum_{r\in i}\sum_{r'\in j}
    \xi^i_x(r)\,\frac{1}{|r-r'|}\,\xi^j_y(r').
\end{equation}

Because the grid is uniform, $1/|r-r'|$ depends only on the displacement
between the two points, so the inner sum is simply a convolution of the ISDF
function with the Coulomb kernel. Convolutions are exactly what FFTs do best:
transforming $\xi^i_x$ to reciprocal space, multiplying by the transformed
kernel, $\hat v(G)$, and transforming back gives the potential of $\xi^i_x$ at
every grid point at once,
\begin{equation}
    u^i_x(r')=\mathcal{F}^{-1}\left[\hat v(G)\,
    \mathcal{F}\left[\xi^i_x\right](G)\right](r'),
\end{equation}
where the grid volume elements have been absorbed into $\hat v$. Each
near-field block then follows from a single matrix product,
$V^{(i,j)}_{xy}=\sum_{r'\in j}u^i_x(r')\,\xi^j_y(r')$.

The only complication is that the FFT is periodic, while our ISDF functions
are not. To keep a function from interacting with its own periodic images, we
place it in a zero-padded box and replace $1/r$ with a truncated kernel that
vanishes beyond a cutoff radius, $R_c$, whose Fourier transform has a simple
closed form,
\begin{equation}
    v(r)=\frac{\Theta(R_c-r)}{r},
    \qquad
    \hat v(G)=\frac{4\pi}{G^2}\left[1-\cos(GR_c)\right],
    \qquad
    \hat v(0)=2\pi R_c^2.
\end{equation}
So long as $R_c$ is larger than any separation the near-field blocks need,
while the padded box is large enough that a function cannot reach its own
images, the truncated kernel is identical to $1/r$ for every pair of points
that matters, and the integrals are numerically exact. The one remaining
singular term, $r=r'$, takes the finite value given by the Fourier
representation of the kernel on the grid.

In practice, a few details keep this efficient. Because the cutoff sphere must
reach the farthest corners of the neighboring cells, transforming the truncated
kernel directly would require a much larger box than the convolutions
themselves need. We therefore build the kernel once, at the start of the
calculation, on a large auxiliary grid, trim it in real space to only the
displacements we need, and transform it back on the smaller padded grid used
for all subsequent convolutions. Three such padded grids are prepared, spanning
1, 3, and 5 cells along each axis, and each source cell uses the smallest one
that reaches all of its near-field partners, most often the 3-cell grid. The
ISDF functions of each source cell are then processed in batches, and since a
single pair of FFTs gives the potential on every neighboring cell at once, the
cost is one forward and one inverse FFT per ISDF function,
shared among all of its near-field partners, plus one small matrix product per
cell pair.

\clearpage

\section{Prefactor Optimizations}

In addition to the techniques of the paper, we use several optimizations to reduce the prefactor further.

\subsection{Interpolating Functions from the Cholesky Factor}

Rather than directly solving the linear equations of the
interpolating functions,
$Z(r_x,r)=\sum_y Z(r_x,r_y)\,\xi^i_y(r)$, we obtain them from the pivoted
Cholesky decomposition already used to select each cell's interpolation points.
The Cholesky vectors, $\ell^i_y(r)$, reproduce the columns
of $Z$ at the interpolation points exactly,
$Z(r,r_x)=\sum_y \ell^i_y(r)\,\ell^i_y(r_x)$, so that these equations reduce to
\begin{equation}
    \xi^i_x(r)=\sum_y \left[\left(\Lambda^i\right)^{-1}\right]_{xy}\ell^i_y(r),
    \qquad \Lambda^i_{xy}=\ell^i_x(r_y).
\end{equation}
Since a selected point's residual vanishes in every subsequent step, $\Lambda^i$
is upper triangular in pivot order, and thus the interpolating functions are obtained from
a single triangular solve. The decomposition itself never forms $Z$, rebuilding
only each pivot's column from the AO values using the form of $Z$ given
in the main text, except in cells with many AOs, where we instead form $Z$ and
use LAPACK's blocked pivoted Cholesky.

\subsection{Pruned Near-Field FFTs}

Although a single pair of FFTs serves every near-field partner of a source cell,
most of each full 3D transform is wasted: $\xi^i_x$ occupies only one cell
of its padded grid, and $u^i_x$ is only needed on the neighboring cells to one
side of cell $i$, since $V^{(j,i)}=\big(V^{(i,j)}\big)^{\mathsf T}$. We therefore
prune the transforms. On each padded grid, the truncated kernel is transformed
once along $y$ and $z$ only, and for each ISDF function we transform along $z$
and then $y$ only on the grid lines that cell $i$ occupies. The convolution along
$x$ is then performed directly in real space, which for a cell only $n$ grid
points wide is cheaper than a forward and inverse FFT, and only on the planes
occupied by a near-field partner. Finally, only the grid lines a partner occupies
are transformed back, giving $u^i_x$ on exactly the points needed for
$V^{(i,j)}_{xy}$.

\subsection{AO Compression}

Within each cell $i$, the smooth AO values on the interpolation points form a
matrix $X^i_{x\mu}=\tilde{\phi}_\mu(r_x)$, which allows us to write the smooth cell pair contribution to the exchange matrix as
\begin{equation}
    K^{(i,j)}\leftarrow \big(X^i\big)^{\mathsf T}
    \left[V^{(i,j)}\circ\left(X^iP^{(i,j)}\big(X^j\big)^{\mathsf T}\right)\right]X^j,
\end{equation}
where $K^{(i,j)}$ and $P^{(i,j)}$ are the blocks of $K$ and $P$ over the AOs of
cells $i$ and $j$, and $\circ$ is the elementwise product. Because many AOs,
particularly diffuse ones, are nearly linearly dependent over the small extent of
a cell, we replace $X^i$ by its truncated singular value decomposition,
$X^i\approx U^iR^i$, where $U^i$ holds the left singular vectors whose singular
values exceed a cutoff $\tau$ (in our case, 200 times the ISDF tolerance) and
$R^i=\big(U^i\big)^{\mathsf T}X^i$. The contribution then becomes
\begin{equation}
    K^{(i,j)}\leftarrow \big(R^i\big)^{\mathsf T}\big(U^i\big)^{\mathsf T}
    \left[V^{(i,j)}\circ\left(U^i\tilde{P}^{(i,j)}\big(U^j\big)^{\mathsf T}\right)\right]
    U^jR^j,
    \qquad \tilde{P}^{(i,j)}=R^iP^{(i,j)}\big(R^j\big)^{\mathsf T},
\end{equation}
so the contractions over interpolation points scale with the number of retained
singular values rather than the number of AOs. We keep the factored form only in
cells where it reduces cost and use the same compression in the compensating
charge terms, while the density screening still uses the uncompressed AO values.

\subsection{Additional Implementation Details}

Because $K$ is symmetric, only cell pairs $(i,j)$ with $i\leq j$ are evaluated,
and $K$ is symmetrized at the end. For each source cell, the density matrix is
gathered once over all of its partners' AOs, and its contributions are
accumulated in a local buffer that is added to $K$ once per cell rather than once
per pair. The order of each chain of matrix multiplications, including the
far-field products $\sum_{n,n'}W^i_{nx}K_k(n,n')W^j_{n'y}$, is chosen per pair to
minimize the floating point cost, and in the compensating charge terms the
contributions of both sets of fitting coefficients, $c^a_{P\mu}$ and
$\tilde{c}^a_{P\mu}$, are stacked into single matrix multiplications. Finally,
cells are distributed dynamically across threads in order of
decreasing number of interpolation points, with each thread using
single-threaded BLAS.

\clearpage

\section{HF Accuracy Summaries by Benchmark}
\subsection{cc-pVDZ}
\begin{table*}[!htbp]
\centering
\caption{Mean absolute error $\pm$ one standard deviation against analytic results per GMTKN55 subset, per atom ($\mu$Ha/atom) and per reaction ($\mu$Ha); J/K: mean absolute SPLICE Coulomb (J) / exchange (K) energy error per atom on the analytic density ($\mu$Ha/atom).}
\label{tab:gmtkn55_hf_ccpvdz}
\fontsize{7.5pt}{8.5pt}\selectfont
\setlength{\tabcolsep}{4pt}
\resizebox{\ifdim\width>\linewidth\linewidth\else\width\fi}{!}{%
\begin{tabular}{llcccccc}
\toprule
 &  &  &  & \multicolumn{4}{c}{SPLICE} \\
\cmidrule(lr){5-8}
Subset & Error & RIJCOSX & RI-JK & loose & normal & tight & extra tight \\
\midrule
W4-11 & per atom & $40.27 \pm 32.36$ & $69.19 \pm 78.57$ & $1516.61 \pm 1517.92$ & $222.40 \pm 269.16$ & $26.24 \pm 36.69$ & $5.08 \pm 6.07$ \\
 & J/K & -- & -- & $183.50 / 1213.66$ & $162.73 / 81.77$ & $26.21 / 10.19$ & $5.57 / 1.61$ \\
 & reaction & $109.72 \pm 111.13$ & $245.13 \pm 256.40$ & $9347.39 \pm 9500.25$ & $723.16 \pm 764.98$ & $95.98 \pm 149.90$ & $18.87 \pm 21.82$ \\
\midrule
SIE4x4 & per atom & $30.09 \pm 18.16$ & $4.48 \pm 3.90$ & $1305.92 \pm 1313.14$ & $64.92 \pm 81.54$ & $4.22 \pm 3.05$ & $3.90 \pm 3.22$ \\
 & J/K & -- & -- & $26.34 / 1276.44$ & $24.07 / 57.96$ & $7.43 / 5.54$ & $4.78 / 2.00$ \\
 & reaction & $47.48 \pm 39.97$ & $12.17 \pm 14.10$ & $1589.43 \pm 1094.59$ & $251.98 \pm 155.01$ & $13.33 \pm 7.85$ & $3.71 \pm 2.21$ \\
\midrule
RC21 & per atom & $18.90 \pm 5.52$ & $26.42 \pm 23.38$ & $919.24 \pm 958.49$ & $121.45 \pm 181.32$ & $6.97 \pm 8.18$ & $4.23 \pm 4.41$ \\
 & J/K & -- & -- & $114.64 / 767.89$ & $103.56 / 22.21$ & $9.82 / 3.60$ & $5.52 / 1.69$ \\
 & reaction & $31.20 \pm 31.20$ & $41.18 \pm 25.31$ & $3014.94 \pm 2332.27$ & $514.96 \pm 512.29$ & $34.62 \pm 33.67$ & $33.51 \pm 29.02$ \\
\midrule
BH76RC & reaction & $45.57 \pm 31.99$ & $45.77 \pm 49.84$ & $3160.45 \pm 2451.12$ & $219.95 \pm 306.65$ & $35.53 \pm 33.19$ & $11.17 \pm 5.98$ \\
\midrule
RSE43 & per atom & $29.13 \pm 10.48$ & $30.35 \pm 21.21$ & $760.75 \pm 266.69$ & $103.06 \pm 97.43$ & $9.99 \pm 17.11$ & $2.46 \pm 2.67$ \\
 & J/K & -- & -- & $82.93 / 637.36$ & $77.66 / 25.71$ & $11.25 / 3.66$ & $3.43 / 1.06$ \\
 & reaction & $42.21 \pm 23.27$ & $27.87 \pm 22.84$ & $2338.51 \pm 1779.54$ & $119.05 \pm 86.15$ & $16.49 \pm 11.30$ & $2.26 \pm 2.19$ \\
\midrule
ISO34 & per atom & $23.35 \pm 5.17$ & $23.00 \pm 13.43$ & $660.59 \pm 227.39$ & $66.34 \pm 56.79$ & $3.70 \pm 2.35$ & $1.79 \pm 1.69$ \\
 & J/K & -- & -- & $49.35 / 583.25$ & $44.40 / 21.96$ & $6.32 / 2.62$ & $2.93 / 1.16$ \\
 & reaction & $40.51 \pm 37.51$ & $34.64 \pm 33.38$ & $1775.35 \pm 1323.19$ & $180.48 \pm 211.73$ & $12.71 \pm 7.56$ & $7.92 \pm 6.50$ \\
\midrule
ISOL24 & per atom & $23.21 \pm 3.71$ & $31.32 \pm 14.05$ & $322.05 \pm 101.01$ & $42.97 \pm 30.26$ & $4.82 \pm 5.39$ & $1.60 \pm 1.10$ \\
 & J/K & -- & -- & $39.94 / 252.26$ & $36.08 / 7.40$ & $6.19 / 2.02$ & $2.55 / 1.01$ \\
 & reaction & $63.75 \pm 76.86$ & $111.26 \pm 104.38$ & $2587.17 \pm 1721.45$ & $259.00 \pm 241.70$ & $27.25 \pm 26.95$ & $18.82 \pm 14.57$ \\
\midrule
BH76 & per atom & $31.47 \pm 17.22$ & $24.70 \pm 36.65$ & $1218.50 \pm 903.78$ & $105.92 \pm 157.05$ & $10.30 \pm 13.44$ & $3.48 \pm 4.00$ \\
 & J/K & -- & -- & $76.13 / 1084.60$ & $52.37 / 57.93$ & $8.49 / 6.66$ & $4.26 / 1.84$ \\
 & reaction & $39.55 \pm 32.93$ & $25.35 \pm 36.54$ & $3054.27 \pm 2426.09$ & $227.40 \pm 186.48$ & $27.50 \pm 27.51$ & $7.03 \pm 6.29$ \\
\midrule
BHPERI & per atom & $24.61 \pm 7.09$ & $34.27 \pm 27.05$ & $605.60 \pm 244.37$ & $62.27 \pm 108.65$ & $5.72 \pm 6.27$ & $2.77 \pm 3.27$ \\
 & J/K & -- & -- & $56.47 / 524.77$ & $38.68 / 23.66$ & $7.46 / 2.11$ & $3.80 / 1.03$ \\
 & reaction & $72.90 \pm 50.88$ & $45.11 \pm 35.52$ & $3042.62 \pm 2062.54$ & $235.70 \pm 247.59$ & $17.14 \pm 14.22$ & $14.56 \pm 9.64$ \\
\midrule
BHROT27 & per atom & $35.48 \pm 18.17$ & $27.52 \pm 20.50$ & $740.18 \pm 277.06$ & $58.89 \pm 40.83$ & $5.01 \pm 5.04$ & $2.67 \pm 1.73$ \\
 & J/K & -- & -- & $40.76 / 658.79$ & $35.65 / 26.52$ & $6.48 / 3.67$ & $4.07 / 1.42$ \\
 & reaction & $32.84 \pm 24.43$ & $14.22 \pm 13.46$ & $1342.13 \pm 864.46$ & $95.03 \pm 87.60$ & $11.95 \pm 12.29$ & $1.29 \pm 1.04$ \\
\midrule
S66 & per atom & $24.56 \pm 5.76$ & $28.31 \pm 19.65$ & $668.24 \pm 298.28$ & $73.10 \pm 69.49$ & $5.06 \pm 3.29$ & $3.11 \pm 2.64$ \\
 & J/K & -- & -- & $63.62 / 571.14$ & $59.99 / 14.00$ & $7.97 / 2.91$ & $4.47 / 1.36$ \\
 & reaction & $35.77 \pm 54.02$ & $7.67 \pm 4.84$ & $3544.15 \pm 2882.25$ & $166.27 \pm 138.78$ & $14.49 \pm 10.67$ & $5.16 \pm 3.89$ \\
\midrule
WATER27 & per atom & $25.66 \pm 3.88$ & $7.40 \pm 1.76$ & $690.73 \pm 328.80$ & $51.07 \pm 39.60$ & $9.12 \pm 1.74$ & $8.53 \pm 1.01$ \\
 & J/K & -- & -- & $42.63 / 630.60$ & $38.37 / 18.81$ & $13.19 / 4.16$ & $11.26 / 2.73$ \\
 & reaction & $198.38 \pm 209.64$ & $33.44 \pm 37.68$ & $7998.79 \pm 10879.06$ & $468.94 \pm 410.26$ & $24.60 \pm 21.42$ & $16.48 \pm 18.13$ \\
\midrule
Amino20x4 & per atom & $27.54 \pm 2.28$ & $35.43 \pm 5.86$ & $530.67 \pm 89.64$ & $102.66 \pm 25.05$ & $4.04 \pm 1.04$ & $1.61 \pm 0.46$ \\
 & J/K & -- & -- & $96.61 / 405.35$ & $95.24 / 7.13$ & $6.23 / 2.19$ & $2.67 / 1.06$ \\
 & reaction & $29.61 \pm 25.44$ & $8.57 \pm 7.09$ & $1284.33 \pm 1201.13$ & $138.34 \pm 120.12$ & $16.76 \pm 13.34$ & $2.53 \pm 1.98$ \\
\midrule
MCONF & per atom & $25.24 \pm 0.82$ & $39.66 \pm 0.24$ & $354.15 \pm 49.00$ & $64.94 \pm 4.96$ & $4.11 \pm 0.37$ & $2.08 \pm 0.12$ \\
 & J/K & -- & -- & $61.52 / 260.83$ & $60.15 / 4.91$ & $5.97 / 1.86$ & $3.04 / 0.96$ \\
 & reaction & $56.29 \pm 26.23$ & $7.05 \pm 4.98$ & $1614.67 \pm 1318.55$ & $183.71 \pm 133.12$ & $25.58 \pm 11.89$ & $3.73 \pm 2.39$ \\
\midrule
PCONF21 & per atom & $28.72 \pm 1.00$ & $40.83 \pm 2.93$ & $474.79 \pm 98.77$ & $114.92 \pm 7.69$ & $4.87 \pm 0.73$ & $1.94 \pm 0.49$ \\
 & J/K & -- & -- & $115.31 / 330.83$ & $111.52 / 3.74$ & $7.01 / 2.14$ & $3.04 / 1.10$ \\
 & reaction & $34.32 \pm 24.42$ & $18.76 \pm 8.61$ & $2227.45 \pm 1599.91$ & $375.08 \pm 190.76$ & $28.19 \pm 15.53$ & $9.76 \pm 4.93$ \\
\midrule
All & per atom & $28.59 \pm 16.19$ & $34.83 \pm 39.05$ & $826.12 \pm 816.48$ & $102.65 \pm 142.77$ & $9.12 \pm 17.64$ & $3.19 \pm 3.61$ \\
 & J/K & -- & -- & $86.09 / 693.31$ & $76.98 / 30.50$ & $10.71 / 4.31$ & $4.25 / 1.38$ \\
 & reaction & $62.28 \pm 83.21$ & $70.74 \pm 150.53$ & $4034.15 \pm 5912.43$ & $319.53 \pm 454.67$ & $36.64 \pm 76.49$ & $10.09 \pm 14.71$ \\
\bottomrule
\end{tabular}}
\end{table*}

\clearpage
\subsection{cc-pVTZ}
\begin{table*}[!htbp]
\centering
\caption{Mean absolute error $\pm$ one standard deviation against analytic results per GMTKN55 subset, per atom ($\mu$Ha/atom) and per reaction ($\mu$Ha); J/K: mean absolute SPLICE Coulomb (J) / exchange (K) energy error per atom on the analytic density ($\mu$Ha/atom).}
\label{tab:gmtkn55_hf_ccpvtz}
\fontsize{7.5pt}{8.5pt}\selectfont
\setlength{\tabcolsep}{4pt}
\resizebox{\ifdim\width>\linewidth\linewidth\else\width\fi}{!}{%
\begin{tabular}{llcccccc}
\toprule
 &  &  &  & \multicolumn{4}{c}{SPLICE} \\
\cmidrule(lr){5-8}
Subset & Error & RIJCOSX & RI-JK & loose & normal & tight & extra tight \\
\midrule
W4-11 & per atom & $34.74 \pm 28.67$ & $25.04 \pm 24.55$ & $543.26 \pm 775.81$ & $45.04 \pm 59.60$ & $6.48 \pm 7.99$ & $0.92 \pm 1.29$ \\
 & J/K & -- & -- & $63.67 / 502.90$ & $11.53 / 39.78$ & $3.39 / 4.59$ & $0.71 / 0.63$ \\
 & reaction & $130.24 \pm 100.92$ & $78.75 \pm 77.34$ & $3371.92 \pm 3491.80$ & $208.25 \pm 157.32$ & $27.24 \pm 30.19$ & $8.99 \pm 7.60$ \\
\midrule
SIE4x4 & per atom & $42.29 \pm 23.37$ & $1.89 \pm 1.82$ & $523.20 \pm 449.38$ & $38.60 \pm 38.87$ & $4.88 \pm 6.81$ & $0.70 \pm 0.95$ \\
 & J/K & -- & -- & $5.19 / 499.26$ & $2.52 / 37.59$ & $1.27 / 4.40$ & $0.10 / 0.60$ \\
 & reaction & $66.94 \pm 52.32$ & $7.57 \pm 8.65$ & $776.80 \pm 697.81$ & $139.02 \pm 49.15$ & $8.48 \pm 9.32$ & $2.03 \pm 1.24$ \\
\midrule
RC21 & per atom & $21.93 \pm 9.02$ & $9.50 \pm 11.89$ & $190.10 \pm 237.66$ & $22.84 \pm 30.10$ & $1.72 \pm 3.08$ & $0.22 \pm 0.67$ \\
 & J/K & -- & -- & $50.87 / 115.09$ & $11.26 / 14.07$ & $0.62 / 1.24$ & $0.10 / 0.21$ \\
 & reaction & $37.81 \pm 39.71$ & $20.51 \pm 18.46$ & $897.99 \pm 819.85$ & $154.93 \pm 146.70$ & $8.70 \pm 8.55$ & $1.59 \pm 1.67$ \\
\midrule
BH76RC & reaction & $54.45 \pm 30.16$ & $12.57 \pm 17.01$ & $1408.51 \pm 769.99$ & $160.80 \pm 113.38$ & $18.04 \pm 21.26$ & $3.26 \pm 2.46$ \\
\midrule
RSE43 & per atom & $27.71 \pm 8.43$ & $10.78 \pm 7.58$ & $137.27 \pm 92.65$ & $13.44 \pm 8.24$ & $1.83 \pm 2.02$ & $0.25 \pm 0.43$ \\
 & J/K & -- & -- & $43.92 / 100.09$ & $8.33 / 7.82$ & $1.53 / 0.91$ & $0.19 / 0.13$ \\
 & reaction & $26.00 \pm 19.33$ & $6.79 \pm 4.57$ & $964.76 \pm 653.00$ & $65.16 \pm 48.66$ & $8.19 \pm 17.61$ & $1.06 \pm 2.71$ \\
\midrule
ISO34 & per atom & $23.56 \pm 4.54$ & $7.35 \pm 4.07$ & $109.84 \pm 97.43$ & $14.84 \pm 9.44$ & $1.50 \pm 1.80$ & $0.09 \pm 0.07$ \\
 & J/K & -- & -- & $33.27 / 75.51$ & $9.03 / 8.31$ & $1.02 / 0.75$ & $0.05 / 0.10$ \\
 & reaction & $31.25 \pm 33.84$ & $10.78 \pm 10.29$ & $929.88 \pm 777.00$ & $136.55 \pm 147.38$ & $5.62 \pm 5.41$ & $0.91 \pm 0.72$ \\
\midrule
ISOL24 & per atom & $22.08 \pm 3.19$ & $10.28 \pm 4.09$ & $49.21 \pm 40.39$ & $9.57 \pm 7.09$ & $0.68 \pm 0.36$ & $0.14 \pm 0.12$ \\
 & J/K & -- & -- & $28.19 / 73.73$ & $7.30 / 4.07$ & $0.53 / 0.20$ & $0.18 / 0.07$ \\
 & reaction & $40.96 \pm 28.98$ & $22.86 \pm 23.74$ & $1417.34 \pm 1366.55$ & $361.73 \pm 301.96$ & $11.82 \pm 17.63$ & $2.91 \pm 2.84$ \\
\midrule
BH76 & per atom & $28.31 \pm 16.03$ & $10.01 \pm 14.18$ & $360.56 \pm 331.15$ & $45.10 \pm 59.63$ & $6.00 \pm 9.28$ & $0.70 \pm 0.81$ \\
 & J/K & -- & -- & $37.15 / 316.21$ & $10.27 / 37.78$ & $3.00 / 3.91$ & $0.47 / 0.47$ \\
 & reaction & $56.58 \pm 38.26$ & $10.79 \pm 13.71$ & $1401.02 \pm 1241.43$ & $115.64 \pm 89.26$ & $13.30 \pm 13.98$ & $2.21 \pm 1.91$ \\
\midrule
BHPERI & per atom & $24.97 \pm 6.14$ & $10.12 \pm 7.64$ & $68.43 \pm 59.10$ & $14.37 \pm 9.38$ & $2.72 \pm 5.58$ & $0.10 \pm 0.12$ \\
 & J/K & -- & -- & $25.96 / 83.99$ & $12.15 / 6.15$ & $2.80 / 1.00$ & $0.09 / 0.09$ \\
 & reaction & $58.73 \pm 41.94$ & $7.46 \pm 5.45$ & $730.43 \pm 614.39$ & $153.26 \pm 142.11$ & $10.57 \pm 16.87$ & $0.87 \pm 0.56$ \\
\midrule
BHROT27 & per atom & $38.57 \pm 19.70$ & $9.18 \pm 5.78$ & $171.52 \pm 142.23$ & $19.22 \pm 11.04$ & $2.25 \pm 1.85$ & $0.23 \pm 0.28$ \\
 & J/K & -- & -- & $18.85 / 166.61$ & $8.52 / 12.63$ & $1.38 / 0.99$ & $0.14 / 0.13$ \\
 & reaction & $27.98 \pm 21.82$ & $5.16 \pm 4.48$ & $756.48 \pm 697.44$ & $101.87 \pm 89.05$ & $4.27 \pm 4.10$ & $0.91 \pm 1.00$ \\
\midrule
S66 & per atom & $28.05 \pm 8.50$ & $8.81 \pm 6.11$ & $125.56 \pm 151.49$ & $16.53 \pm 10.43$ & $1.38 \pm 0.97$ & $0.11 \pm 0.13$ \\
 & J/K & -- & -- & $32.16 / 113.97$ & $9.39 / 9.53$ & $1.01 / 0.44$ & $0.09 / 0.09$ \\
 & reaction & $40.17 \pm 29.15$ & $7.55 \pm 3.64$ & $1372.72 \pm 850.86$ & $136.60 \pm 110.65$ & $7.63 \pm 5.94$ & $1.47 \pm 1.34$ \\
\midrule
WATER27 & per atom & $37.97 \pm 8.71$ & $3.43 \pm 0.93$ & $229.04 \pm 171.95$ & $16.64 \pm 19.70$ & $1.69 \pm 2.78$ & $0.14 \pm 0.14$ \\
 & J/K & -- & -- & $9.91 / 181.91$ & $2.37 / 14.17$ & $1.43 / 1.09$ & $0.12 / 0.11$ \\
 & reaction & $457.94 \pm 483.07$ & $34.12 \pm 38.99$ & $11950.70 \pm 12014.82$ & $550.86 \pm 578.24$ & $12.17 \pm 7.49$ & $10.95 \pm 10.29$ \\
\midrule
Amino20x4 & per atom & $25.95 \pm 1.67$ & $11.24 \pm 1.62$ & $57.53 \pm 35.43$ & $8.58 \pm 4.06$ & $1.74 \pm 0.32$ & $0.08 \pm 0.06$ \\
 & J/K & -- & -- & $26.35 / 37.83$ & $3.05 / 6.27$ & $1.53 / 0.22$ & $0.16 / 0.08$ \\
 & reaction & $21.49 \pm 18.34$ & $2.84 \pm 2.11$ & $949.95 \pm 690.33$ & $126.62 \pm 93.52$ & $4.08 \pm 3.26$ & $1.52 \pm 1.26$ \\
\midrule
MCONF & per atom & $24.37 \pm 0.58$ & $11.51 \pm 0.12$ & $22.12 \pm 16.00$ & $5.16 \pm 3.08$ & $1.14 \pm 0.14$ & $0.14 \pm 0.04$ \\
 & J/K & -- & -- & $24.80 / 81.08$ & $3.55 / 2.08$ & $1.08 / 0.11$ & $0.22 / 0.08$ \\
 & reaction & $22.83 \pm 14.16$ & $4.59 \pm 3.58$ & $737.47 \pm 526.52$ & $142.46 \pm 88.34$ & $7.70 \pm 4.17$ & $1.61 \pm 1.04$ \\
\midrule
PCONF21 & per atom & $26.39 \pm 0.54$ & $12.91 \pm 0.64$ & $59.07 \pm 20.47$ & $6.62 \pm 4.24$ & $1.65 \pm 0.16$ & $0.11 \pm 0.05$ \\
 & J/K & -- & -- & $30.08 / 28.81$ & $3.65 / 4.55$ & $1.65 / 0.08$ & $0.20 / 0.09$ \\
 & reaction & $24.39 \pm 15.25$ & $14.85 \pm 7.59$ & $781.28 \pm 590.10$ & $181.50 \pm 129.54$ & $3.52 \pm 3.21$ & $1.33 \pm 1.13$ \\
\midrule
All & per atom & $28.66 \pm 15.06$ & $11.80 \pm 12.99$ & $205.85 \pm 381.98$ & $21.80 \pm 34.17$ & $2.82 \pm 5.06$ & $0.32 \pm 0.68$ \\
 & J/K & -- & -- & $35.88 / 185.36$ & $8.37 / 16.18$ & $1.77 / 1.57$ & $0.25 / 0.23$ \\
 & reaction & $73.50 \pm 139.72$ & $24.27 \pm 46.84$ & $1975.31 \pm 3696.86$ & $169.49 \pm 192.96$ & $12.54 \pm 18.73$ & $3.54 \pm 5.42$ \\
\bottomrule
\end{tabular}}
\end{table*}

\clearpage
\section{PBE0 Accuracy Summaries by Benchmark}
\subsection{cc-pVDZ}
\begin{table*}[!htbp]
\centering
\caption{Mean absolute error $\pm$ one standard deviation against analytic results per GMTKN55 subset, per atom ($\mu$Ha/atom) and per reaction ($\mu$Ha); J/K: mean absolute SPLICE Coulomb (J) / exchange (K) energy error per atom on the analytic density ($\mu$Ha/atom); K includes the 1/4 exact-exchange weight.}
\label{tab:gmtkn55_pbe0_ccpvdz}
\fontsize{7.5pt}{8.5pt}\selectfont
\setlength{\tabcolsep}{4pt}
\resizebox{\ifdim\width>\linewidth\linewidth\else\width\fi}{!}{%
\begin{tabular}{llccccc}
\toprule
 &  &  & \multicolumn{4}{c}{SPLICE} \\
\cmidrule(lr){4-7}
Subset & Error & RI-JK & loose & normal & tight & extra tight \\
\midrule
W4-11 & per atom & $11.48 \pm 12.92$ & $477.22 \pm 410.61$ & $181.41 \pm 287.43$ & $27.14 \pm 39.89$ & $5.43 \pm 6.27$ \\
 & J/K & -- & $192.74 / 296.34$ & $171.44 / 19.52$ & $27.44 / 2.43$ & $5.59 / 0.40$ \\
 & reaction & $43.14 \pm 46.26$ & $2369.35 \pm 2172.56$ & $612.44 \pm 905.56$ & $96.90 \pm 151.60$ & $18.98 \pm 22.45$ \\
\midrule
SIE4x4 & per atom & $3.05 \pm 2.03$ & $336.48 \pm 325.92$ & $34.37 \pm 27.41$ & $6.83 \pm 5.91$ & $4.66 \pm 4.47$ \\
 & J/K & -- & $26.37 / 320.05$ & $23.92 / 14.36$ & $7.62 / 1.33$ & $4.88 / 0.50$ \\
 & reaction & $4.48 \pm 4.74$ & $441.97 \pm 304.39$ & $103.72 \pm 82.57$ & $9.33 \pm 11.33$ & $0.93 \pm 0.53$ \\
\midrule
RC21 & per atom & $3.73 \pm 3.25$ & $307.64 \pm 321.64$ & $111.64 \pm 193.38$ & $9.12 \pm 8.18$ & $5.22 \pm 4.80$ \\
 & J/K & -- & $118.03 / 186.86$ & $107.28 / 5.58$ & $9.82 / 0.85$ & $5.54 / 0.42$ \\
 & reaction & $23.50 \pm 17.09$ & $984.74 \pm 812.34$ & $442.32 \pm 468.10$ & $38.49 \pm 34.70$ & $34.15 \pm 29.23$ \\
\midrule
BH76RC & reaction & $18.80 \pm 18.63$ & $869.46 \pm 738.29$ & $142.61 \pm 313.46$ & $24.61 \pm 24.32$ & $10.58 \pm 7.87$ \\
\midrule
RSE43 & per atom & $5.07 \pm 4.11$ & $239.08 \pm 116.81$ & $87.29 \pm 103.50$ & $11.34 \pm 15.83$ & $3.26 \pm 2.83$ \\
 & J/K & -- & $86.48 / 151.48$ & $81.19 / 6.10$ & $11.69 / 0.88$ & $3.51 / 0.27$ \\
 & reaction & $13.51 \pm 11.07$ & $595.33 \pm 476.24$ & $63.80 \pm 64.43$ & $10.66 \pm 10.10$ & $2.01 \pm 2.73$ \\
\midrule
ISO34 & per atom & $4.54 \pm 3.44$ & $190.30 \pm 83.49$ & $51.01 \pm 60.42$ & $5.70 \pm 2.36$ & $2.69 \pm 1.73$ \\
 & J/K & -- & $50.60 / 137.92$ & $45.93 / 5.10$ & $6.34 / 0.64$ & $2.97 / 0.29$ \\
 & reaction & $28.17 \pm 34.60$ & $427.09 \pm 344.11$ & $138.03 \pm 226.52$ & $7.45 \pm 6.32$ & $8.56 \pm 6.82$ \\
\midrule
ISOL24 & per atom & $3.94 \pm 2.53$ & $102.44 \pm 42.47$ & $38.55 \pm 33.20$ & $5.89 \pm 4.06$ & $2.40 \pm 1.22$ \\
 & J/K & -- & $41.03 / 59.20$ & $37.18 / 1.54$ & $6.24 / 0.50$ & $2.65 / 0.25$ \\
 & reaction & $60.47 \pm 59.50$ & $614.04 \pm 461.08$ & $213.64 \pm 233.27$ & $26.76 \pm 26.15$ & $18.89 \pm 15.01$ \\
\midrule
BH76 & per atom & $8.21 \pm 9.02$ & $343.43 \pm 291.14$ & $66.17 \pm 159.64$ & $8.68 \pm 9.30$ & $4.02 \pm 4.56$ \\
 & J/K & -- & $77.42 / 265.22$ & $54.30 / 14.32$ & $8.57 / 1.62$ & $4.28 / 0.45$ \\
 & reaction & $13.91 \pm 16.21$ & $800.61 \pm 633.04$ & $105.92 \pm 153.09$ & $21.26 \pm 24.99$ & $6.28 \pm 6.99$ \\
\midrule
BHPERI & per atom & $3.25 \pm 3.87$ & $181.45 \pm 132.68$ & $46.11 \pm 108.31$ & $6.93 \pm 5.73$ & $3.49 \pm 3.07$ \\
 & J/K & -- & $57.45 / 125.76$ & $40.65 / 5.46$ & $7.35 / 0.52$ & $3.74 / 0.25$ \\
 & reaction & $38.67 \pm 32.28$ & $831.80 \pm 535.31$ & $125.46 \pm 192.91$ & $16.78 \pm 12.02$ & $15.61 \pm 9.15$ \\
\midrule
BHROT27 & per atom & $8.26 \pm 7.99$ & $201.22 \pm 74.72$ & $42.96 \pm 45.89$ & $6.30 \pm 2.73$ & $3.79 \pm 2.17$ \\
 & J/K & -- & $42.19 / 160.31$ & $37.19 / 6.57$ & $6.66 / 0.89$ & $4.14 / 0.35$ \\
 & reaction & $11.57 \pm 8.79$ & $343.23 \pm 215.19$ & $33.75 \pm 42.63$ & $9.84 \pm 10.45$ & $0.98 \pm 0.85$ \\
\midrule
S66 & per atom & $4.16 \pm 2.88$ & $203.79 \pm 92.96$ & $65.04 \pm 73.92$ & $7.30 \pm 3.50$ & $4.19 \pm 2.87$ \\
 & J/K & -- & $65.36 / 136.10$ & $61.92 / 3.41$ & $8.01 / 0.71$ & $4.53 / 0.34$ \\
 & reaction & $6.62 \pm 3.62$ & $915.24 \pm 706.20$ & $94.39 \pm 84.46$ & $10.73 \pm 10.52$ & $4.84 \pm 4.21$ \\
\midrule
WATER27 & per atom & $4.26 \pm 2.30$ & $203.89 \pm 71.99$ & $43.45 \pm 8.05$ & $12.54 \pm 1.56$ & $10.91 \pm 1.14$ \\
 & J/K & -- & $44.16 / 159.18$ & $39.87 / 4.99$ & $13.50 / 1.00$ & $11.61 / 0.69$ \\
 & reaction & $44.53 \pm 42.31$ & $1771.94 \pm 2412.69$ & $122.72 \pm 105.84$ & $50.50 \pm 51.57$ & $11.11 \pm 12.96$ \\
\midrule
Amino20x4 & per atom & $1.43 \pm 0.76$ & $196.96 \pm 37.59$ & $99.98 \pm 26.17$ & $5.76 \pm 1.01$ & $2.47 \pm 0.50$ \\
 & J/K & -- & $99.75 / 94.93$ & $98.46 / 1.35$ & $6.29 / 0.53$ & $2.72 / 0.26$ \\
 & reaction & $4.22 \pm 3.68$ & $355.55 \pm 355.70$ & $110.49 \pm 102.56$ & $11.28 \pm 9.95$ & $2.20 \pm 1.82$ \\
\midrule
MCONF & per atom & $1.55 \pm 0.16$ & $126.07 \pm 12.80$ & $63.50 \pm 3.84$ & $5.60 \pm 0.25$ & $2.90 \pm 0.12$ \\
 & J/K & -- & $63.82 / 59.79$ & $62.57 / 1.02$ & $6.05 / 0.46$ & $3.13 / 0.23$ \\
 & reaction & $4.55 \pm 2.66$ & $376.35 \pm 299.50$ & $128.63 \pm 90.52$ & $9.76 \pm 7.11$ & $4.17 \pm 2.57$ \\
\midrule
PCONF21 & per atom & $1.43 \pm 0.98$ & $197.69 \pm 26.40$ & $116.39 \pm 6.49$ & $6.56 \pm 0.72$ & $2.84 \pm 0.54$ \\
 & J/K & -- & $119.02 / 76.30$ & $115.77 / 0.83$ & $7.08 / 0.52$ & $3.10 / 0.27$ \\
 & reaction & $7.77 \pm 5.09$ & $700.66 \pm 455.52$ & $328.29 \pm 185.44$ & $22.85 \pm 13.87$ & $9.57 \pm 4.83$ \\
\midrule
All & per atom & $5.31 \pm 7.12$ & $255.74 \pm 237.09$ & $85.62 \pm 146.09$ & $10.52 \pm 18.20$ & $4.03 \pm 3.86$ \\
 & J/K & -- & $89.20 / 167.35$ & $80.26 / 7.30$ & $10.98 / 1.04$ & $4.31 / 0.34$ \\
 & reaction & $21.86 \pm 32.80$ & $1032.49 \pm 1396.53$ & $230.67 \pm 484.54$ & $33.61 \pm 78.48$ & $9.75 \pm 14.88$ \\
\bottomrule
\end{tabular}}
\end{table*}

\clearpage
\subsection{cc-pVTZ}
\begin{table*}[!htbp]
\centering
\caption{Mean absolute error $\pm$ one standard deviation against analytic results per GMTKN55 subset, per atom ($\mu$Ha/atom) and per reaction ($\mu$Ha); J/K: mean absolute SPLICE Coulomb (J) / exchange (K) energy error per atom on the analytic density ($\mu$Ha/atom); K includes the 1/4 exact-exchange weight.}
\label{tab:gmtkn55_pbe0_ccpvtz}
\fontsize{7.5pt}{8.5pt}\selectfont
\setlength{\tabcolsep}{4pt}
\resizebox{\ifdim\width>\linewidth\linewidth\else\width\fi}{!}{%
\begin{tabular}{llccccc}
\toprule
 &  &  & \multicolumn{4}{c}{SPLICE} \\
\cmidrule(lr){4-7}
Subset & Error & RI-JK & loose & normal & tight & extra tight \\
\midrule
W4-11 & per atom & $4.07 \pm 4.59$ & $158.51 \pm 194.23$ & $18.32 \pm 20.30$ & $4.32 \pm 8.86$ & $0.74 \pm 1.22$ \\
 & J/K & -- & $63.66 / 122.11$ & $12.07 / 9.91$ & $3.81 / 1.14$ & $0.72 / 0.15$ \\
 & reaction & $16.71 \pm 17.78$ & $811.31 \pm 785.47$ & $72.48 \pm 62.52$ & $15.36 \pm 27.29$ & $3.78 \pm 4.00$ \\
\midrule
SIE4x4 & per atom & $1.17 \pm 0.66$ & $124.32 \pm 113.46$ & $11.43 \pm 8.09$ & $2.26 \pm 1.61$ & $0.25 \pm 0.25$ \\
 & J/K & -- & $5.64 / 120.39$ & $2.61 / 9.07$ & $1.27 / 1.16$ & $0.10 / 0.15$ \\
 & reaction & $2.60 \pm 2.34$ & $218.64 \pm 176.64$ & $30.64 \pm 11.71$ & $2.17 \pm 2.42$ & $0.88 \pm 0.77$ \\
\midrule
RC21 & per atom & $2.09 \pm 1.78$ & $73.12 \pm 97.64$ & $14.95 \pm 12.16$ & $0.93 \pm 1.43$ & $0.12 \pm 0.24$ \\
 & J/K & -- & $51.51 / 27.22$ & $12.37 / 3.53$ & $0.68 / 0.35$ & $0.10 / 0.05$ \\
 & reaction & $6.81 \pm 6.64$ & $482.76 \pm 396.32$ & $176.09 \pm 148.79$ & $3.59 \pm 3.52$ & $1.33 \pm 0.99$ \\
\midrule
BH76RC & reaction & $3.35 \pm 3.75$ & $465.40 \pm 365.02$ & $75.64 \pm 73.18$ & $11.49 \pm 23.87$ & $1.74 \pm 2.27$ \\
\midrule
RSE43 & per atom & $1.67 \pm 1.01$ & $46.94 \pm 47.60$ & $9.70 \pm 6.47$ & $1.66 \pm 2.94$ & $0.20 \pm 0.45$ \\
 & J/K & -- & $43.64 / 24.04$ & $9.00 / 1.74$ & $1.63 / 0.22$ & $0.20 / 0.03$ \\
 & reaction & $3.27 \pm 2.57$ & $382.73 \pm 214.07$ & $29.55 \pm 25.80$ & $7.12 \pm 20.11$ & $0.91 \pm 2.76$ \\
\midrule
ISO34 & per atom & $1.54 \pm 0.86$ & $32.07 \pm 37.10$ & $10.85 \pm 7.60$ & $1.17 \pm 2.57$ & $0.05 \pm 0.05$ \\
 & J/K & -- & $33.77 / 19.35$ & $10.26 / 1.83$ & $1.07 / 0.18$ & $0.05 / 0.02$ \\
 & reaction & $5.17 \pm 6.08$ & $249.54 \pm 256.62$ & $128.93 \pm 173.31$ & $2.90 \pm 3.98$ & $0.67 \pm 0.60$ \\
\midrule
ISOL24 & per atom & $0.96 \pm 0.57$ & $17.00 \pm 23.43$ & $8.25 \pm 7.39$ & $0.57 \pm 0.40$ & $0.16 \pm 0.14$ \\
 & J/K & -- & $27.68 / 21.89$ & $8.00 / 0.90$ & $0.54 / 0.04$ & $0.17 / 0.02$ \\
 & reaction & $8.87 \pm 9.31$ & $561.78 \pm 612.87$ & $385.48 \pm 343.11$ & $9.68 \pm 22.33$ & $2.67 \pm 2.93$ \\
\midrule
BH76 & per atom & $2.89 \pm 2.27$ & $109.17 \pm 117.44$ & $17.79 \pm 22.21$ & $4.09 \pm 10.84$ & $0.48 \pm 0.73$ \\
 & J/K & -- & $39.19 / 81.88$ & $10.44 / 9.25$ & $3.48 / 0.98$ & $0.47 / 0.11$ \\
 & reaction & $4.90 \pm 4.42$ & $419.85 \pm 352.76$ & $67.79 \pm 96.10$ & $7.63 \pm 14.65$ & $1.33 \pm 1.81$ \\
\midrule
BHPERI & per atom & $1.64 \pm 1.24$ & $21.10 \pm 19.16$ & $12.74 \pm 8.52$ & $3.17 \pm 7.90$ & $0.09 \pm 0.14$ \\
 & J/K & -- & $26.40 / 23.42$ & $12.87 / 1.42$ & $3.23 / 0.24$ & $0.10 / 0.02$ \\
 & reaction & $3.44 \pm 2.68$ & $198.10 \pm 144.59$ & $234.30 \pm 133.31$ & $10.18 \pm 19.23$ & $0.56 \pm 0.34$ \\
\midrule
BHROT27 & per atom & $1.53 \pm 0.97$ & $42.25 \pm 36.02$ & $11.15 \pm 7.88$ & $1.57 \pm 1.46$ & $0.18 \pm 0.20$ \\
 & J/K & -- & $19.21 / 42.74$ & $9.13 / 3.06$ & $1.38 / 0.25$ & $0.16 / 0.03$ \\
 & reaction & $2.04 \pm 1.26$ & $230.45 \pm 245.51$ & $70.03 \pm 82.63$ & $2.04 \pm 2.48$ & $0.75 \pm 1.24$ \\
\midrule
S66 & per atom & $1.63 \pm 0.83$ & $37.88 \pm 41.84$ & $11.55 \pm 8.14$ & $1.09 \pm 0.84$ & $0.09 \pm 0.09$ \\
 & J/K & -- & $32.73 / 30.11$ & $10.15 / 2.29$ & $1.00 / 0.11$ & $0.09 / 0.02$ \\
 & reaction & $3.44 \pm 1.30$ & $413.06 \pm 305.12$ & $121.24 \pm 128.82$ & $3.24 \pm 2.96$ & $1.50 \pm 1.40$ \\
\midrule
WATER27 & per atom & $1.65 \pm 0.71$ & $47.47 \pm 47.87$ & $6.11 \pm 5.43$ & $1.55 \pm 0.63$ & $0.13 \pm 0.13$ \\
 & J/K & -- & $10.74 / 37.70$ & $2.47 / 3.66$ & $1.44 / 0.27$ & $0.13 / 0.03$ \\
 & reaction & $26.67 \pm 26.75$ & $3576.60 \pm 3540.24$ & $167.03 \pm 175.52$ & $3.65 \pm 2.45$ & $9.89 \pm 8.68$ \\
\midrule
Amino20x4 & per atom & $0.45 \pm 0.27$ & $18.16 \pm 9.79$ & $4.26 \pm 3.21$ & $1.56 \pm 0.31$ & $0.13 \pm 0.06$ \\
 & J/K & -- & $26.99 / 14.23$ & $3.56 / 1.28$ & $1.51 / 0.05$ & $0.15 / 0.02$ \\
 & reaction & $0.85 \pm 0.58$ & $292.62 \pm 195.30$ & $138.99 \pm 108.62$ & $2.20 \pm 1.83$ & $1.43 \pm 1.21$ \\
\midrule
MCONF & per atom & $0.63 \pm 0.07$ & $7.43 \pm 5.78$ & $4.25 \pm 2.97$ & $1.09 \pm 0.08$ & $0.19 \pm 0.04$ \\
 & J/K & -- & $25.32 / 25.75$ & $4.08 / 0.34$ & $1.08 / 0.03$ & $0.21 / 0.02$ \\
 & reaction & $2.15 \pm 1.71$ & $251.41 \pm 182.92$ & $141.30 \pm 96.41$ & $2.61 \pm 1.75$ & $1.26 \pm 0.83$ \\
\midrule
PCONF21 & per atom & $0.15 \pm 0.08$ & $21.85 \pm 5.74$ & $4.64 \pm 3.28$ & $1.63 \pm 0.11$ & $0.17 \pm 0.05$ \\
 & J/K & -- & $30.94 / 13.43$ & $4.34 / 0.84$ & $1.64 / 0.02$ & $0.19 / 0.02$ \\
 & reaction & $5.05 \pm 2.70$ & $259.69 \pm 198.30$ & $243.42 \pm 154.17$ & $2.96 \pm 2.30$ & $1.31 \pm 1.24$ \\
\midrule
All & per atom & $1.88 \pm 2.34$ & $60.91 \pm 104.17$ & $11.54 \pm 12.87$ & $2.11 \pm 5.38$ & $0.25 \pm 0.59$ \\
 & J/K & -- & $36.37 / 47.13$ & $8.99 / 3.91$ & $1.91 / 0.39$ & $0.25 / 0.05$ \\
 & reaction & $7.19 \pm 12.22$ & $570.92 \pm 1044.45$ & $116.43 \pm 138.28$ & $7.08 \pm 16.85$ & $2.14 \pm 3.43$ \\
\bottomrule
\end{tabular}}
\end{table*}

\clearpage

\section{Parallel Efficiency}

\begin{figure}[h!]
 \centering
 \includegraphics[]{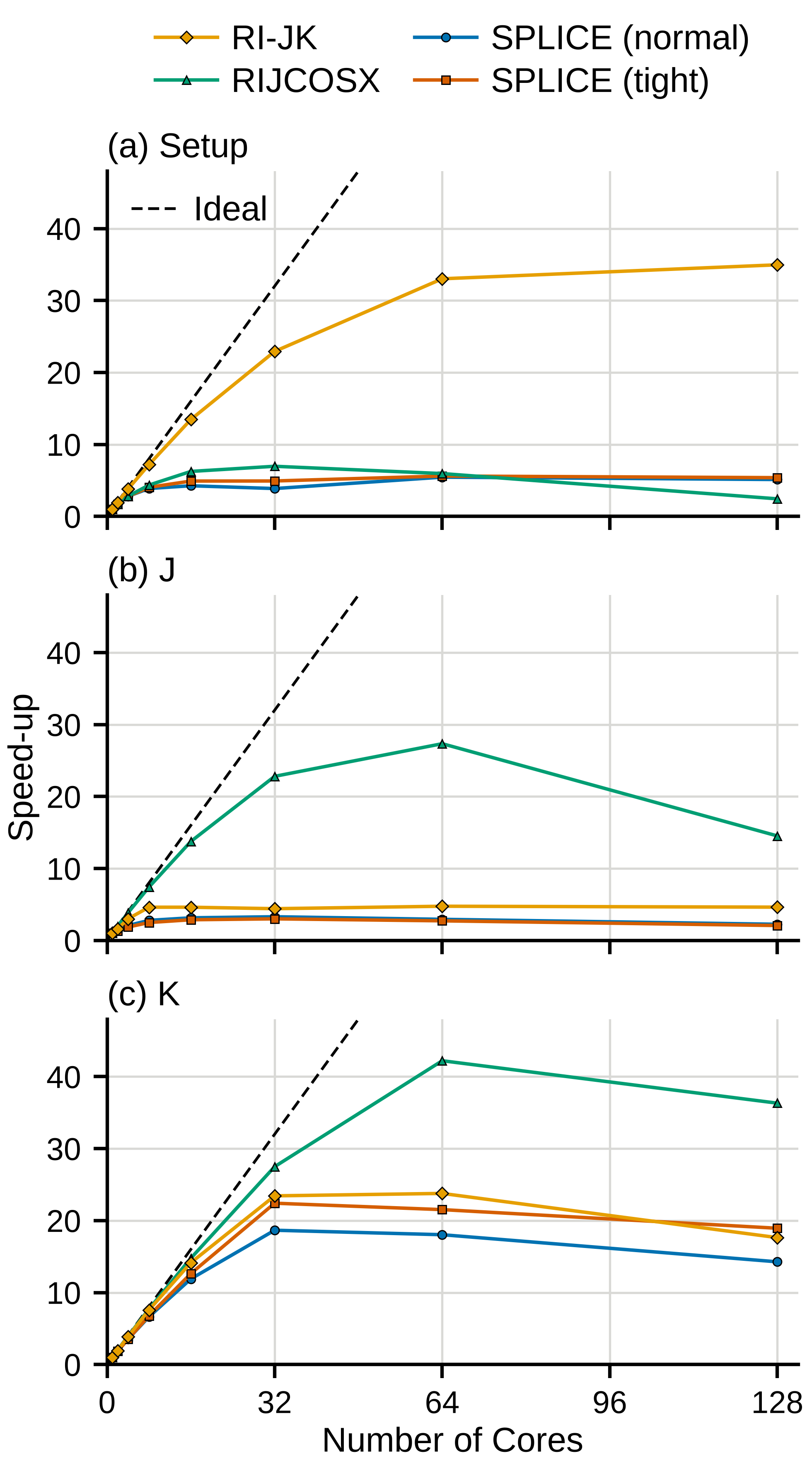}
 \caption{Parallel speed-up relative to one core of (a) setup, (b) $J$, and (c) $K$ per SCF iteration on $n$ cores of one Bridges-2 node, for HF/cc-pVDZ on an all-trans alkane C$_{100}$H$_{202}$ (RI-JK: C$_{50}$H$_{102}$). The dashed line is ideal scaling.}
 \label{fig: parallel}
\end{figure}

\end{document}